\documentclass[physrev, twocolumn, longbibliography, superscriptaddress, titlepage, nofootinbib, floatfix]{revtex4-2}

\usepackage{standalone}
\usepackage[english]{babel}
\usepackage[colorlinks=true,linkcolor=blue,urlcolor=blue,citecolor=blue,pdfusetitle]{hyperref}
\usepackage{%
    adjustbox,%
    amsmath,%
    amssymb,%
    bm,%
    graphicx,%
    import,%
    mathtools,%
    pgfplots,%
    pgfplotstable,%
    siunitx,%
    xcolor
}
\usetikzlibrary{arrows.meta,quotes,calc,positioning}
\pgfplotsset{compat=1.18}
\usepgfplotslibrary{statistics,groupplots}
\usepgfplotslibrary{colormaps}
\pgfplotsset{
    x column filter/.code n args={3}{%
        \def\xcolumnfiltercompare{#3}%
        \pgfkeysalso{%
            x filter/.code={%
                \pgfplotstablegetelem{\coordindex}{#2}\of{#1}
                \unless\ifx\xcolumnfiltercompare\pgfplotsretval
                    \let\pgfmathresult\empty
                \fi%
            }%
        }%
    },
    tick label style={/pgf/number format/fixed},
    legend cell align=left,
    legend style={fill opacity=.7, text opacity=1}, legend image post style={fill opacity=1},
    axis on top, clip marker paths,
    every axis plot/.append style={thick, mark size=1pt},
    /tikz/mcolor/.style={#1, every mark/.style={mark color=#1}},
}

\definecolor{mplblue}{HTML}{1F77B4}
\definecolor{mplorange}{HTML}{FF7F0E}
\definecolor{mplred}{HTML}{D62728}
\definecolor{mplgreen}{HTML}{2CA02C}
\definecolor{crossgray}{HTML}{777777}

\def\dd{\mathop{}\!\mathrm d\mathchoice{}{}{\kern-.09em}{\kern-.09em}}
\def\ee{\mathrm e}
\def\ii{\mathrm i}
\DeclareMathOperator\Rot{Rot}
\DeclareMathOperator\Tr{Tr}
\DeclareMathOperator\Diag{Diag}

\DeclareMathOperator\sgn{sgn}

\DeclareMathOperator*\argmin{arg\,min}
\def\transpose{\top}
\let\vec=\bm
\makeatletter
    \def\currentimportpath{\import@path}
    \let\custombig=\bBigg@
    \def\mbig{\bBigg@{1.2}}
    \def\mbigl#1{\mathopen{\bBigg@{1.2}#1}}
    \def\mbigr#1{\mathclose{\bBigg@{1.2}#1}}
    \def\makeWithSize#1#2#3{%
        \@namedef{#1}{%
            \begingroup%
            \def\@tmp####1####2{\mathopen{\scale#2}####2\mathclose{\scale#3}\endgroup}%
            \def\middle####1{\mathinner{\scale####1}}%
            \futurelet\scale\@tmp%
        }%
   }
   \def\makeWithSizeTwo#1#2{%
        \@namedef{#1}{%
            \begingroup%
                \def\@tmp####1####2####3{%
                    \def\@argOne{####2}%
                    \def\@argTwo{####3}%
                    #2%
            \endgroup%
                }%
            \futurelet\scale\@tmp%
        }%
    }
    \def\bra#1{\langle#1\rvert}
    \makeWithSize{Bra}{\langle}{|}
    \def\ket#1{\lvert#1\rangle}
    \makeWithSize{Ket}{|}{\rangle}
    \def\braket#1{\langle#1\rangle}
    \makeWithSize{Braket}{\langle}{\rangle}
    \def\ketbra#1#2{\ket{#1}\!\bra{#2}}
    \makeWithSizeTwo{Ketbra}{%
        \mathopen{\scale|}\@argOne\mathclose{\scale\rangle}\!%
        \mathopen{\scale\langle}\@argTwo\mathclose{\scale|}%
    }
    \newcommand*\norm[1]{\lVert#1\rVert}
    \makeWithSize{Norm}{\lVert}{\rVert}
    \newcommand*\abs[1]{\lvert#1\rvert}
    \makeWithSize{Abs}{\lvert}{\rvert}
    \newcommand*\comm[2]{[#1, #2]}
    \makeWithSizeTwo{Comm}{\mathopen{\scale[}\@argOne, \@argTwo\mathclose{\scale]}}
    
    \makeWithSizeTwo{Acomm}{\mathopen{\scale\{}\@argOne, \@argTwo\mathclose{\scale\}}}
\makeatother
\newcommand{\toffoli}[1]{\texorpdfstring{Toffoli\babelhyphen{nobreak}$#1$}{Toffoli-#1}}

\usepackage{booktabs,cleveref,csvsimple,fnpct,float,hyphenat,multirow,orcidlink,placeins,ragged2e,rotating,setspace}
\usepackage[spaceRequire=false]{algpseudocodex}
\usepackage[caption=false]{subfig}
\usepackage[compat=0.8]{yquant}

\AddToHook{cmd/appendix/before}{%
    \crefalias{section}{appendix}%
    \crefalias{subsection}{appendix}%
    \crefalias{subsubsection}{appendix}%
}

\allowdisplaybreaks

\DeclareCaptionJustification{justified}{\justifying}
\useyquantlanguage{groups}
\yquantset{register/default name=$\ket{\reg_{\idx}}$}

\makeatletter
\apptocmd\algpx@startCodeCommand\raggedright\relax\relax 
\let\ALG@doentityOLD=\ALG@doentity
\let\ALG@doentityN=\ALG@doentity
\patchcmd\ALG@doentityN{\else\item}{\else\item[]}\relax\relax
\def\Staten{
   \algpx@endCodeCommand%
   \let\ALG@doentity=\ALG@doentityN%
   \csname ALG@cmd@\ALG@L @State\endcsname%
   \let\ALG@doentity=\ALG@doentityOLD%
   \algpx@startCodeCommand%
}

\newtoks\@tabtoks
\newcommand\addtabtoks[1]{\@tabtoks\expandafter{\the\@tabtoks#1}}
\newcommand\eaddtabtoks[1]{\expandafter\addtabtoks\expanded{#1}}
\newcommand*\resettabtoks{\@tabtoks{}}
\newcommand*\printtabtoks{\the\@tabtoks}
\makeatother

\pgfplotstableread[
    col sep=comma
]{data_parameters/CCX_parameters.csv}\CCXdata

\pgfplotstableread[
    col sep=comma
]{data_parameters/CCX_parameters_robust.csv}\CCXrobustdata

\pgfplotstableread[
    col sep=comma
]{data_parameters/CCX_parameters_benchmarking.csv}\CCXbenchmarkingdata

\pgfplotstableread[
    col sep=comma
]{data_parameters/CCCX_parameters.csv}\CCCXdata

\pgfplotstableread[
    col sep=comma
]{data_parameters/CCCX_parameters_robust.csv}\CCCXrobustdata

\pgfplotstableread[
    col sep=comma
]{data_parameters/CCCX_parameters_benchmarking.csv}\CCCXbenchmarkingdata

\pgfplotstableread[
    col sep=comma
]{data_parameters/CCCCX_parameters.csv}\CCCCXdata

\pgfplotstableread[
    col sep=comma
]{data_parameters/QFT_row10_parameters_benchmarking.csv}\QFTrowtenbenchmarkingdata

\pgfplotstableread[
    col sep=comma
]{data_parameters/Bassler3_parameters_benchmarking.csv}\BasslerThreeBenchmarkingData

\pgfplotstableread[
    col sep=comma
]{data_parameters/Bassler4_parameters_benchmarking.csv}\BasslerFourBenchmarkingData

\pgfplotstableread[
    col sep=comma
]{data_parameters/QFT_3q_parameters_half_delays.csv}\QFTThreeQubitData

\pgfplotstableread[
    col sep=comma
]{data_parameters/QFT_4q_parameters_half_delays.csv}\QFTFourQubitData

\pgfplotstableread[
    col sep=comma
]{data_parameters/CCCCX_parameters_bechmarking_transposed.csv}\CCCCXEqualCouplingData

\pgfplotstableread[
    col sep=comma
]{data_parameters/CX_parameters_benchmarking.csv}\CXbenchmarkingdata

\newcommand{\tableval}[3]{%
    \pgfplotstablegetelem{#2}{[index]#3}\of#1%
    \pgfmathprintnumber[
        fixed,
        precision=6,
        fixed zerofill
    ]{\pgfplotsretval}%
}

\newcommand{\CCCXbenchmarkrow}[1]{%
    & \tableval{\CCCXbenchmarkingdata}{#1}{1}
    & \tableval{\CCCXbenchmarkingdata}{#1}{2}
    & \tableval{\CCCXbenchmarkingdata}{#1}{3}
    & \tableval{\CCCXbenchmarkingdata}{#1}{4}
    & \tableval{\CCCXbenchmarkingdata}{#1}{5}
    & \tableval{\CCCXbenchmarkingdata}{#1}{6}
    & \tableval{\CCCXbenchmarkingdata}{#1}{7}
    & \tableval{\CCCXbenchmarkingdata}{#1}{8}
    & \tableval{\CCCXbenchmarkingdata}{#1}{9}
    & \tableval{\CCCXbenchmarkingdata}{#1}{10}
    & \tableval{\CCCXbenchmarkingdata}{#1}{11}
    & \tableval{\CCCXbenchmarkingdata}{#1}{12}
    & \tableval{\CCCXbenchmarkingdata}{#1}{13}
    & \tableval{\CCCXbenchmarkingdata}{#1}{14}
    & \tableval{\CCCXbenchmarkingdata}{#1}{15}
    & \tableval{\CCCXbenchmarkingdata}{#1}{16}
}

\newcommand{\QFTThreeQubitRow}[1]{%
    & \tableval{\QFTThreeQubitData}{#1}{1}
    & \tableval{\QFTThreeQubitData}{#1}{2}
    & \tableval{\QFTThreeQubitData}{#1}{3}
    & \tableval{\QFTThreeQubitData}{#1}{4}
    & \tableval{\QFTThreeQubitData}{#1}{5}
    & \tableval{\QFTThreeQubitData}{#1}{6}
    & \tableval{\QFTThreeQubitData}{#1}{7}
    & \tableval{\QFTThreeQubitData}{#1}{8}
}

\newcommand{\QFTFourQubitRow}[1]{%
    & \tableval{\QFTFourQubitData}{#1}{1}
    & \tableval{\QFTFourQubitData}{#1}{2}
    & \tableval{\QFTFourQubitData}{#1}{3}
    & \tableval{\QFTFourQubitData}{#1}{4}
    & \tableval{\QFTFourQubitData}{#1}{5}
    & \tableval{\QFTFourQubitData}{#1}{6}
    & \tableval{\QFTFourQubitData}{#1}{7}
    & \tableval{\QFTFourQubitData}{#1}{8}
    & \tableval{\QFTFourQubitData}{#1}{9}
    & \tableval{\QFTFourQubitData}{#1}{10}
    & \tableval{\QFTFourQubitData}{#1}{11}
    & \tableval{\QFTFourQubitData}{#1}{12}
    & \tableval{\QFTFourQubitData}{#1}{13}
    & \tableval{\QFTFourQubitData}{#1}{14}
    & \tableval{\QFTFourQubitData}{#1}{15}
}

\newcommand{\CCCCXEqualCouplingRow}[1]{%
    \number\numexpr#1+1\relax
    & \tableval{\CCCCXEqualCouplingData}{#1}{1}
    & \tableval{\CCCCXEqualCouplingData}{#1}{2}
    & \tableval{\CCCCXEqualCouplingData}{#1}{3}
    & \tableval{\CCCCXEqualCouplingData}{#1}{4}
    & \tableval{\CCCCXEqualCouplingData}{#1}{5}
    & \tableval{\CCCCXEqualCouplingData}{#1}{6}
    & \tableval{\CCCCXEqualCouplingData}{#1}{7}
    & \tableval{\CCCCXEqualCouplingData}{#1}{8}
    & \tableval{\CCCCXEqualCouplingData}{#1}{9}
    & \tableval{\CCCCXEqualCouplingData}{#1}{10}
    & \tableval{\CCCCXEqualCouplingData}{#1}{11}
    & \tableval{\CCCCXEqualCouplingData}{#1}{12}
    & \tableval{\CCCCXEqualCouplingData}{#1}{13}
    & \tableval{\CCCCXEqualCouplingData}{#1}{14}
    & \tableval{\CCCCXEqualCouplingData}{#1}{15}
    & \tableval{\CCCCXEqualCouplingData}{#1}{16}
    \\
}

\begin{document}

\floatstyle{ruled}
\newfloat{algorithm}{htbp}{loa}
\floatname{algorithm}{Algorithm}
\makeatletter
\def\fnum@algorithm{\fname@algorithm~\thealgorithm}
\makeatother

\title{Fast multi\hyp qubit gates compilation via global interactions}
\date{\today}

\author{Edison Arg\"{u}ello}
\affiliation{Institute of Quantum Technologies, German Aerospace Center (DLR), Wilhelm-Runge-Straße 10, 89081 Ulm, Germany}
\author{Alessio Belenchia}
\affiliation{Institute of Quantum Technologies, German Aerospace Center (DLR), Wilhelm-Runge-Straße 10, 89081 Ulm, Germany}
\author{Benjamin Desef\,\orcidlink{0000-0003-2083-7820}}
\affiliation{Institute of Quantum Technologies, German Aerospace Center (DLR), Wilhelm-Runge-Straße 10, 89081 Ulm, Germany}
\author{Sabine W\"{o}lk}
\affiliation{Institute of Quantum Technologies, German Aerospace Center (DLR), Wilhelm-Runge-Straße 10, 89081 Ulm, Germany}
\affiliation{Center for Integrated Quantum Science and Technology (IQST), Ulm University, 89081 Ulm, Germany}

\begin{abstract}
    Some quantum computing platforms natively support interactions between more than two qubits.
    Compilation strategies can exploit this capability to achieve more shallow and faster circuits---important criteria that themselves mitigate relevant noise sources in NISQ devices.
    In this work, we use parametrized quantum circuits in a system with fixed multi\hyp qubit Ising\hyp type interactions to synthesize multi\hyp controlled quantum gates with short execution time.
    This offers an advantage in terms of the number of optimization parameters with respect to well\hyp known optimal control algorithms such as gradient ascent pulse engineering (GRAPE), while including the gate duration as one of the objectives.
    We benchmark our results via numerical experiments and detailed comparison with known quantum speed limit results.
    In a case study using a noise model from trapped\hyp ion computing with Magnetic Gradient\hyp Induced Coupling (MAGIC), we show three- to sevenfold speedups with respect to standard decomposition in terms of CNOT and local gates and two- to threefold speedups with respect to decompositions in terms of generic two-qubit controlled unitaries, as well as the corresponding gains in gate fidelity.
\end{abstract}

\maketitle

\section{Introduction}
    Compiling logical operations into the native gate set of a specific quantum computational platform is a crucial task.
    In particular in the noisy and intermediate\hyp scale quantum (NISQ) device era, its influence on the overall performance of the devices cannot be overstated.
    Indeed, finding an optimal decomposition of a given logical operation can massively ameliorate the effects of ever\hyp present coherent and incoherent errors.
    For this reason, the field of optimal quantum control has seen a surge of interest in recent years with a plethora of techniques that can be used to design fast and low-depth circuits realizing logical operations (see  \cite{koch2022quantum,weidner2025robust,chen2025robust,ansel2024introduction,j8c7-v2hd} and references therein).
    
    In this work, we consider approximate quantum compilation (AQC) strategies~\cite{robertson2025approximate,madden2022sketching,madden2022best} tailored to all-to-all connected quantum hardware with Ising-type interactions and single\hyp qubit control like, e.g., trapped ions and NMR systems.
    For these systems, all-to-all interactions naturally occur and can be used for the realization of multi\hyp qubit gates beyond the paradigm of two\hyp qubit\hyp gate compilation\footnote{%
        This remains true when considering a modular architecture where the all-to-all interactions are not present anymore but many-to-many interactions can still be realized.%
    }~\cite{maslov2018use,PhysRevLett.129.230501,PhysRevA.91.032311,singh2025unlocking,wunder2026comparison,ad2026optimisation,yin2025fast,nemirovsky2026efficientA,nemirovsky2026optimal,nemirovsky2026efficientB,r78y-3q89,rfgl-6q15}.
    Crucially for NISQ devices, the coherence time of the system dynamics needs to be factored in: the less time it takes to implement the building blocks of a quantum algorithm, the higher the maximum number of operations that can be performed within the coherence time of the system.
    It is thus natural to look not only for shallow\hyp circuit AQC but also for short\hyp duration circuits solving a time\hyp optimal control problem~\cite{PhysRevA.72.042331,PhysRevA.85.052327}.
    The main contribution of our work is the derivation and benchmarking of pulse sequences implementing multiply\hyp controlled gates via low-depth, high\hyp fidelity, minimal\hyp duration circuits. 
    In particular, we focus on \toffoli n gates, multiply\hyp controlled gates which are crucial in algorithms ranging from arithmetic circuits to Grover search and from the quantum singular value transformation to quantum machine learning applications~\cite{grover1996fast,tacchino2019artificial,PhysRevLett.113.130503,gilyen2019quantum,wang2024comprehensive}.
    While these gates are the focus of our optimization, it should be noted that our proposed strategy can be used for the synthesis of any generic multi\hyp qubit gate (cf.~\cref{app:comparisons}).

    In order to obtain, with the aforementioned desiderata, a decomposition of the \toffoli n gates, we use parametrized quantum circuits and gradient ascent methods from the machine learning literature for $n \in \{ 3, 4, 5 \}$.
    We compare our findings with similar proposals in the literature as well as with the standard decompositions of the \toffoli n gates by means of two-qubit entangling gates, showing that our solutions have shorter duration while maintaining high fidelity.
    We also compare with results obtained in the context of NMR systems via Gradient Ascent Pulse Engineering (GRAPE) that claim time optimality.
    The solutions that we find show comparable quality in terms of fidelity and physical duration while using fewer pulses.
    Furthermore, we perform a robustness analysis and construct a pipeline for an optimization accounting for fluctuations in the Ising couplings.
    Additionally, assuming a specific noise model, we show how to carry out the optimization of single\hyp qubit operations by way of composite pulses to effectively mitigate coherent errors and cross-talk arising from non-resonant excitation while driving the system.
    
    The paper is organized as follows.
    In \cref{sec:magic}, we introduce the system of interest with its control and drift Hamiltonians.
    In \cref{sec:multiqubit-gates}, we introduce our variational ansatz and discuss the optimization process for obtaining pulse\hyp level decompositions of generic unitaries.
    We outline an optimization algorithm that uses the variational ansatz, how the robustness of the solutions can be increased to account for fluctuations in the couplings, and, finally, how the optimization of single\hyp qubit operations via composite pulses is performed.
    In \cref{sec:results}, we summarize our results showing a significant reduction in circuit duration with respect to the standard decomposition of our target unitaries in terms of two-qubit gates. We furthermore benchmark the quality of our solutions via numerical simulations in a realistic case study: a Magnetic Gradient\hyp Induced Coupling (MAGIC) trapped\hyp ion system~\cite{wunderlich2002conditional} with a realistic noise model. This shows how the short duration of our circuits translate to a fidelity advantage in the presence of noise. \Cref{sec:conclusions} closes the work with a discussion of the main results.
    
    \paragraph*{Connection with other works}\label{sec:literature}
        Before proceeding, let us contextualize the content of our work with respect to the existing literature.
     
        Works on quantum gate synthesis aim at optimizing pulse sequences to achieve the maximum fidelity while looking at the necessary resources relevant to the hardware architecture of interest.
        
        In the literature, often the search has been aimed at pulse sequences containing the smallest number of entangling operations instead of those executing in the shortest time.
        This is the case, e.g., in the existing trapped\hyp ion literature both for laser\hyp driven Paul traps and microwave\hyp driven magnetic gradient traps~\cite{martinez2016compiling,maslov2018use,PhysRevLett.129.230501,ad2026optimisation,nemirovsky2026efficientA,rfgl-6q15}.
        In~\cite{martinez2016compiling}, the focus is on minimizing the number of M\o lmer–S\o rensen~(MS) entangling gates, having at disposal also collective rotations of the qubit register and local rotations around the $Z$-axis.
        In~\cite{maslov2018use,PhysRevLett.129.230501}, global Ising entangling gates are used together with single\hyp qubit gates and ancilla qubits for multi\hyp controlled gate synthesis with \cite{PhysRevA.91.032311} employing the same variational ansatz we use here for the synthesis of \toffoli3 and \toffoli4 gates.
        In~\cite{ad2026optimisation}, the authors present a circuit synthesis and optimization algorithm based on XZ calculus for trapped\hyp ion quantum devices that aims at minimizing the number of entangling gates.
        
        Additionally, other works in the literature have considered a variational ansatz similar to the one we introduce in the following.
        This is the case of the already cited~\cite{maslov2018use,PhysRevLett.129.230501}, but also the more recent works~\cite{singh2025unlocking,Tang_2026}.
        In~\cite{singh2025unlocking}, the expressivity of the variational ansatz is studied in the context of ground state preparation. 
        In~\cite{Tang_2026}, the authors dubbed the same variational ansatz we use in the following the \emph{alternating control\hyp evolution}~(ACE) protocol.
        However, the latter work is not concerned with gate design and mainly focused on a comparison with the GRAPE algorithm and the subsequent reduction in control parameters.
        The ACE protocol is then applied to state preparation tasks with results experimentally benchmarked on an NMR platform.
        
        Moving the focus from the number of entangling gates to the total duration of the control sequence is the focus of the optimal\hyp time control literature (cf.~\cite{PhysRevA.72.042331,PhysRevA.95.042318}).
        The importance of minimizing time has in particular been stressed in \cite{bassler2023synthesis}, which focuses on the minimal time synthesis of global ZZ gates~(GZZ) and furnishes some heuristic on diagonal matrix synthesis. 
        
        Bringing together an ancilla\hyp free variational ansatz as in~\cite{martinez2016compiling,PhysRevA.91.032311} with minimal time synthesis of multi\hyp controlled gates along the lines of~\cite{bassler2023synthesis}, our work sits between the previously discussed literature.
        Furthermore, since in~\cite{bassler2023synthesis}, it is theoretically demonstrated that the system under consideration---Ising all-to-all interaction plus local single qubit rotations---is in general capable of implementing arbitrary multi\hyp qubit gates\footnote{%
            However, finding a valid pulse sequence is in general an NP-hard problem.%
        }, our numerical approach can be applied to the synthesis of generic unitaries.
        We report time\hyp efficient, ancilla\hyp free realizations of \toffoli n gates with $n \leq 5$ that go beyond what was obtained in the aforementioned literature\footnote{%
        The computational cost of the optimization increases with the number
        of qubits. Nevertheless, we have successfully applied our method to
        the synthesis of gates involving up to five qubits using an NVIDIA
        A100 GPU. As a representative example, the optimization of the
        three-qubit Toffoli gate, with 100 parallel initializations with 1000 optimization iterations per loop and exploring circuit depths ranging from 4 to 14 layers, required approximately
        18 minutes of wall-clock time, excluding JIT compilation.%
        }.
        In particular, our solutions have shorter durations compared to the optimal ones reported in~\cite{PhysRevA.91.032311} for the \toffoli3 and \toffoli4 gates.
        This still holds when combining the results in~\cite{PhysRevA.91.032311} with the optimal time GZZ of~\cite{bassler2023synthesis}.
        Moreover, for the simpler problem of equal couplings, our optimizer reaches durations that are comparable with the results obtained in large-scale, time\hyp optimal optimization via GRAPE in~\cite{PhysRevA.72.042331} while employing less pulses with the advantages discussed in \cref{sec:varadvant}.
        The latter comparison also speaks in favor of the time optimality of our solutions. 
        We refer the reader to \cref{tab:allcomparison} for a more detailed comparison with other results in the literature.
        
        Finally, we also develop sequences robust with respect to fluctuations in the coupling matrix and a multi\hyp pulse optimization for single\hyp qubit gates that allows us to account for coherent errors due to common approximations in theoretical models of matter-light interaction, further improving on the quality of the pulse sequences.
        With this comprehensive approach we go beyond what was presented in the aforementioned literature in the direction of fully implementable, robust, and fast solutions.
    
\section{System of interest}\label{sec:magic}
    We consider an $N$-qubit system with all-to-all connectivity described by the Ising-like interaction Hamiltonian 
    \begin{equation}\label{eq:zzham}
        H_{\text{int}} = - \frac\hbar2 \sum_{i < j} J_{i, j} \sigma_{\mathrm z}^{(i)} \sigma_{\mathrm z}^{(j)},
    \end{equation}
    where~$J$ is the symmetric coupling matrix.
    We furthermore assume individual control of the qubits via pulses allowing us to perform single qubit rotations.
    In several system of interest this level of control is commonly accessible and modeled by a Hamiltonian describing the interaction of a control field on resonance with qubit~$k$ that, in the same frame as the Ising-like Hamiltonian, takes the form 
    \begin{equation}
        H_{\text{Rabi}}^{(k)}
        = \frac{\hbar \Omega}{2} \Bigl(
            \sigma_{\mathrm x}^{(k)} \cos\phi + \sigma_{\mathrm y}^{(k)} \sin\phi
        \Bigr)\text.
        \label{eq:rabi}
    \end{equation}
    Note that this is the typical approximate form of a dipolar coupling between a two-level system and an electromagnetic field in the rotating wave approximation~(RWA).
    Driving Hamiltonians of this form are encountered in the literature of numerous hardware platforms like NMR systems, trapped ions, and solid state qubits.
    We stress that the control landscape that we consider is independent of the approximations leading to \cref{eq:rabi}: we assume that single qubit rotations can be performed on the individual qubits without explicitly relying on the specific model Hamiltonian.
    
    The Ising~coupling and resonant excitation of the qubit transitions, together with the assumption that we are free to individually address several qubits at the same time, give rise to a control landscape with single\hyp qubit rotations around axes contained in the $xy$-plane of the Bloch sphere.
    This is analogous to the one present in NMR systems~\cite{PhysRevA.72.042331}, for which optimal control protocols have been extensively investigated.
    While conceptually, we think of our local operations as instantaneous---an assumption that is physically supported in many systems and several works in the literature~\cite{PhysRevA.66.012305,martinez2016compiling,preti2024hybrid,devra2018efficient} which offer a high Rabi frequency compared to the couplings, $\Omega \gg \max(\abs{J_{i, j}})$---this is by no means necessary.
    Instead, we note that our numerical optimization can be viewed as a two\hyp stage process.
    In the first stage, it delivers a sequence of gates that have to be realized \emph{somehow}, agnostic of any kind of physical implementation; in the second stage, the composite optimization in \cref{sec:composite} delivers the actual pulse sequences that make this work.

\section{Multi\hyp qubit gate variational optimization}\label{sec:multiqubit-gates}
    In the following, we first introduce the variational circuit ansatz that we use for multi\hyp qubit gate optimization in~\cref{sec:varansatz}, followed by the optimization algorithm in~\cref{sec:oproutine}.
    We then discuss how to make the pulse sequences robust to fluctuations in the coupling constants in~\cref{sec:robustness} and, in~\cref{sec:composite}, how other coherent error sources stemming from off-resonant interactions can be mitigated via composite pulses.
    
    Our optimization proceeds in three steps:
    first, we maximize a quality function for achieving the desired target---here we focus on gate synthesis, but the method can be applied to other tasks like population transfer and state preparation;
    second, we either select among various high\hyp quality solutions found in step one or further optimize them for the shortest duration;
    finally, we compress the best solutions to shallower circuits without substantially altering duration and quality.
    Our method hinges on the use of parameterized circuits tailored to the interaction geometry and its implementation relies on fast autodifferentiation routines in JAX\footnote{%
        See also~\cite{PhysRevA.99.052327,PhysRevA.95.042318} for optimal control methods highlighting the benefits of autodifferentiation routines.%
    }~\cite{jax2018github}.
    
    \subsection{Variational ansatz}\label{sec:varansatz}
\begin{figure}[b!]
        	\centering
        	\begin{tikzpicture}
        	    \begin{yquant}[register/separation=3mm, operator/separation=3mm]
    	            qubit {} q[3];
    	            \enclose["Layer 1"] {
    	                box {$U_{\text{delay}}(T_1)$} (-);
    	                box {$\Rot(\phi_{\The\numexpr\idx+1\relax},
                                   \theta_{\The\numexpr\idx+1\relax},
                                   \omega_{\The\numexpr\idx+1\relax})$} -;
    	            }
    	            box {} (-);
    	            box {} -;
    	            box {} (-);
    	            box {} -;
        	    \end{yquant}
        	\end{tikzpicture}
        	\caption{Structure of the variational circuit with generalized rotations for the optimization of the \toffoli3.}
        	\label{fig:variational_ansatz}
        \end{figure}
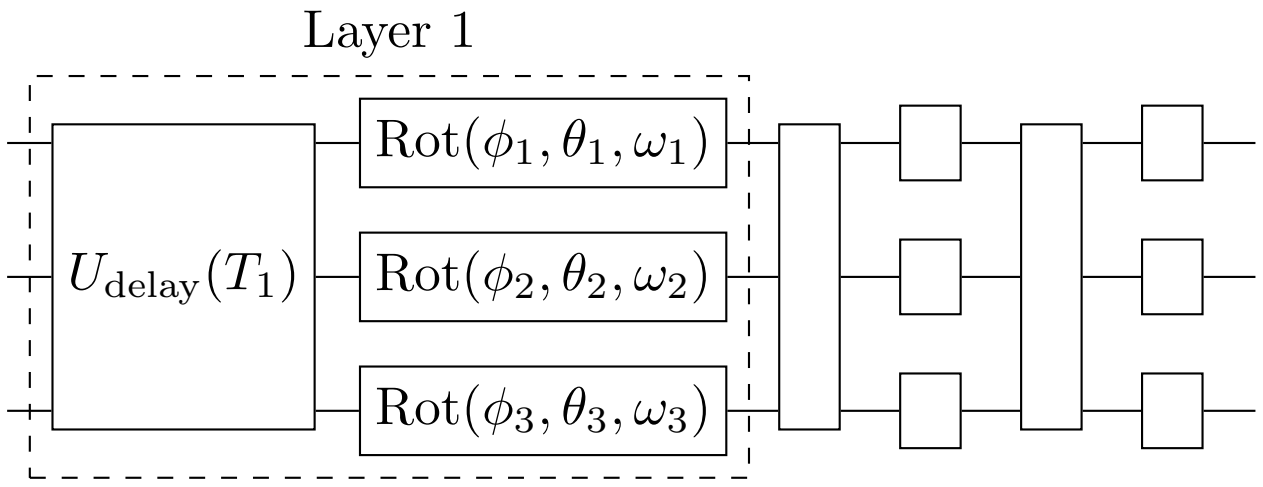

        We use parametrized quantum circuits consisting of parametrized unitary operations as ansatz for our optimization~\cite{martinez2016compiling,PhysRevA.91.032311,Tang_2026}.
        In particular, we employ a circuit $V_L(\vec\alpha)$, with $\vec\alpha$ a vector of parameters, composed of $L$~layers, each one built out of one delay gate and single\hyp qubit gates (see \cref{fig:variational_ansatz}).
        Delay gates are multi\hyp qubit gates implemented by the drift Ising~Hamiltonian $H_{\text{int}}$ from \cref{eq:zzham} in the absence of driving fields, i.e., 
        \begin{equation}
            U_{\text{delay}}
            = \ee^{-\frac{\ii}{\hbar} H_{\text{int}} t},
        \end{equation}
        where $t$ is the physical gate duration.
        For each layer, we choose the single\hyp qubit gates to be generalized rotations, given by 
        \begin{equation}
            \Rot(\phi, \theta, \omega)
            = R_{\mathrm z}(\omega + \pi/2) R_{\mathrm x}(\theta) R_{\mathrm z}(\phi - \pi/2)
        \end{equation}
        in terms of single\hyp qubit rotations $R_{\mathrm x \, \text(\mathrm z\text)}(\theta) = \ee^{-\ii \theta\sigma_{\mathrm x \, \text(\mathrm z\text)}/2}$.
        We can express these operations in terms of physical pulses.
        For a system that is driven via resonant pulses acting on different single qubits and implemented via the control Hamiltonian $H^{(j)}_{\text{Rabi}}$ defined in \cref{eq:rabi}, on each qubit we have instantaneous pulses given by
        \begin{equation}\label{eq:idealpulse}
            U_{\text{pulse}}(\theta, \phi)
            \approx \exp\left\{ -\ii \frac{\theta}{2} \bigl(\sigma_{\mathrm x} \cos\phi +
                                                            \sigma_{\mathrm y} \sin\phi \bigr)
                        \right\}\text.
        \end{equation}
        Thus, we can express the generalized rotations in terms of physical pulses via
        \begin{equation}
        	\Rot(\phi, \theta, \omega)
        	= R_\mathrm z(\omega + \phi) U_{\text{pulse}}(\theta, \pi/2 - \phi)\text.
        	\label{eq:rotphys}
        \end{equation}
        The $R_{\mathrm z}$ rotations in \cref{eq:rotphys} can then be pushed at the end of the circuit and realized as virtual, ideal rotations\footnote{%
            If measurements in a basis different from the computational one need to be performed, obviously the phases of the pulses used in the change of basis have to be modified appropriately.
            Alternatively, the last layer of $R_{\mathrm z}$ rotations defining the multi\hyp qubit gate of interest can be realized physically with three pulses for each rotation thanks to $R_{\mathrm z}(\theta) = R_{\mathrm y}(-\pi/2) R_{\mathrm x}(\theta) R_{\mathrm y}(\pi/2)$.%
        }, since they commute with the delay gates and can be easily commuted with the pulses using qubit rotation commutation rules.
        
        The parameters $\vec\alpha$ are the collection of free evolution times\footnote{%
            We use the square root of the time as an optimization parameter in order to avoid negative times.%
        } and angle parameters for the single\hyp qubit gates.
        The circuit ansatz that we employ is parametrized by $3n$ generalized rotation parameters, where $n$~is the number of qubits over which the gate of interest acts, plus one free evolution time for each layer, leading to a total of $(3n +1) N_{\text{layers}}$ parameters.
        It should be noted that by using \cref{eq:rotphys} and moving all the $R_{\mathrm z}$ residual rotations to the end of the circuit, an equivalent variational circuit is obtained with $(2n +1) N_{\text{layers}} + n \leq (3n +1) N_{\text{layers}}$ parameters.
        While using this second ansatz with less parameters could seem preferable for large numbers of qubits and layers, in our numerical experiments we have empirically noticed that the form with generalized rotations performs better in terms of fidelity and physical duration of the solutions.
        
        \phantomsection\label{sec:varadvant}
        Before proceeding further, let us compare our ansatz, and the associated optimization problem, with GRAPE~\cite{KHANEJA2005296}, one of the most prominent algorithms used in optimal quantum control (see also~\cite{Tang_2026}).
        In GRAPE, the total time evolution~$T$ is split into $M$ equal time intervals during which single qubit rotations are executed on all qubits.
        It should be noted that, while a valid approach, GRAPE in its standard formulation would entail
        \begin{enumerate}
            \item accounting for a large number of optimization parameters, i.e., phase and Rabi frequency of each pulse totaling $2n M$ for $M \gg 1$;
            \item introducing bounds and constraints on the magnitude and speed of these variations in GRAPE, as frequent/large variations of the Rabi frequency away from calibrated values may not be ideal for system stability.
        \end{enumerate}
        Finally, our variational ansatz including delay gates allows the seamless use of known simultaneous dynamical decoupling~(DD) sequences that can increase the coherence time without spoiling the free evolution induced by the Ising interaction~\cite{PhysRevLett.110.200501}.
        These DD sequences can be added \textit{a posteriori}, on top of the layered structure that we optimize, during the free evolution periods.
        In principle GRAPE, or similar methods, could be used to design dynamically corrected gates that are insensitive to  noise~\cite{khodjasteh2009dynamical,khodjasteh2009dynamically,khodjasteh2012automated,khodjasteh2010arbitrarily,PhysRevLett.132.193801}.
        However, this would in general requires a detailed model of the environment and its inclusion in the pulse sequence optimization---which can become rapidly impractical due to the exponential scaling of the Hilbert space dimension.
        Thus, our approach retains the advantage of a relatively inexpensive optimization procedure combined with the simple application of known empirically successful DD sequences.
        
        A comparison in terms of circuit duration with literature results using GRAPE is presented in \cref{app:comparisons}.
    
    \subsection{Optimization routine}\label{sec:oproutine}
        In this work, we focus on the AQC of multi\hyp qubit controlled gates.
        In particular, we consider the \toffoli n gates with $n \in \{ 3, 4, 5 \}$ and controls on the first $n -1$ qubits in a system of $N=n$ qubits as main targets.
        However, it should be stressed that the optimization framework that we use can be applied to different unitary targets (cf.~\cref{app:comparisons}).
        It is also possible to lift the restriction $N = n$; if the system in question features an always\hyp on interaction that cannot selectively be disabled by native means (such as recoding to states that do not participate in the interaction~\cite{2016SciA....2E0093P}), this is made possible by
        \begin{enumerate}
            \item employing $\sigma_{\mathrm x}$~pulses that selectively decouple some of the qubits by way of dynamical decoupling~\cite{2016SciA....2E0093P}, or
            \item directly tensoring the optimization target with identities.
        \end{enumerate}
        
        In line with the literature (see e.g.,~\cite{PhysRevA.91.042340,PhysRevLett.124.220501,PhysRevA.72.042331}), we choose as figure of merit to optimize the trace fidelity defined as
        \begin{equation}
            F_{\mathrm g}\bigl(U_{\text{target}}, V_L(\vec\alpha)\bigr)
            \coloneq \frac{1}{2^N} \Abs\mbig{\Tr\bigl[U_{\text{target}}^\dag V_L(\vec\alpha)\bigr]}\text,
            \label{eq:gatefid}
        \end{equation}
        where $N$ is the number of qubits and $U_{\text{target}}$ is the unitary target that we aim at synthesizing.
        Note that the gate fidelity in \cref{eq:gatefid} 
        is straightforwardly related to the process fidelity~$\mathcal F$ via $\mathcal F = F_{\mathrm g}^2$ and thus, in turn, to the average gate fidelity via $F_{\text{avg}} = (2^N \mathcal F +1) / (2^N +1)$~\cite{horodecki1999general,nielsen2002simple}.
        
        \begin{algorithm*}[htbp]
            \caption{Optimization algorithm}
            \label{alg:optimization}
            \algrenewcommand\algorithmicprocedure{\bfseries Case}
            \begin{algorithmic}[1]
                \setstretch{1.2}
                \linewidth=\dimexpr\linewidth-1.7em\relax 
                \makeatletter
                \Require Quality function $q(\vec\alpha) \equiv q_{L(\vec\alpha)}(\vec\alpha)$ such as gate fidelity, state fidelity, averaged fidelity as in \cref{eq:rfid}, ...
                \Require Physically motivated thresholds $q_{\text{min}}$ and $t_\epsilon$ (shortest non\hyp negligible delay)
                \Require Interval of layer lengths~$\mathcal L$, number of repetitions per length~$R$
                
                \Function{SingleOptimization}{number of layers~$L$}
                    \Staten \algorithmicrequire{} Stopping criteria $N_{\text{steps}}$, $\epsilon_{\text{max}}$, $\Delta_{\text{cost}}$, $\Delta_{\text{grad}}$
                    \Staten \algorithmicrequire{} Learning rate $r \gets -0.01$, momentum $b_1 \gets 0.97$, physically motivated initial duration bound $t_0$
                    \Staten \textbf{Optimization problem:} $\max_{\vec{\alpha}} q(\vec\alpha)$
                    \State Generate random $\vec\alpha_0 \gets \mbigl[ \bigl( \sqrt{t_i}, \phi_{n, i}, \theta_{n, i}, \omega_{n, i} \bigr) \in \bigl[\qty{0}{\second^{1/2}}, \sqrt{t_0}\bigr] \times [0, 2\pi)^3$ \\
                        \hphantom{Generate random $\vec\alpha_0 \gets \mbigl[$}%
                        \textbf{for} $(n, i) \in \{ 1, \dotsc, N \} \times \{ 1, \dotsc, L \} \mbigr]$.
                        \Comment{Initialize parameters}
                    \For{$k \gets 0$ \textbf{to} $N_{\text{steps}} -1$}
                        \State Update parameters:
                            $\vec\alpha_{k +1} \gets \operatorname{ADAM-step}\bigl(\vec\alpha_k, \nabla q(\vec\alpha_k); r, b_1\bigr)$
                            \Comment{Use autodifferentiation for $\nabla q$}
                        \If{$1 - q(\vec\alpha_{k +1}) \leq \epsilon_{\max}$
                            \textbf{or} 
                            $\Abs\big{q(\vec\alpha_{k +1}) - q(\vec\alpha_k)} < \Delta_{\text{cost}}$
                            \textbf{or} 
                            $\Norm\big{\nabla q(\vec\alpha_{k +1}) - \nabla q(\vec\alpha_k)} < \Delta_{\text{grad}}$}
                            \State \Return $\vec\alpha_{k +1}$
                        \EndIf
                    \EndFor
                    \State \Return nothing
                \EndFunction
                
                \vskip1em 
                \Function{ImproveSolution}{initial solution $\vec\alpha_0$}
                    \Staten \algorithmicrequire{} Learning rate $\eta \gets -r$, fidelity margin $\Delta$, correction strength $\kappa$, maximum iterations $K$
                    \Staten \textbf{Optimization problem:} $\min_{\vec\alpha} T(\vec\alpha)$ subject to $q(\vec{\alpha}) \geq q_{\text{min}}$
                    \For{$k \gets 0$ \textbf{to} $K -1$}
                        \State $q_k \gets q(\vec\alpha_k)$
                            \Comment{Evaluate objective}
                        \State $\vec g_T \gets \nabla T(\vec\alpha_k)$, $\vec g_q \gets \nabla q(\vec\alpha_k)$
                            \Comment{Compute gradients}
                        \If{$\mathcal F_k \geq q_{\text{min}}+\Delta$}
                            \State $\vec g \gets \vec g_T$
                                \Comment{Unconstrained time minimization}
                        \Else
                            \State $\vec g \gets \vec g_T - \frac{\vec g_T^\top \vec g_q}{\norm{\vec g_q}_2^2} \vec g_q$
                                \Comment{Gradient projection}
                        \EndIf
                        \State $v_k \gets \max(0, q_{\text{min}} - \mathcal F_k)$
                        \State $\vec g \gets \vec g - \kappa v_k \vec g_q$
                            \Comment{Fidelity restoration}
                        \State $\vec\alpha_{k+1} \gets \operatorname{ADAM-step}(\vec\alpha_k, \vec g; \eta, b_1)$
                    \EndFor
                    \State \Return $\vec\alpha_K$
                \EndFunction
                  
                \vskip1em 
                \LComment{Main (outer) optimization routine using multistart}
                \State $\mathcal X \gets \bigl\{ \vec\alpha \coloneq \operatorname{\textsc{SingleOptimization}}(L) \text{ \textbf{if }} q(\vec\alpha) \geq q_{\text{min}} \mid L \in \mathcal L, R\text{ times} \bigr\}$
                    \Comment{Define candidate solution set}
                \State $T(\vec\alpha) \gets \sum_i t_i(\vec\alpha)$
                    \Comment{Define secondary objective}
        
                \Procedure{1: \normalfont Select the solution with the shortest secondary objective}{}
                    \State $\vec{\alpha}^\star \gets \argmin_{\vec\alpha \in \mathcal X} T(\vec\alpha)$
                \EndProcedure
                \Procedure{2: \normalfont Quality-constrained time optimization with gradient‑projection and feasibility‑recovery term}{}\normalfont
                    \State $\vec\alpha^\star \gets \argmin_{\vec\alpha_{\mathrm I} \in \{ \operatorname{\textsc{ImproveSolution}}(\vec\alpha) \mid \vec\alpha \in \mathcal X \}} T(\vec\alpha_{\mathrm I})$
                \EndProcedure

                \State Merge layers of $\vec\alpha^\star$ whose duration is negligible, i.e., less than $t_\epsilon$, giving $\vec\alpha^{\star\star}$
                    \Comment{Circuit compression}
                \State \Return
                    optimized parameters $\vec\alpha^{\star\star}$,
                    total duration $T(\vec\alpha^{\star\star})$,
                    and final quality $q(\vec\alpha^{\star\star})$.
            \end{algorithmic}
        \end{algorithm*}
        
        The optimization follows the blueprint in \cref{alg:optimization}.
        In a nutshell, we fix the number of layers~$L$, starting from few layers up to a maximum of $L_{\text{max}}$.
        For each $L$, we perform an iterative maximization of the figure of merit.
        This is done by the first\hyp order algorithm ADAM (Adaptive Moment Estimation)~\cite{kingma2014adam}, exploiting the autodifferentiation capabilities of JAX~\cite{jax2018github}.
        For this, the implementation relies on the Optax library~\cite{deepmind2020jax}.
        
        We define several thresholds for the stopping criteria of the optimization.
        In particular, we specify:
        \begin{subequations}
            \begin{itemize}
                \multlinegap=\leftmargini
                \item the maximum number of iterations for each optimization $N_{\text{steps}}$,
                \item the maximum admissible error (minimum admissible value of the figure of merit)
                    \begin{equation}
                       \epsilon_{\text{max}}
                       \coloneq 1 - F_{\mathrm g}\bigl(U_{\text{target}}, V_L(\vec\alpha)\bigr)\text,
                   \end{equation}
                \item the minimum change of the figure of merit between two iterations
                    \begin{multline}
                        \Delta_{\text{cost}}
                        \coloneq \mbigl\lvert
                            F_{\mathrm g}\bigl(U_{\text{target}}, V_L(\vec\alpha_{k +1})\bigr) \\*[-1mm]
                            - F_{\mathrm g}\bigl(U_{\text{target}}, V_L(\vec\alpha_k)\bigr)
                        \mbigr\rvert\text,
                   \end{multline}
                \item and the minimum gradient change for the gradient of the figure of merit between two iterations
                    \begin{multline}
                        \Delta_{\text{grad}}
                        \coloneq \mbigl\lVert
                            \nabla F_{\mathrm g}\bigl(U_{\text{target}}, V_L(\vec\alpha_{k +1})\bigr) \\*[-1mm]
                            - \nabla F_{\mathrm g}\bigl(U_{\text{target}}, V_L(\vec\alpha_k)\bigr)
                        \mbigr\rVert\text.
                    \end{multline}
            \end{itemize}
        \end{subequations}
        
        We then run several simulations for each configuration of fixed number of layers.
        The initial values of the parameters we want to optimize are either generated randomly, with delay gate times restricted to be well below $1/\Omega$---in our numerical experiments we choose the initial duration $t_0\sim\qty{e-8}{\second}$---or, alternatively, we employ a multistart approach inspired by the TikTak algorithm~\cite{arnoud2019benchmarking}.
        Note that the choice of initial delay times is made in the hope that the optimization will favor short-time high\hyp fidelity realizations of the target.
        This could also be imposed more systematically by bounds on the delay times and/or penalty terms for solutions with long times.
        However, in our numerical experiments we have empirically observed that the unconstrained optimization reaches better solutions overall.
        
        The optimization proceeds while keeping track of the parameters at each step, until at least one of the stopping criteria is satisfied.
        Finally, the physical duration of each optimized circuit is calculated by adding up the duration of the delay gates and the solution with the shortest duration is chosen from the repository of the high\hyp quality solutions obtained.
        
        Alternatively, we also investigated using a lexicographic approach: using the high-fidelity solutions found as warm start for a second optimization stage where the objective function is the total circuit duration. 
        This second stage is formulated as a constrained optimization problem
        \begin{equation}
            \vec\alpha^\star = \argmin_{\vec\alpha}\; T(\vec\alpha) \quad \text{s.t.} \quad F_{\mathrm g}(\vec\alpha^\star) \ge \mathcal{F}_{\text{min}},
        \end{equation}
        in which the gate duration is minimized while maintaining the gate fidelity above a prescribed threshold $\mathcal{F}_{\text{min}}$.
        To account for the fidelity constraint, we employ a gradient‑projection scheme with a feasibility\hyp recovery term~\cite{doi:10.1137/0108011}.
        At each optimization iteration, the gradients of the total gate duration and unitary fidelity are evaluated with respect to the circuit parameters. When the fidelity is safely above the threshold, $F_{\mathrm g} \geq \mathcal{F}_{\text{min}} + \Delta$ with $\Delta$ the allowed margin, the optimization proceeds along the unconstrained time gradient $\nabla_{\vec\alpha_k} T$.
        As the fidelity approaches the prescribed threshold, the time gradient is projected onto the hyperplane orthogonal to the fidelity gradient, thereby eliminating its first order contribution to the fidelity variation.
        To account for potential violations of the fidelity constraint, a correction proportional to the fidelity deficit $\max\bigl(0, \mathcal{F}_{\text{min}} - F_{\mathrm g}(\vec\alpha_k)\bigr)$ is introduced.
        The recovery correction points along $+\nabla F_{\mathrm g}$, scaled by the deficit and a recovery coefficient $\kappa > 0$.
        This correction promotes the recovery of the fidelity when the optimization trajectory enters the infeasible region.
        The procedure therefore combines gate duration minimization with local fidelity preservation and an adaptive fidelity restoration mechanism. Empirically we have observed that, for the specific cases analyzed this second optimization method produces marginal improvements in the time duration of the solutions.
        
        Finally, irrespective of the strategy chosen, in a post\hyp processing step we eliminate short delay gates ($t_i < t_\epsilon$) that do not impact the quality of the circuit and merge the corresponding single\hyp qubit gates layers. This leads, in general, to a compression of the optimized circuit, which reduces its depth.
        
    \subsection{Robustness}\label{sec:robustness}
        In realistic quantum systems, the spin--spin couplings between the physical qubits are not, in general, perfectly stable over time.
        As a result, the effective coupling constants deviate from their nominal values such that a variational quantum gate optimized under the assumption of ideal (nominal) couplings may suffer a significant degradation in fidelity when implemented on hardware.
        
        To account for these imperfections, we treat the coupling constants as random variables with Gaussian fluctuations~\cite{dong2015sampling,propson2022robust} around the nominal values~$J_{i, j}^{(0)}$,
        \begin{equation}
            J_{i, j}
            = J_{i, j}^{(0)} \bigl(1 +\xi_{i, j} \bigr)\text,
            \qquad
            \xi_{i, j} \sim \mathcal N(0, \sigma)\text.
        \end{equation}
        Here, $\sigma$~characterizes the relative noise amplitude. 
        
        For each realization of the coupling matrix~$J$, a corresponding Hamiltonian $H(J)$ is constructed and used to compute the resulting unitary evolution.
        Then at each iteration of the parameter optimization, multiple independent realizations of the coupling constants are sampled from the Gaussian noise model.
        The loss function is defined as the average fidelity over these samples (see e.g.,~\cite{PhysRevA.89.023402,ball2021software,ge2021risk,koch2022quantum,ma2025machine} and references therein),
        \begin{equation}\label{eq:rfid}
            \bar F(\vec\alpha)
            = \frac1K \sum_{k = 1}^K F_{\mathrm g}\Bigl(
                  U_{\text{target}},
                  V_L\mbigl(\vec\alpha; H_{\text{int}}\bigl(J^{(k)}\bigr) \mbigr)
              \Bigr)\text,
        \end{equation}
        where $\vec\alpha$ denotes the set of variational parameters, $J^{(k)}$~is the $k$\textsuperscript{th} sampled realization of the coupling constants, $K$~is the number of coupling samples per optimization step, $H_{\text{int}}\bigl(J^{(k)}\bigr)$~is the Ising~interaction with the sampled coupling constants, and we have made explicit the dependence of $V_L$ on the specific Ising~interaction Hamiltonian.
        The parameters are updated using the ADAM optimizer, with gradients computed via automatic differentiation of the averaged loss function. 
        
        Note that here, instead of starting the robust optimization from scratch, we leverage the results obtained with the nominal couplings as a warm start for the robust optimization.

        In the following, to quantify the robustness of solutions coming from the optimization---with or without the robust optimization routine---optimized parameter sets are evaluated under $J$\hyp coupling fluctuations.
        For each parameter set~$\vec\alpha$, a number $K\gg 1$ of independent coupling realizations, $J(k)$, are sampled and the corresponding fidelities are computed:
        \begin{equation}
            F^{(k)}
            = F_{\mathrm g}\Bigl(U_{\text{target}}, V_L\mbigl(\vec\alpha; H_{\text{int}}\bigl(J^{(k)}\bigr)\mbigr)\Bigr)
        \end{equation}
        for $k \in 1, \dotsc, K$.
        This procedure yields an empirical fidelity distribution for each parameter set, characterizing its performance under stochastic coupling fluctuations.
        Robustness is then assessed using statistical metrics derived from these distributions.
        In particular, we look at the mean fidelity $\mathbb E[F]$ and standard deviation as well as the lower quantiles (e.g., the fifth percentile~$q_{\qty{5}{\percent}}$).
        Lower quantiles are particularly informative, as they quantify the degradation in the worst\hyp performing fraction of realizations and therefore directly reflect the sensitivity of the gate to parameter fluctuations.
        Since the robust solution is obtained by optimizing under fluctuations of the coupling constants, we expect it to exhibit reduced sensitivity to such perturbations.
        In practice, this manifests as a suppression of the left tail of the fidelity distribution, an increase in lower quantiles, and in many cases, a narrower distribution compared to the performance of the non-robust solution.
        The assessment of the robustness is repeated for different magnitudes of the fluctuations.
        In this way, we are able to show for which level of noise the robust optimization outperforms a noiseless one.
    
    \subsection{Composite pulse optimization of single\hyp qubit pulses}\label{sec:composite}
        In deriving the interaction Hamiltonian in \cref{eq:rabi}, several approximations are usually made, like the already cited RWA or the fact that off\hyp resonant contributions are neglected.
        The latter can give rise to over\discretionary{-/}{}{-/}under\hyp rotations of the qubit state and to correlations between the qubits (cross-talk) that can substantially degrade the quality of fast single-qubit gates.
        Here we tackle this problem by trading a single pulse, resonant exactly with the one qubit on which it should implement a certain unitary, into a composite pulse sequence on all qubits~\cite{kabytayev2014robustness,kukita2022general}.
        
        While the method that we develop is not restricted to a specific system, a concrete example is needed in order to discuss it.
        We consider here a system of trapped ${}^{171}\text{Yb}^+$ ions using the Magnetic Gradient\hyp Induced Coupling (MAGIC) scheme~\cite{wunderlich2002conditional}, where the ions are subject to a magnetic gradient---leading to a coupling between external and internal degrees of freedom without the need of laser driving fields.
        In \cref{app:magic}, we give a self\hyp contained derivation of the Ising-type coupling Hamiltonian as well as the interaction Hamiltonian between the ion string and microwave~(mw) radiation driving the magnetic dipole transitions between the qubit levels of interest. 
        The Ising-like interaction Hamiltonian takes the same form as in \cref{eq:zzham}, where an explicit expression for the coupling matrix~$J$ is given in \cref{app:magic:2q}.
        In the same frame as the Ising-like Hamiltonian, the Hamiltonian describing the interaction of the ion string with mw radiation driving the magnetic dipole transitions between the qubit levels of qubit $k$ takes the form of \cref{eq:rabi}.
        In the derivation, it arises as the resonant carrier Hamiltonian in the interaction picture and after performing an RWA.
        
        Following the lines of \cref{app:magic:em}, several approximations are made.
        While every such approximation leads to a degradation of the system description, some of them have much larger impacts than others.
        The most important one is certainly neglecting the off\hyp resonant contributions in \cref{eq:hrwa}.
        The carrier Hamiltonian that takes into account both resonant and off\hyp resonant contributions from a single pulse---the full \cref{eq:hrwa} instead just the first line---on ion~$j$ can be written as
        \begin{equation}
            H_{\text{carrier}}^{(j)}(t)
            = \frac{\hbar \Omega}{2} \mbigl(
                  \sigma_+^{(j)} \ee^{-\ii \Delta_j t + \ii \phi_j} + 
                  \sigma_-^{(j)} \ee^{\ii \Delta_j t - \ii \phi_j}
              \mbigr)\text.
        \end{equation}
        However, off\hyp resonance means that $\Delta_j \neq 0$, so clearly, this Hamiltonian is no longer time\hyp independent.
        An efficient simulation of the dynamics therefore cannot rely on a simple exponentiation $\ee^{-\ii H_{\text{carrier}} t}$ and requires some other means.
        \begin{subequations}
            The Magnus expansion~\cite{blanes2009magnus} stands out for preserving the unitary nature of the dynamics: the unitary time evolution operator $U(t_1, t_0)$ associated to a time\hyp dependent Hamiltonian~$H(t)$ in a time interval $[t_0, t_1]$ is assumed to be of form
            \begin{equation}
                U = \ee^{-\frac\ii\hbar (t_1 - t_0) \sum_{\ell = 0}^\infty \bar H_\ell}\text.
            \end{equation}
            The zeroth\hyp order term is simply the normalized integral of the Hamiltonian over the time interval:
            \begin{equation}
                \bar H_0
                = -\frac{1}{t_1 - t_0} \int_{t_0}^{t_1} H(t) \dd t
            \end{equation}
            so that
            \begin{widetext}\vspace*{-1cm}
                \begin{equation}
                    \bar H_{\text{carrier}, 0}^{(j)}
                    = \frac{\hbar\Omega}{2} \begin{dcases}
                        \sigma_+^{(j)} \ee^{\ii \phi_j} + \sigma_-^{(j)} \ee^{-\ii \phi_j}
                        & \Delta_j = 0 \\
                        \sigma_+^{(j)} \frac{\ee^{-\ii \Delta_j t_1} - \ee^{-\ii \Delta_j t_0}}{-\ii \Delta_j (t_1 - t_0)} \ee^{\ii \phi_j}
                        + \sigma_-^{(j)} \frac{\ee^{\ii \Delta_j t_1} - \ee^{\ii \Delta_j t_0}}{\ii \Delta_j (t_1 - t_0)} \ee^{-\ii \phi_j}
                        & \Delta_j \neq 0\text.
                    \end{dcases}
                \end{equation}
                All higher orders are, expectedly, zero, for the resonant case.
                In the case of off\hyp resonance, a commutator contribution arises from
                \begin{gather}
                    \bar H_1
                    = \frac{1}{2\ii\hbar (t_1 - t_0)} \int_{t_0}^{t_1} \int_{t_0}^t \Comm\big{H(t)}{H(t')} \dd t' \dd t\text, \\
                    \Rightarrow \bar H_{\text{carrier}, 1}^{(j)}
                    = \frac\hbar4 \frac{\Omega_j^2}{\Delta_j} \Bigl(
                        1 - \operatorname{sinc}\bigl((t_1 - t_0) \Delta_j\bigr)
                      \Bigr)\sigma_{\mathrm z}^{(j)}\text.
                \end{gather}
            \end{widetext}
        \end{subequations}
        where $\operatorname{sinc} x = \frac{\sin x}{x}$.
        The first part of this order is the AC~Stark shift, which is of a magnitude comparable to the zeroth order off\hyp resonant contribution.
        Whether the second part of this order is negligible is very dependent on the interplay between the pulse duration and the detuning.
        For typical megahertz detunings and microsecond pulse lengths, $(t_1 - t_0) \Delta_j \sim \numrange{1}{10}$, the full expression should be kept.
        
        It is important to realize that while both the zeroth\hyp order off\hyp resonant contribution as well as the AC~Stark shift are contaminating the ``simple'' Hamiltonian in undesirable ways, they are purely closed\hyp system single\hyp qubit terms, leading to a very predictable change in the unitary dynamics.
        Therefore, it is possible to account for them using engineered Hamiltonian dynamics.
        It was previously suggested \cite{Piltz2016} that, due to the periodicity of the resulting evolution, one might be able to select the interaction duration~$t_1 - t_0$ in such a way that the undesired terms vanish automatically.
        While this is indeed possible for a very small system of just two or three ions, finding acceptable durations that are commensurable with all the various periods appearing due to the global interaction is impossible in practice, in particular, if we want to stick to the simple model of a linear magnetic field gradient instead of trying to engineer a custom\hyp made magnetic field just for this purpose.
        Here, we take a different approach and split the application of a single microwave pulse, resonant exactly with the one ion on which it should implement a certain unitary, into a composite pulse sequence on each ion.
        In order not to invalidate the assumption that the global ZZ~interaction is negligible during pulses, we demand that the total time of the pulse sequence be comparable or less than the one of original single pulse.
        Numerically optimizing the gate fidelity just with respect to the coherent errors mentioned previously allows to derive sequences of just three or four pulses per ion, which allow to implement \emph{any} product of single\hyp qubit unitaries that work perfectly under (and because of) the influence of these off\hyp resonant effects.
        
        Of course, a perfect implementation is possible only if the system parameters are known accurately beforehand, so everything that was said in \cref{sec:robustness} also applies here: optimizing over the average of many stochastic trajectories allows to derive robust (but non\hyp perfect) pulses.
        
        We use this approach as a building block: the optimization that was described before this section pretends that none of the off\hyp resonant effects exist.
        The final pulses are then post\hyp processed individually using the optimization procedure introduced here, splitting them into composite pulses, automatically taking into account the coherent errors due to off\hyp resonance.

\section{Results}\label{sec:results}
    We perform numerical experiments for the optimization of \toffoli n gates with $n \in \{ 3, 4, 5 \}$.
    This is done by considering the closed quantum dynamics defined by the Ising Hamiltonian in \cref{eq:zzham} with instantaneous single\hyp qubit rotations according to \cref{eq:idealpulse}. We furthermore account for coupling constant fluctuations for robustness.
        
    For concreteness, we consider the $J$\hyp coupling matrix of trapped ions in the MAGIC scheme introduced before (cf.~\cref{app:magic} for further details). In particular, we consider the couplings that arise by trapping $n$~ions in a linear trap with trap frequency $\nu_1 = 2\pi \times \qty{130}{\kilo\hertz}$, a magnetic gradient of $B_1 = \qty{19}{\tesla\per\meter}$, and a magnetic bias of $B_0 = \qty{1.9}{\milli\tesla}$.
    The (nominal) $J$\hyp coupling matrices, given these parameters, are in unit \unit{\hertz}, cf.~\cref{eq:jcouplings},
    \begin{align*}
        J_{n = 3}
        & = \begin{bmatrix}
            0      & 251.66 & 178.26 \\
            251.66 & 0      & 251.66 \\
            178.26 & 251.66 & 0
        \end{bmatrix}\!\text, \\
        J_{n = 4}
        & = \begin{bmatrix}
            0      & 218.44 & 159.19 & 124.65 \\
            218.44 & 0      & 208.95 & 159.19 \\
            159.19 & 208.95 & 0      & 218.44 \\
            124.65 & 159.19 & 218.44 & 0
        \end{bmatrix}\!\text, \\
        J_{n = 5}
        & = \begin{bmatrix}
            0      & 195.28 & 144.28 & 115.67 & 95.26 \\
            195.28 & 0      & 181.77 & 142.12 & 115.67 \\
            144.28 & 181.77 & 0      & 181.77 & 144.28 \\
            115.67 & 142.12 & 181.77 & 0      & 195.28 \\
             95.26 & 115.67 & 144.28 & 195.28 & 0
        \end{bmatrix}\!\text.
    \end{align*}
    Furthermore, we consider a Rabi frequency for the mw drive of $\Omega \sim 2\pi \times \qty{25}{\kilo\hertz}$ such that the condition $\Omega \gg \max(J_{i, j})$ is respected.
    
    An observation is in order. 
    The pulse sequences that we find can be seamlessly adapted to different values of the coupling constants as far as $J^{\text{(old)}}_{i,j}/J^{\text{(new)}}_{i,j} = \alpha \ \forall i, j$.
    This is done by simply rescaling the delay gate times via $t_{\text{new}} = \alpha t_{\text{old}}$.
    For example, in the MAGIC scheme that we are considering here, as long as only the magnetic gradient is changed, the condition is certainly fulfilled. Furthermore, we observed numerically that also when changing the trap frequency---in a wide, realistic range of values---the ratio remains essentially the same for all pairs of ions. This observation allows us to generalize the solutions of our optimization to different physical realization of the system or different systems with the same coupling geometry.

    \subsection{Fast gate synthesis}
        \begin{figure*}[t]
            \centering
                \begin{tikzpicture}
        \begin{axis}[ylabel={Gate duration (\unit{\milli\second})}, ymin=0,
                     symbolic x coords={CX,CCX,CCCX,CCCCX}, xtick=data,
                     nodes near coords, nodes near coords align=vertical, every node near coord/.append style={font=\footnotesize, /pgf/number format/.cd, fixed, zerofill, precision=2, /tikz/.cd},
                     legend pos=north west,
                     ybar, bar width=22pt, area legend, xtick pos=lower,
                     width=14cm, height=7cm, enlarge x limits=.2]

            \pgfplotstableread[col sep=comma]{\currentimportpath duration_comparison_barenco.csv}\data

            \addplot+[mplred]
                table[x=gate, y=duration_cnot_ms] {\data};
            \addlegendentry{CNOT-based circuit}

            \addplot+[mplgreen]
                table[x=gate, y=duration_barenco_ms] {\data};
            \addlegendentry{Barenco circuit}

            \addplot+[mplblue]
                table[x=gate, y=duration_optimized_ms] {\data};
            \addlegendentry{Optimized circuit}
        \end{axis}
    \end{tikzpicture}%
            \caption{%
                Comparison of durations between optimized solutions and standard decomposition.
                The optimization for the CNOT gate is performed assuming a coupling constant $J = \qty{218.44}{\hertz}$.
                The finite duration of single\hyp qubit operations is included.
                While for the CNOT gate, the quantum speed limit is reached already without any optimization (the tiny difference is entirely due to the finite duration of the pulses), more complex multi\hyp qubit controlled gates show the advantage of the optimization by a great reduction in duration.
                The optimized parameter sets that we have obtained are listed in \cref{app:details}.
            }
            \label{fig:speedup}
        \end{figure*}
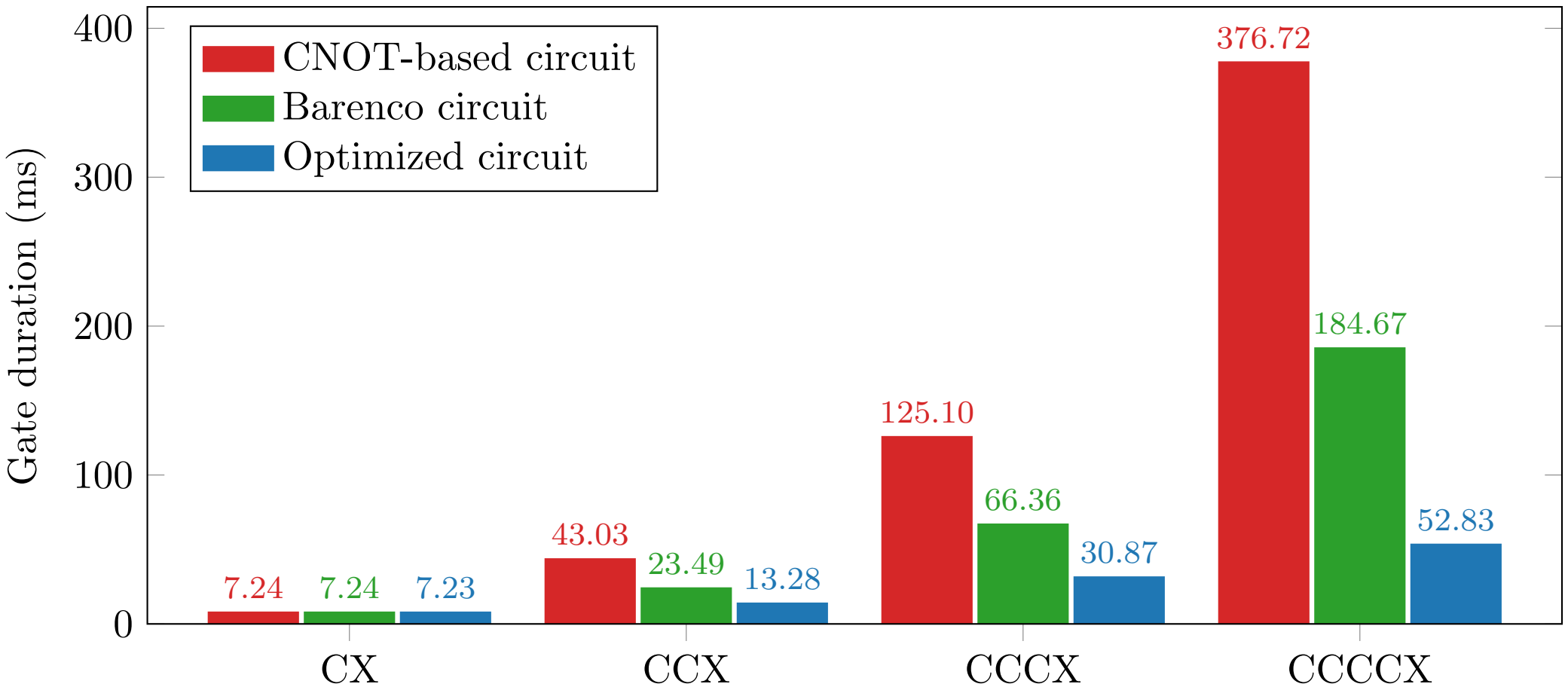
        As discussed initially, the realization of multi\hyp qubit gates by way of fast, shallow circuits is of crucial importance to harness the potential of NISQ devices.
        \Cref{fig:speedup} shows our findings when it comes to multi\hyp controlled gates in comparison with their standard decomposition in terms of two-qubit controlled gates---CNOT or generic controlled unitaries---and single qubit rotations.         
        For a generic Ising interaction Hamiltonian between two qubits, including the interaction we are considering, and a control landscape compatible with the one considered in this work, the minimal time of interaction required to perform the CNOT gate under the assumption of arbitrarily fast local unitaries is given by $\pi/2J$~\cite{PhysRevLett.88.237902}, where $J$ is the coupling between the two qubits\footnote{%
            In the cited paper the limit reads $\pi/4J$ due to the form of the Hamiltonian chosen there.%
        }.
        From \cref{fig:speedup} we see that our optimization reaches this speed limit and it does with as few as one single layer\footnote{%
            We note that in the recent work~\cite{PhysRevX.15.021079}, the authors propose a method to achieve fast CNOT gates in MAGIC trapped\hyp ion systems that we use as a case study.
            The work assumes a different control landscape with respect to the one considered here and it is as such beyond the scope of our work.%
        }.
        
        The duration for the decompositions of the \toffoli n gates that we mainly focus on in terms of CNOT and local gates can then be estimated by using the minimal interaction time for a two\hyp qubit CNOT gate described before. 
        A decomposition in terms of generic two\hyp qubit controlled gates can be obtained following~\cite{barenco1995elementary}: a \toffoli n gate can be synthesized via $2^{n-1}-1$ controlled unitaries $V$ and adjoints $V^\dag$, such that $V^{2^{n-2}} = \sigma_{\mathrm x}$, and $2^{n-1}-2$ interleaved CNOT gates\footnote{%
            The decomposition discussed in~\cite{barenco1995elementary} is based on the Grey code for which software implementations are already well\hyp known, such as the Qiskit plug-in \texttt{mcx.gray\_code}.%
        }.
        Since, by using Hadamard gates on the control qubits, the \toffoli n gate can be obtained from a multi\hyp controlled~$\sigma_{\mathrm z}$ gate, it can be synthesized via controlled-$V$ gates such that $V^{2^{n-2}} = \sigma_{\mathrm z}$. The latter condition is easily obtained with $V$ a phase gate with angle $\pi/2^{2^{n-2}}$.
        In order to decompose in terms of controlled phase gates, we use a proprietary compiler developed by ParityQC for a MAGIC system as part of the QSeaI project~\cite{qseaI}.
        The compiler uses the results of~\cite{bassler2023synthesis} for optimal time realization of GZZ gates---i.e., gates generated by arbitrary Ising couplings---that enter the controlled phase gates.
        
        The \toffoli3 gate (CCX) is the three\hyp qubit unitary that flips the target if and only if both controls are in $\ket1$.
        A standard ancilla\hyp free decomposition in terms of CNOT and single\hyp qubit gates requires 6 CNOT gate. A decomposition in terms of generic two-qubit controlled gates requires instead 2 CNOT gates and three $\pi/2$ controlled phase gates.
        Using the minimal interaction time for a two\hyp qubit CNOT gate described before, we can roughly estimate that, with time\hyp optimal CNOT gates and the couplings in $J_{n = 3}$, the \toffoli3 gate would require $\sim \qty{43}{\milli\second}$.
        The decomposition using controlled phase gates reduces the duration to $\qty{23.5}{\milli\second}$.
        As shown in \cref{fig:speedup}, we obtain a threefold speedup with respect to the CNOT decomposition and an almost twofold speedup with respect to the decomposition in controlled phase gates.
        
        \begin{table*}[t]
            \caption{%
                Comparison between the durations of the solutions found by our
                optimization process ($T_{\mathrm B}$) with respect to the results
                from various literature sources ($T_{\mathrm A}$).
                For $T_A/T_B > 1$, our solutions are shorter than the ones from the literature they are compared to.
                Additional details can be found in~\cref{app:comparisons}.
                Durations without explicit units are in $\pi / 2J$ (or $\pi / 2J_{0, 1}$ for unequal~$J$).
                The infidelity reported here refers to the trace infidelity.
                The optimized parameter sets that we have obtained are listed in \cref{app:details}.
            }
            \label{tab:allcomparison}
            \centering
            \sisetup{table-alignment-mode=format}
            \protected\def\mleq{\ensuremath{\leq{}}}
            \begin{tabular}{l%
                            S[table-format=1.11]%
                            S[table-format=1.7]%
                            S[table-format=1.2]%
                            S[table-format={\mleq }1.2e3]%
                            cc%
                           }
                \toprule
                Target gate
                    & {$T_{\mathrm A}$ (literature)}
                    & {$T_{\mathrm B}$ (ours)}
                    & {$T_{\mathrm A}/T_{\mathrm B}$}
                    & {Infidelity (ours)}
                    & Infidelity (literature)
                    & \#layers \\
                \midrule
                
                \multicolumn{6}{l}{\itshape Toffoli gates, comparison with GRAPE~\cite{PhysRevA.72.042331}} \\[1mm]
                CNOT
                    & 1
                    & 1
                    & 1.00
                    & \mleq 1e-8
                    & $\leq \num{1e-5}$  
                    & 1 \\
                \toffoli3 (CCX)
                    & 2.02
                    & 2.04
                    & 0.99
                    & \mleq 8.85e-10
                    & $\leq \num{1e-5}$
                    & 7 \\
                \toffoli4 (CCCX)
                    & 3.80
                    & 3.93
                    & 0.97
                    & \mleq 1.65e-7
                    & $\leq \num{1e-5}$
                    & 16 \\
                \toffoli5 (CCCCX)
                    & 6.74
                    & 5.02
                    & 1.34
                    & \mleq 8.7e-4
                    & {$\leq \num{1e-5}$}
                    & 34 \\
                \midrule
        
                \multicolumn{6}{l}{\itshape Toffoli gates, comparison with parametrized circuits in~\cite{PhysRevA.91.032311}} \\[1mm]
                \toffoli3 (CCX)
                    & 2.5
                    & 2.04
                    & 1.23
                    & \mleq 8.85e-10
                    & 0 
                    & 7 \\
                \toffoli4 (CCCX)
                    & 6.25
                    & 3.93
                    & 1.59
                    & \mleq 1.65e-7
                    & 0
                    & 16  \\ 
                \toffoli3, unequal $J$
                    & 3.532
                    & 2.128
                    & 1.66
                    & \mleq 5e-10
                    & $2.64\times 10^{-6}$
                    & 4 \\
                \midrule
        
                \multicolumn{6}{l}{\itshape QFT, comparison with GRAPE~\cite{PhysRevA.72.042331}} \\[1mm]
                QFT, $n = 3$
                    & {\tablenum{1.50}\llap{ (theory)}}
                    & 1.53
                    & 0.98
                    & \mleq 4.0e-9
                    & 0.0 
                    & 8 \\
                QFT, $n = 4$
                    & {\tablenum{1.75}\llap{ (theory)}}
                    & 1.82
                    & 0.96
                    & \mleq 8.57e-4
                    & 0.0 
                    & 15 \\
                    & {\tablenum{1.63}\llap{ (GRAPE)}}
                    &
                    & 0.89
                    & \mleq 8.57e-4
                    & $\leq 10^{-5}$ 
                    & 15 \\
                \midrule
                
                \multicolumn{6}{l}{\itshape QFT, comparison with results in~\cite{2016SciA....2E0093P}} \\[1mm]
                QFT, $n = 3$
                    & {\tablenum{8.6}\llap{\unit{\milli\second}\hskip9mm }}
                    & {\tablenum{7.1}\llap{\unit{\milli\second}\hskip1.5mm }}
                    & 1.2
                    & \mleq 2.5e-4
                    & $\num{1e-2}$ 
                    & 3 \\
                \midrule
                
                \multicolumn{6}{l}{\itshape $\mathsf{GCR}_{\mathsf Z}$ synthesis, comparison with \cite{bassler2023synthesis}} \\[1mm]
                $\mathsf{GCR}_{\mathsf Z}(A_1)$, $n = 3$
                    & {\tablenum{0.3844}\llap{\unit{\milli\second}\hskip9mm }}
                    & {\tablenum{0.3844}\llap{\unit{\milli\second}\hskip1.5mm }}
                    & 1.00
                    & \mleq 1e-10
                    & n.a.
                    & 4 \\
                $\mathsf{GCR}_{\mathsf Z}(A_1)$, $n = 4$
                    & {\tablenum{0.4496}\llap{\unit{\milli\second}\hskip9mm }}
                    & {\tablenum{0.4496}\llap{\unit{\milli\second}\hskip1.5mm }} 
                    & 1.00
                    & \mleq 1e-5
                    & n.a. 
                    & 5 \\
                \bottomrule
            \end{tabular}
        \end{table*}
        While, to the best of our knowledge, an analytical result for the minimal time of interaction required to perform a \toffoli3 gate is not available, we can use the result of extensive numerical investigations carried out for nuclear magnetic resonance~(NMR) computing systems to compare our results.
        In~\cite{PhysRevA.72.042331}, the authors use GRAPE to numerically investigate the minimal time to realize multi\hyp qubit gates in an NMR system sharing the same dynamics as the one considered here---albeit with all equal couplings.
        Similarly, for the \toffoli3, also Ref.~\cite{PhysRevA.85.052327} numerically investigates the minimal time, but in a different control landscape and with lower fidelity requirements than in~\cite{PhysRevA.72.042331}.
        The two references give a minimal time of $2.02\pi / 2J$ and $1.9\pi / 2J$, respectively\footnote{%
            The bound reported in Ref.~\cite{PhysRevA.85.052327} is $1.9\pi / 4J$ due, once again, to the different form of the Hamiltonian.%
        }. 
        In the following (cf.~\cref{tab:allcomparison} and \cref{app:comparisons}) we consider the same example of equal couplings and show that our method reaches comparable durations while maintaining high fidelity---strengthening the case for a claim of time optimality.
        Furthermore, an approximate comparison can be done here by considering the arithmetic mean of the couplings in $J_{n = 3}$ and using it in the aforementioned bounds obtaining \qtyrange{13.14}{13.96}{\milli\second} respectively. The duration obtained from our optimization is thus comparable with the aforementioned bounds.

        The decomposition of the \toffoli4 gate in terms of single qubit and CNOT gates~\cite{barenco1995elementary}, comprising 14 CNOT gates.
        To the best of our knowledge, this is the lowest\hyp known number of CNOT gates for ancilla\hyp free implementations of this gate\footnote{%
            Theoretical lower bounds~\cite{10.5555/2011791.2011799} prove that at least $2n$ CNOT gates are necessary for a \toffoli n gate, but the bound might not be tight.%
        }.
        The duration for this decomposition can be estimated to be around $\qty{125}{\milli\second}$.
        The decomposition using controlled phase gates reduces the duration to around $\qty{80}{\milli\second}$ requiring six CNOT gates and seven controlled $\pi/4$ phase gates.
        As shown in \cref{fig:speedup}, we obtain a circuit duration of $\sim \qty{30}{\milli\second}$ from our optimization, proving a fourfold speedup with respect to the CNOT decomposition and a $2.5$-fold speedup with respect to the decomposition in controlled phase gates.
        Furthermore, we comparing again our results with Ref.~\cite{PhysRevA.72.042331}, where the \toffoli4 estimated minimum interaction time is obtained as $3.8\pi/2J \sim \qty{32}{\milli\second}$.
        In~\cref{app:comparisons} we show that, under the same condition of equal couplings, our optimization produces results comparable with this value.
        
        Finally, for the \toffoli5, gate the standard decomposition~\cite{barenco1995elementary} requires 36~CNOT gates or 14 CNOT gates and 15 $\pi/8$ controlled phase gates.
        In combination with the reduced value of the coupling constants in $J_{n = 5}$, it is clear that such a decomposition gives rise to a very long circuit time---around \qty{370}{\milli\second}---in the set-up that we are considering. 
        The decomposition using controlled phase gates reduces the duration to around \qty{180}{\milli\second}\footnote{%
            It should be mentioned that, here and in the case of the \toffoli 4 synthesis, the compiler that we use is able to further optimize for the qubit mapping, reducing the time duration from \qty{180}{\milli\second} to \qty{160}{\milli\second} (from \qty{80}{\milli\second} to \qty{66}{\milli\second} for the \toffoli 4).
            Note that such re-mappings are effective only as a global method on a full circuit, but are not suitable to construct building blocks for individual gates. We also note that a similar additional optimizations could be carried out naively (and not very efficiently) in our case by just performing the optimizations with different permutations of the same coupling matrices.
        }.
        As shown in \cref{fig:speedup}, we obtain a circuit duration of $\sim \qty{50}{\milli\second}$, showing again a dramatic reduction in the physical duration with a sevenfold speedup with respect to the CNOT decomposition and $3.5$-fold speedup with respect to the decomposition in controlled phase gates---maintaining a process fidelity greater than \qty{99.9}{\percent} in the absence of noise.
        \Cref{tab:allcomparison} shows once again that, considering the equal coupling case, our optimizer produces results with durations compatible to those obtained by GRAPE in~\cite{PhysRevA.72.042331}.
        
        To conclude, we compare our optimized circuit durations against various other optimal control results in the literature in \cref{tab:allcomparison}.
        There, we show the result of synthesizing not only Toffoli gates, but also quantum Fourier transform unitaries and $\mathsf{GCR}_{\mathsf Z}$ gates~\cite{bassler2023synthesis}.
        This demonstrates that our reported durations are always better than the ones reported in the literature with comparable variational ansatz; that they are comparable to results obtained via optimizations using GRAPE for the simpler case of equal couplings that was studied in~\cite{PhysRevA.72.042331,PhysRevA.85.052327}---and that we can recover results that are claimed to be time\hyp optimal for specific gates (e.g., the $\mathsf{GCR}_{\mathsf Z}$ gates).
        Note that, as previously discussed, GRAPE employs a much higher number of optimization parameters and requires---in its standard formulation---a much greater number of optimization parameters giving rise to a more complex pulse sequence profile.
        This may be advantageous in some respects, as can be seen from short gate durations in \cref{tab:allcomparison}.
        However, the added complexity of shaping continuous driving fields---or equivalently, performing many more single\hyp qubit pulses---together with the difficulty of including known DD sequences to increase the bare dephasing time of the system (as discussed in the Introduction) make our approach a powerful complementary method.
        We refer the reader to \cref{app:comparisons} for further details. 
        
    \subsection{Case study: MAGIC trapped\hyp ion open system dynamics}    
        In order to evaluate the quality of the resulting solutions when a realistic noise model is considered, we simulate the dynamics of a trapped\hyp ion system using the MAGIC scheme while accounting for major sources of noise.
        This is done by simulating the completely positive and trace preserving~(CPTP) dynamics given a realistic noise model that includes\footnote{%
            Additional noises like depolarizing noise, amplitude damping, and SPAM errors from initialization and measurement, could be added as described in \crefrange{app:osd:depolarizing}{app:osd:dephasing}.%
        }
        \begin{itemize}
            \item coherent pulse errors as discussed in \cref{sec:composite}, including some finite duration effects, i.e., accounting for the driving Hamiltonian during the pulse execution,
            \item dissipative effects due to motional sidebands (see \cref{app:osd:sidebands}), and
            \item dephasing noise with rate $1/T_2$.
        \end{itemize}
        In particular, among the incoherent noises, dephasing is the major source of decoherence in the system with $T_1 \gg T_2 \sim \mathcal{O}(\qty{100}{\milli\second})$---thus, we ignore relaxation to the ground state.
        This is a realistic value for current MAGIC platforms when aided by DD sequences during the free evolution periods. 
        Simulations involving the noise model are obtained using a digital twin developed by ParityQC that emulates the MAGIC\hyp based trapped\hyp ion quantum computer \textsl{QSeaI} built by eleQtron for the DLR Quantum Computing Initiative (DLR QCI)~\cite{qseaI}.
       
        In \cref{fig:add,tab1}, we report the results obtained for the synthesis of the \toffoli n gates following our optimization scheme assuming $T_2 = \qty{300}{\milli\second}$.
        In particular, we compare the duration with the one of the standard decomposition of the \toffoli n gates and present both the fidelity of the solution in the absence of noise as well as the fidelity as obtained from simulations accounting for the aforementioned noise model.
        The implementation of the \toffoli3 is tailored to the native operations---delay gates and single qubit rotations---discussed in the previous section.
        \Cref{tab1} also reports the process fidelities obtained under the noise model for the MAGIC trapped\hyp ion system discussed previously, and detailed in~\cref{app:noise}, without and with single qubit pulse optimization (cf.~\cref{sec:composite}).
        The last column finally gives the number of layers for our optimized solutions after circuit compression (cf.~\cref{alg:optimization}).
        
        \begin{figure*}[htbp]
            \subfloat[{%
                Process fidelity as a function of the dephasing time~$T_2$ for the CCX gate.%
            }]{%
                   \begin{tikzpicture}
        \begin{axis}[xlabel={Dephasing time $T_2$ (\unit{\milli\second})},
                     ylabel={Process fidelity},
                     enlarge x limits=false, xmode=log,
                     legend pos=north west,
                     width=9cm, height=6cm]

            \pgfplotstableread[col sep=comma]{\currentimportpath fidelity_comparison_T2_CCX.csv}\data

            \addplot[mark=*, mplred]
                table[x=T2_ms, y=F_standard] {\data};
            \addlegendentry{CNOT-based circuit}

            \addplot[mark=square*, mplgreen]
                table[x=T2_ms, y=F_barenco] {\data};
            \addlegendentry{Barenco circuit}

            \addplot[mark=triangle*, mplblue]
                table[x=T2_ms, y=F_optimized] {\data};
            \addlegendentry{Optimized circuit}
        \end{axis}
    \end{tikzpicture}%
            }\hfill%
            \subfloat[{%
                Process fidelity as a function of the dephasing time~$T_2$ for the CCCX gate.%
            }]{%
                   \begin{tikzpicture}
        \begin{axis}[xlabel={Dephasing time $T_2$ (\unit{\milli\second})},
                     ylabel={Process fidelity},
                     enlarge x limits=false, xmode=log,
                     legend pos=north west,
                     width=9cm, height=6cm,
                     yticklabel pos=right]

            \pgfplotstableread[col sep=comma]{\currentimportpath fidelity_comparison_T2_CCCX.csv}\data

            \addplot[mark=*, mplred]
                table[x=T2_ms, y=F_standard] {\data};
            \addlegendentry{CNOT-based circuit}

            \addplot[mark=square*, mplgreen]
                table[x=T2_ms, y=F_barenco] {\data};
            \addlegendentry{Barenco circuit}

            \addplot[mark=triangle*, mplblue]
                table[x=T2_ms, y=F_optimized] {\data};
            \addlegendentry{Optimized circuit}
        \end{axis}
    \end{tikzpicture}%
            }\\[3mm]%
            \subfloat[{%
                Process fidelity as a function of the dephasing time~$T_2$ for the CCCCX gate.%
            }]{%
                   \begin{tikzpicture}
        \begin{axis}[xlabel={Dephasing time $T_2$ (\unit{\milli\second})},
                     ylabel={Process fidelity},
                     enlarge x limits=false, xmode=log,
                     legend pos=north west,
                     width=9cm, height=6cm]

            \pgfplotstableread[col sep=comma]{\currentimportpath fidelity_comparison_T2_CCCCX.csv}\data

            \addplot[mark=*, mplred]
                table[x=T2_ms, y=F_standard] {\data};
            \addlegendentry{CNOT-based circuit}

            \addplot[mark=square*, mplgreen]
                table[x=T2_ms, y=F_barenco] {\data};
            \addlegendentry{Barenco circuit}

            \addplot[mark=triangle*, mplblue]
                table[x=T2_ms, y=F_optimized] {\data};
            \addlegendentry{Optimized circuit}
        \end{axis}
    \end{tikzpicture}%
            }\hfill%
            \subfloat[{%
            Process fidelity advantage gained by our optimization with respect to other decompositions for $T_2 = \qty{300}{\milli\second}$
            }]{%
                   \begin{tikzpicture}
        \begin{axis}[xlabel=\vphantom{Dummy$10^2$}, ylabel={Process fidelity},
                     symbolic x coords={CCX,CCCX,CCCCX}, xtick=data, only marks,
                     width=9cm, height=6cm,
                     y coord trafo/.code={\pgfmathparse{(#1)/100}},
                     yticklabel pos=right]

            \pgfplotstableread[col sep=comma]{\currentimportpath fidelity_comparison_barenco_T2_300ms.csv}\data

            \foreach \i in {0, ..., 2} {
               \pgfplotstablegetelem\i{fidelity_cnot_percent}\of{\data}
               \let\minval\pgfplotsretval
               \pgfplotstablegetelem\i{fidelity_optimized_percent}\of{\data}
               \edef\do{%
                  \noexpand\draw (axis cs:{[normalized]\i}, \minval) -- (axis cs:{[normalized]\i}, \pgfplotsretval);
               }%
               \do
            }

            \addplot[mark=*, mplred]
                table[x=gate, y=fidelity_cnot_percent] {\data};
            \addlegendentry{CNOT-based circuit}

            \addplot[mark=square*, mplgreen]
                table[x=gate, y=fidelity_barenco_percent] {\data};
            \addlegendentry{Barenco circuit}

            \addplot[mark=triangle*, mplblue]
                table[x=gate, y=fidelity_optimized_percent] {\data};
            \addlegendentry{Optimized circuit}
        \end{axis}
    \end{tikzpicture}%
            }
            \caption{Fidelity comparison in the presence of a noise model.}
            \label{fig:add}
        \end{figure*}
        \begin{table*}[p]
            \caption{\label{tab1}%
                Durations and process fidelities for three-, four-, and five-qubit conditional gates.
                For each target gate, we report the circuit duration according to various decompositions.
                Here, $\mathcal F$ is the process fidelity in the presence of the noise without single\hyp pulse optimization, whereas $\mathcal F_{\text{po}}$ considers the latter as well.
                All the process fidelity values are computed from the simulated CPTP channel arising when considering the noise model described in the main text with $T_2 = \qty{0.3}{\second}$.
                The optimized parameter sets that we have obtained are listed in \cref{app:details}.%
            }
            \centering
            \sisetup{table-alignment-mode=format, table-number-alignment=center}
            \setlength\tabcolsep{2mm}
            \subfloat[Standard decomposition]{%
                \begin{tabular}{r%
                    S[table-format=3.2]%
                    S[table-format=1.4]%
                }
                    \toprule
                    Target gate
                    & {$T$ (\unit{\milli\second})}
                    & {$\mathcal F$}
                    \\\midrule
                    \toffoli3 (CCX)   &  43.03 & 0.8092 \\
                    \toffoli4 (CCCX)  & 125.10 & 0.4417 \\
                    \toffoli5 (CCCCX) & 376.7  & 0.0490 \\
                    \bottomrule
                \end{tabular}%
            }\hfill%
            \subfloat[Barenco decomposition]{%
                \begin{tabular}{r%
                    S[table-format=3.2]%
                    S[table-format=1.4]%
                }
                    \toprule
                    Target gate
                    & {$T$ (\unit{\milli\second})}
                    & {$\mathcal F$}
                    \\\midrule
                    \toffoli3 (CCX)   &  23.49 & 0.8883 \\
                    \toffoli4 (CCCX)  &  66.35 & 0.6365 \\
                    \toffoli5 (CCCCX) & 184.67 & 0.0861 \\
                    \bottomrule
                \end{tabular}%
            }\\
            \subfloat[{Our optimization. We also report the circuit duration~$T_{\text{opt}}$ as well as the process fidelity in the absence of noise~$\mathcal F^{(0)}$.}]{%
                \begin{tabular}{r%
                    S[table-format=2.2]%
                    S[table-format=1.1e3]%
                    S[table-format=1.4]%
                    S[table-format=1.4]%
                    c}
                    \toprule
                    Target gate
                    & {$T$ (\unit{\milli\second})}
                    & {$1 - \mathcal F^{(0)}$}
                    & {$\mathcal F$}
                    & {$\mathcal F_{\text{po}}$}
                    & {\#layers} \\\midrule
                    \toffoli3 (CCX)   & 13.28 & 6.5e-10 & 0.9350 & 0.9364 & $3$ \\
                    \toffoli4 (CCCX)  & 30.86 & 1.8e-6  & 0.8113 & 0.8145 & $14$ \\
                    \toffoli5 (CCCCX) & 52.83 & 5.3e-4  & 0.5948 & 0.6437 & $38$ \\
                    \bottomrule
                \end{tabular}%
            }
        \end{table*}
        
\begin{figure*}[p]
            \centering
            \subfloat[{Trace fidelity~$F_{\mathrm g}$ as a function of the relative coupling fluctuation amplitude~$\sigma$ for the nominally optimized and robustly optimized pulse sequences.
                The robust sequence was obtained by performing the optimization with a relative coupling fluctuation amplitude of $\sigma_{\text{train}}=0.10$~($0.05$) as described in the main text.
                The three series of data are horizontally shifted for visualization purposes.
                Each point is estimated from $M = \num{2e4}$ independent realizations of the coupling constants; error bars denote the standard error.
                The dashed vertical line indicates the crossover point $\sigma^\star \approx 0.091$ for the robust solution obtained under a relative noise $\sigma_{\mathrm{train}} = 0.1$---the robust solution obtained with relative noise $\sigma_{\mathrm{train}} = 0.05$ does not show such a crossover for the case of the \toffoli3 gate---below which the nominal sequence achieves higher mean fidelity and above which the robust solution provides an advantage.}]
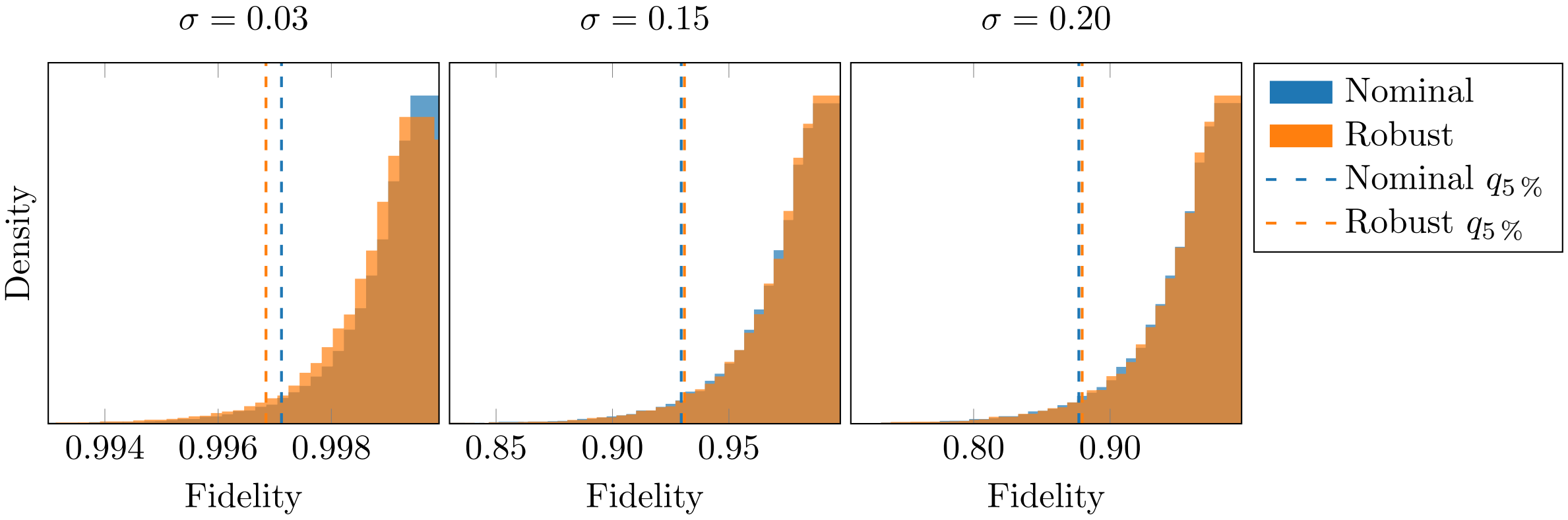
{\label{fig:robustnessT3a}%
                    \begin{tikzpicture}
        \pgfplotstableread[col sep=comma]{\currentimportpath CCX_fidelity_vs_sigma_comparison.csv}\data
        \begin{axis}[xlabel={$\sigma$ (relative coupling std)},
                     ylabel={Trace fidelity $F_{\mathrm g}$},
                     legend pos=south west,
                     error bars/y dir=both, error bars/y explicit,
                     width=14cm, height=7cm]

            \addplot[mark=*, mplblue,
                     xshift=-1mm, legend image post style={xshift=1mm},
                     x column filter=\data{solution}{nominal}]
                table[x=sigma, y=mean, y error=std] {\data};
            \addlegendentry{Nominal}

            \addplot[mark=triangle, mplgreen,
                     xshift=1mm, legend image post style={xshift=-1mm},
                     x column filter=\data{solution}{robust_5}]
                table[x=sigma, y=mean, y error=std] {\data};
            \addlegendentry{Robust ($\sigma_{\text{train}} = 0.05$)}

            \addplot[mark=square*, mplorange,
                     x column filter=\data{solution}{robust_10}]
                table[x=sigma, y=mean, y error=std] {\data};
            \addlegendentry{Robust ($\sigma_{\text{train}} = 0.10$)}

            \draw[mplorange, thick, dashed] (.091, .9) -- (.091, 1.1);
            \addlegendimage{mplorange, thick, dashed}
            \addlegendentry{Crossover $\sigma_{\qty{10}{\percent}}^* \approx 0.091$}
        \end{axis}
    \end{tikzpicture}%
            }\\%
            \subfloat[{Fidelity distributions of the nominally and robustly optimized solutions evaluated for different relative coupling fluctuation amplitudes.
                The robust solution is obtained by considering a relative Gaussian noise of $\qty{10}{\percent}$.
                Each histogram is obtained from $M = \num{2e4}$ independent realizations of the coupling constants sampled from a Gaussian distribution centered at the nominal values.
                The dashed vertical lines indicate the fifth percentile of each distribution.
                For small fluctuations, the nominal solution achieves slightly higher mean fidelities, whereas the robustly optimized solution offers a marginal advantage at sufficiently large fluctuation amplitudes.}]{\label{fig:robustnessT3b}%
                    \begin{tikzpicture}
        \begin{groupplot}[group style={
                              group size={3 by 1},
                              ylabels at=edge left,
                              horizontal sep=3pt
                          },
                          xlabel=Fidelity, enlarge x limits=false,
                          ylabel=Density, ytick=\empty, ymin=0,
                          legend pos=outer north east,
                          x tick label style={/pgf/number format/fixed zerofill},
                          ybar, /pgf/bar shift=0, area legend, every axis plot/.append style={draw=none}, tick align=inside,
                          every axis plot/.append style={fill opacity=.7},
                          width=5.5cm, height=5.2cm]

            \nextgroupplot[x tick label style={/pgf/number format/precision=3}, title={$\sigma = 0.03$}, xmin=0.993]
            \pgfplotstableread[col sep=comma]{\currentimportpath CCX_hist_sigma_0p03_10perc.csv}\data
            \addplot+[mplblue]
                table[x=bin_center, y=nominal_density] {\data};
            \addplot+[mplorange]
                table[x=bin_center, y=robust_density] {\data};
            \draw[dashed, thick, mplblue] (.9971190689902967, 0) -- (.9971190689902967, 900);
            \draw[dashed, thick, mplorange] (.9968454554451862, 0) -- (.9968454554451862, 900);

            \nextgroupplot[title={$\sigma = 0.15$}, xmin=0.83]
            \pgfplotstableread[col sep=comma]{\currentimportpath CCX_hist_sigma_0p15_10perc.csv}\data
            \addplot+[mplblue]
                table[x=bin_center, y=nominal_density] {\data};
            \addplot+[mplorange]
                table[x=bin_center, y=robust_density] {\data};
            \draw[dashed, thick, mplblue] (.929532504910685, 0) -- (.929532504910685, 40);
            \draw[dashed, thick, mplorange] (.930907209217486, 0) -- (.930907209217486, 40);

            \nextgroupplot[title={$\sigma = 0.20$}, xmin=0.71]
            \pgfplotstableread[col sep=comma]{\currentimportpath CCX_hist_sigma_0p20_10perc.csv}\data
            \addplot+[mplblue]
                table[x=bin_center, y=nominal_density] {\data};
            \addplot+[mplorange]
                table[x=bin_center, y=robust_density] {\data};
            \draw[dashed, thick, mplblue] (.8770958146779475, 0) -- (.8770958146779475, 25);
            \addlegendimage{line legend, mplblue, thick, dashed}
            \draw[dashed, thick, mplorange] (.8795273093477438, 0) -- (.8795273093477438, 25);
            \addlegendimage{line legend, mplorange, thick, dashed}

            \legend{Nominal,Robust,Nominal $q_{\qty{5}{\percent}}$,Robust $q_{\qty{5}{\percent}}$}
        \end{groupplot}
    \end{tikzpicture}%
            }%
            \caption{Robustness analysis for \toffoli3.}
            \label{fig:robustnessT3}
        \end{figure*}

        The previous results were all obtained by assuming the nominal values of the $J$\hyp couplings as given before.
        As discussed before, we can also perform robust optimization by considering fluctuations in the couplings.
        In \cref{fig:robustnessT3}, we show the results for the robust optimization and analysis for the \toffoli3 gate (the results for \toffoli4 and \toffoli5 are reported in \cref{app:robust}). 
        Panel~\ref{sub@fig:robustnessT3a} in the figure shows the 
        mean fidelity of the solutions obtained via our algorithm with and without robust optimization.
        The robust optimization is performed assuming a relative Gaussian noise of \qty{10}{\percent} (\qty{5}{\percent}), i.e., $\sigma_{\mathrm{train}} = 0.10$~($0.05$).
        The evaluation is performed with different values of the relative noise~$\sigma$.
        Panel~\ref{sub@fig:robustnessT3b} shows the fidelity distribution corresponding to the robustly optimized parameters under different values of the relative noise.
        We see that the benefits of the robust optimization depend on the expected noise level of the hardware.
        It is clear from the results of this analysis that:
        the optimized solution assuming the nominal values of the coupling constants is already quite robust to fluctuations in the coupling values.
        It can also be observed that the robust optimization trained with \qty{10}{\percent} relative Gaussian noise, while suboptimal for much smaller noise levels, offers some advantage already for noise levels below \qty{10}{\percent}.
        On the contrary, for the case of the \toffoli3, optimizing while accounting for \qty{5}{\percent} relative noise in the coupling constants does not offer particular advantages.
        
        Moving to the \toffoli4 and \toffoli5 gates, the robustness analysis is reported in \cref{app:robust}.
        It highlights the crossover in the mean fidelity between the optimization with the nominal couplings and the robust one and how it changes with different levels of relative noise accounted for during the optimization.
        It also shows a substantial increase in sensitivity to coupling fluctuations as circuit complexity grows: the advantage of performing robust optimization becomes increasingly relevant for complex multi\hyp controlled gates operating in realistic hardware environments with non\hyp negligible parameter uncertainty.
        The optimized parameter sets that we have obtained are listed in \cref{app:details}.

\section{Conclusions}\label{sec:conclusions}
    The AQC of multi\hyp qubit gates with fast, shallow circuits is a crucial desideratum for exploiting the potential offered by quantum computing on NISQ devices.
    In this work, we have put forward an optimization routine tailored to systems with an always\hyp on global Ising interaction and single\hyp qubit control.
    Our method allows us to obtain multi\hyp qubit gates via shallow circuits that contain relatively few single\hyp qubit pulses and small duration, demonstrating a quality that is competitive with ones in the literature claimed to be time\hyp optimal and obtained by extensive numerical search.
    
    Our method hinges on the use of parameterized circuits exploiting the interaction geometry and fast autodifferentiation routines in JAX.
    As a case study, we consider trapped ions with MAGIC and show the advantage in terms of gate fidelity of having short circuits when noise is present.
    Furthermore, when a model of coherent errors is known---in a real experiment, this could be actively learned---we propose an optimization of single\hyp qubit operations by way of composite, simultaneous pulses.
    Finally, we also tackle the problem of robust optimization with respect to the coupling constants in the drift Hamiltonian, which appears to be more relevant for increasing complexity of the target gates.
    
    Altogether, our results constitute a set of tools for robust and optimal quantum control to design multi\hyp qubit gates in the presence of global interactions.
    These results can be used also in tasks such as state preparation and population transfer making our toolkit versatile.
    
    \newpage

\acknowledgements
    The authors thank Federico Dominguez, Florian Ginzel, and Stefan Rombouts at ParityQC and Christian Piltz, Javed Akram, and Merlin Mengel from eleQtron for discussions.
    This project was made possible by the DLR Quantum Computing Initiative and the Federal Ministry for Research, Technology and Space through the projects \href{https://qci.dlr.de/projects/qlearning}{QLearning} and \href{https://qci.dlr.de/projects/r-qip}{R-QIP}.

    The quantum circuit diagrams in this work were created using the \texttt{yquant} \LaTeX{} package.
    
    Edison Argüello, Alessio Belenchia, and Sabine Wölk are inventors on a pending patent application (DE patent application 10~2026~104~500.6), filed by Deutsches Zentrum für Luft- und Raumfahrt e.V., covering the described optimization via a variational ansatz.
    Benjamin Desef is inventor on a pending patent application (DE patent application DE~10~2026~110~509.2), filed by Deutsches Zentrum für Luft- und Raumfahrt e.V. DLR, covering the described composite pulse optimization.
    The applications are currently pending; no rights can currently be asserted against third parties on the basis of these applications.
    
\clearpage
\onecolumngrid
\makeatletter
\onecolumn@grid@setup
\def\set@footnotewidth{\onecolumngrid}%
\def\footnoterule{\kern-6pt\hrule width 1.5in\kern6pt}%
\makeatother
\appendix

\section{Magnetic gradient-induced coupling of trapped ions---background}\label{app:magic}
    Trapped ions are one of the most promising platforms in the current quantum computing landscape.
    Traditionally, trapped\hyp ion quantum computing relies on confining ions in a certain region of space using electromagnetic fields, encoding quantum information in their long-lived internal electronic states, and coupling---thanks to optical fields---their internal and external degrees of freedom to exploit the vibrational motion of ions as a ``quantum bus'' allowing conditional dynamics.
    Optical driving fields allow both to achieve a non\hyp negligible coupling between the internal and motional degrees of freedom of the ions as well as to do so on a per-ion basis by focusing radiations on spots of a size much smaller than the ion separation~\cite{PhysRevLett.87.257904,wunderlich2002conditional,wunderlich2003quantum,johanning2009quantum}.
    
    A new paradigm was introduced in~\cite{PhysRevLett.87.257904,wunderlich2002conditional} where the authors noticed that adding a magnetic field gradient allows to use microwave~(mw) driving fields while both maintaining single\hyp qubit addressability and aiding in coupling internal and motional degrees of freedom.
    Individual ions can still be addressed with long\hyp wavelength radiation---a global mw field---because the magnetic field $\vec B = (B_0 + B_1 z) \hat{z}$ causes a position\hyp dependent Zeeman shift of the hyperfine states that span the computational manifold.
    Furthermore, the Lamb--Dicke parameter parametrizing the interaction strength between internal and external degrees of freedom takes on an effective form in the presence of a magnetic field gradient, leading to a greatly enhanced coupling~\cite{PhysRevLett.87.257904}.
    Thus all operations requiring the interaction of the internal states and the vibrational modes can be implemented via mw radiation.
    Taken together, an all-to-all, Ising-type effective interaction between the ions arises, forming the basis of the Magnetic Gradient\hyp Induced Coupling~(MAGIC) scheme for trapped ions.
    
    We consider $N$ trapped ${}^{171}\text{Yb}^+$ ions confined in a linear Paul trap with radial confinement much stronger than the axial one.
    If the confinement asymmetry is strong enough for the given number of ions~\cite{PhysRevLett.70.818,PhysRevLett.71.2753}, they form a linear chain along the axial direction.
    Qubits are encoded in the hyperfine states of the ${}^{2}\text S_{1/2}$ ground state manifold, which consists of a singlet $\ket{F = 0, m_F = 0}$ and a triplet $\ket{F = 1, m_F \in \{-1, 0, 1\}}$ separated by a $f_0 = \qty{12.64}{\giga\hertz}$ gap.
    Adding an external, homogeneous magnetic field $\vec B = B_0 \hat z$ lifts the triplet energy degeneracy and the energies can be determined via the Breit--Rabi formula.
    In the weak-field regime that we are interested in, the energy shift of the $\ket{F = 1, m_F = \pm1}$ states is linear in the field amplitude (linear Zeeman effect),
    \begin{equation}
        \omega(m_F, B)
        = 2\pi f_0 + \frac{m_F \mu_{\mathrm B} g_J}{2 \hbar} B + \mathcal O(B^2)\text,
    \end{equation}
    with $\mu_{\mathrm B}$ the Bohr magneton and $g_J \approx 2$ the electronic Landé-factor, while the $m_F = 0$ states are magnetically insensitive~\cite{wunderlich2003quantum}\footnote{%
        This holds true at first order in the magnetic field, a quadratic Zeeman effect appears at second order.%
    }.
    In the following, we consider the identifications
    \begin{equation}
        \begin{split}
           \ket0
           & \coloneq \ket{F = 0, m_F = 0} \\
           \ket1
           & \coloneq \ket{F = 1, m_F = -1}
       \end{split}
    \end{equation}
    for our qubit states.
    
    In the remainder of this \namecref{app:magic}, we will derive the physical foundation of the MAGIC scheme.
    Whenever we give numerical values, they refer to a setup using ${}^{171}\text{Yb}^+$ ions, typical axial trap frequencies of about $\nu_1 = 2\pi \times \qty{100}{\kilo\hertz}$, and $N \sim 10$.
    
    \subsection{Orders of magnitude in traditional ion trapping set-ups}
        To briefly underline why traditional ion trapping procedures use optical radiation, we consider the spacing between the ions in equilibrium position.
        In \cite{james1997quantum}, the minimization of the classical potential was carried out numerically for various numbers of ions~$N$ and it was heuristically found that the equilibrium spacing is described rather well by
        \begin{equation}
            \delta z
            \approx \biggl( \frac{e^2}{4\pi\epsilon_0 m \nu_1^2} \biggr)^{1/3} \frac{2.018}{N^{0.559}}
            \sim \unit{\micro\meter}\text,
        \end{equation}
        where $m$ is the ion mass, $\epsilon_0$ the vacuum permittivity, $e$ the elementary charge and $\nu_1$ the angular frequency of the center of mass (COM) mode of the ion string which corresponds to the axial trap frequency.
        Consequently, individually addressing the ions by focusing on spots of size $\ll \delta z$ requires optical radiation.
        
        Let us further introduce the Lamb--Dicke parameter(s)~(LDP)~\cite{PhysRevLett.87.257904,wunderlich2002conditional,wunderlich2003quantum,johanning2009quantum}
        \begin{equation}
            \eta_j
            = \sqrt{\frac{(\hbar k)^2}{2m} \bigg/ \hbar\nu_j}\text,
            \label{eqn:ldpdef}
        \end{equation}
        where $k$ is the wave vector of the radiation field along the axial direction and $\nu_j$ is the angular frequency of the $j$th normal mode of the ion chain.
        The LDP encodes the ratio between the change in kinetic energy of the ion due to absorption/emission of a photon and the energy spacing of the normal mode.
        A none\hyp negligible LDP is required for the interaction with the radiation field to affect the motional state of the atom.
        For microwave radiation, we find $\eta \sim 10^{-4}$ while optical radiation yields $\eta \sim 10^{-1}$---clearly, virtually no interaction is mediated by microwave radiation.
    
    \subsection{Adding a magnetic gradient}
        In the introduction to this appendix, it was already outlined that the problem of addressability can be solved by introducing a magnetic gradient and therefore introducing a position\hyp dependent level splitting.
        Here, we will demonstrate that also the second issue is remedied, for an \emph{effective} LDP arises which is much larger than the intrinsic one.
        We loosely follow the derivation of~\cite{bassler2023synthesis}.
        
        The effective quadratic potential generated by the Paul trap and the Coulomb interaction give rise to the external potential that does not depend on the internal state of the individual ions,
        \begin{equation}
            V_{\text{ext}}(\vec z)
            = \sum_{j = 1}^N \frac12 m \nu^2 z_j^2
              + \frac{e^2}{4\pi\epsilon_0} \sum_{i < j} \frac{1}{\abs{z_i - z_j}}\text,
        \end{equation}
        where $\vec z = (z_1, z_2, \dotsc, z_N)$ with $z_j$ the axial position of the $j$th ion and $\nu=\nu_1$ the axial trap frequency\footnote{%
            The correspondence between $\nu_1$ and the axial trap frequency is derived explicitly in~\cite{james1997quantum}.%
        }.
        
        Although a minimization of the external potential will not yield true equilibrium positions due to the presence of terms in the Hamiltonian that depend on the internal state, the deviations are comparatively small\footnote{%
            When a magnetic gradient is present, the position dependence of the internal energy of the ions $-\frac\hbar2 \sum_{j = 1}^N \omega(z_j) \sigma_{\mathrm z}^{(j)}$ introduces an extra potential term.
            However, for typical values of the magnetic field gradient up to $\qty{100}{\tesla\per\meter}$, the change in the equilibrium position is of the order of nanometers, and so is the effect of the extra potential term on the eigenfrequencies of the normal modes of the ion chain (see below).%
        }.
        Hence, if the ion chain is properly cooled, a second\hyp order expansion of $V_{\text{ext}}$ around its minimum positions~$\bar z_j$ is reasonable.
        Defining $z_j = \bar z_j + q_j$ and the positive definite Hessian matrix~$H_V$ of the external potential evaluated at the~$\bar{\vec z}$,
        \begin{equation}
            V_{\text{ext}}(\bar{\vec z} + \vec q)
            = V_{\text{ext}}(\bar{\vec z})
              + \frac12 \vec q^\transpose H_V(\bar{\vec z}) \vec q
              + \mathcal O\bigl(\norm{\vec q}^3\bigr)\text.
        \end{equation}
        
        The magnetic field gradient induces the position\hyp dependent qubit resonance frequency given by the Breit--Rabi formula,
        \begin{subequations}
           \begin{align}
              \omega(z)
              & = \frac{m_F g_I \mu_{\mathrm N} B(z)}{\hbar}
                  + \frac{\omega_0}{2} \mbigl( \sqrt{1 + X^2(z_i)} +
                                               \sqrt{1 + 2 m_F X(z) + X^2(z)} \mbigr) \\
              \text{with } X(z)
              & \coloneq \frac{g_J \mu_{\mathrm B} - g_I \mu_{\mathrm N}}{\hbar \omega_0} B(z)
                \equiv c_X B(z)\text.
           \end{align}
        \end{subequations}
        Here, $\omega_0 \coloneq 2\pi f_0$, $\mu_{\mathrm B}$ is the Bohr magneton and $\mu_{\mathrm N}$ the nuclear magneton, and $g_J \approx 2$ and $g_I \approx 1$ are the Landé factors of the hull and nucleus, respectively.
        
        Plugging in the magnetic field $B = B_0 + B_1 z$ and expanding $\omega$ around the positions~$\bar z_j$ leads to
        \begin{subequations}
            \begin{align}
                \omega(\bar z_j + q_j)
                & = \omega(\bar z_j) + \frac{c_j B_1}{\hbar} q_j + \mathcal O(q_j^2)
                \intertext{where the expansion coefficient $c_j$ is}
                c_j
                & = m_F g_I \mu_{\mathrm N}
                  + \frac{c_X \hbar \omega_0 X(\bar z_j)}{2\sqrt{1 + X^2(\bar z_j)}}
                  + \frac{c_X \hbar \omega_0 (m_F + X(\bar z_j))}{2\sqrt{1 + 2m_F X(\bar z_j) + X^2(\bar z_j)}}\text.
                \intertext{%
                    In the literature, usually the exact Breit--Rabi formulation is disregarded and one works with the linear Zeeman formula instead.
                    This is not a true expansion---for the expansion points $B \to 0$ and $q_j \to 0$ are not compatible---but instead an approximation of the linear coefficient $c_j$: by replacing $c_X \approx \frac{2 \mu_{\mathrm B}}{\hbar\omega_0}$ with better than \qty{1}{\percent} precision, we obtain in a first step%
                }
                c_j & \approx m_F g_I \mu_{\mathrm N}
                  + \frac{2 \mu_{\mathrm B}^2 B(\bar z_j)}
                         {\sqrt{4 \mu_{\mathrm B}^2 B^2(\bar z_j) + \hbar^2 \omega_0^2}}
                  + \frac{(2 \mu_{\mathrm B} B(\bar z_j) + m_F \hbar \omega_0 ) \mu_{\mathrm B}}
                         {\sqrt{4 \mu_{\mathrm B}^2 B^2(\bar z_j)
                          + 4 m_F \mu_{\mathrm B} B(\bar z_j) \hbar \omega_0 + \hbar^2 \omega_0^2}}\text.
                \intertext{In a second step, we assume typical magnetic field offsets below milliteslas, leading to $\mu_{\mathrm B} B_0 \ll \hbar \omega_0$ by about three orders of magnitude, so for $m_F = \pm1$,}
                c_j & \approx m_F \mu_{\mathrm B}\text.
                \intertext{If instead $m_F = 0$,}
                c_j
                & \approx \frac{4 \mu_{\mathrm B}^2 B(\bar z_j)}
                               {\hbar \omega_0}
                  \approx 0
            \end{align}
        \end{subequations}
        when compared with the other shifts.
        
        Regarding the quality of the approximations, for $B_0 = \qty{1}{\milli\tesla}$, $B_1 = \qty{20}{\tesla\per\meter}$, the error in the first\hyp order frequency term is less than $\qty{1}{\percent}$ if $\bar z_j$ does not exceed $\qty{143}{\micro\meter}$ ($m_F = 1$) or $\qty{208}{\micro\meter}$ ($m_F = -1$).
        For the $m_F = 0$ case, we compare to the $m_F = \pm1$ shifts instead: for $\bar z_j < \qty{62}{\micro\meter}$, the first\hyp order $m_F = 0$ frequency shift is less than $\qty{1}{\percent}$ of the other two level shifts.
        
        This careful consideration of the values and experimental ranges serves to justify the use of the simple $c_j \approx m_F \mu_{\mathrm B}$ form.
        However, much larger magnetic gradients or larger offsets will make the approximation worse.
        It is therefore preferable use the exact $c_j$ expression instead of $m_F \mu_{\mathrm B}$, keeping validity also under different experimental constraints, while still maintaining the simple first\hyp order expansion of~$\omega$.
        
    \subsection{Multi-qubit interaction}\label{app:magic:2q}
        The total (second-order) Hamiltonian in the absence of external pulses is now given by
        \begin{equation}
            H
            = \sum_{j = 1}^N \frac{p_j^2}{2m}
              + \frac12 \vec q^\transpose H_V(\bar{\vec z}) \vec q
              - \frac\hbar2 \sum_{j = 1}^N \biggl( \omega(\bar z_j) + \frac{c_j B_1}{\hbar} q_j \biggr) \sigma_{\mathrm z}^{(j)}\text.
        \end{equation}
        We may then define the rescaled Pauli matrices $\tilde\sigma_{\mathrm z}^{(j)} \coloneq c_j B_1 \sigma_{\mathrm z}^{(j)}$ and with this complete the square in the Hamiltonian,
        \begin{equation}
            H
            = \sum_{j = 1}^N \frac{p_j^2}{2m}
              + \frac12 \biggl( \vec q - \frac12 H_V^{-1}(\bar{\vec z}) \tilde{\vec\sigma}_{\mathrm z} \biggr)^{\!\transpose}
                        H_V(\bar{\vec z})
                        \biggl( \vec q - \frac12 H_V^{-1}(\bar{\vec z}) \tilde{\vec\sigma}_{\mathrm z} \biggr)
              - \frac\hbar2 \sum_{j = 1}^N \omega(\bar z_j) \sigma_{\mathrm z}^{(j)}
              - \frac18 \tilde{\vec\sigma}_{\mathrm z}^\transpose H_V^{-1}(\bar{\vec z}) \tilde{\vec\sigma}_{\mathrm z}\text.
        \end{equation}
        Transforming to the frame defined by
        \begin{equation}
           U
           = \exp\left( \frac{\ii}{2\hbar} \vec p^\transpose H_V^{-1}(\bar{\vec z}) \tilde{\vec\sigma}_{\mathrm z} \right)
           \label{eqn:utransform}
        \end{equation}
        via $\tilde H = U H U^\dag$ effectively translates $q_j \mapsto U q_j U^\dag = q_j + \frac12 H_V^{-1}(\bar{\vec z}) \tilde{\vec\sigma}_{\mathrm z}$, leading to
        \begin{equation}
            \tilde H
            = \sum_{j = 1}^N \left( \frac{p_j^2}{2m} + \frac 12 \vec q^\transpose H_V(\bar{\vec z}) \vec q \right)
              - \frac\hbar2 \sum_{j = 1}^N \omega(\bar z_j) \sigma_{\mathrm z}^{(j)}
              - \frac\hbar2 \sum_{i < j} J_{i, j} \sigma_{\mathrm z}^{(i)} \sigma_{\mathrm z}^{(j)}\text,
            \label{eq:tildeH}
        \end{equation}
        where the coupling matrix~$J$ in \cref{eq:tildeH} is given by 
        \begin{equation}
            J = \frac{B_1^2}{2\hbar} \Diag(\vec c) H_V^{-1} \Diag(\vec c)\text.
        \end{equation}
        Note that we dropped irrelevant terms proportional to the identity due to the diagonal of~$J$.
        
        Commonly, one also defines normal modes $\vec Q = S^\transpose \vec q$ by diagonalizing the Hessian $H_V(\bar{\vec z}) = S \Diag(m \vec\nu^2) S^\transpose$ (the square is elementwise).
        Relations between the eigenvalues can be found in~\cite{james1997quantum}; in particular, the COM frequency $\nu_1$ is the same as the axial trap frequency~$\nu$.
        Exploiting the diagonalization allows us to rewrite the coupling matrix in a slightly different form,
        \begin{align}
            J_{i, j}
            & = \frac{B_1^2}{2\hbar}
                \sum_{\ell = 1}^N c_i S_{i, \ell} \frac{1}{m\nu_\ell^2} c_j S_{j, \ell} \notag \\
            & = \sum_{\ell = 1}^N \nu_\ell
                    \biggl( \frac{c_i B_1}{\hbar} \frac{S_{i, \ell} \Delta z_\ell}{\nu_\ell} \biggr)
                    \biggl( \frac{c_j B_1}{\hbar} \frac{S_{j, \ell} \Delta z_\ell}{\nu_\ell} \biggr)\text,
        \end{align}
        introducing the extension of the ground state wave function of normal mode~$\ell$, $\Delta z_\ell \coloneq \sqrt{\hbar/2m\nu_\ell}$.
        This leads to the commonly\hyp found expression
        \begin{equation}
            J_{i, j} = \sum_{\ell = 1}^N \nu_\ell \epsilon_{i, \ell} \epsilon_{j, \ell}
            \label{eq:jcouplings}
        \end{equation}
        that uses the dimensionless ion--phonon couplings $\epsilon_{j, \ell} \coloneq \frac{c_j B_1}{\hbar} \frac{S_{j, \ell} \Delta z_\ell}{\nu_\ell}$.
    
    \subsection{Electromagnetic radiation}\label{app:magic:em}
        Finally, we consider the interaction of the ion string with mw radiation driving the magnetic dipole transitions between the qubit levels of interest.
        For this, we first introduce mode creation and annihilation operators
        \begin{equation}
            a_j^\dagger
            \coloneq \frac{Q_j}{2 \Delta z_j} + \frac{\Delta z_j}{\ii \hbar} P_j
            \quad \text{and} \quad
            a_j
            \coloneq \frac{Q_j}{2 \Delta z_j} - \frac{\Delta z_j}{\ii \hbar} P_j\text,
        \end{equation}
        with which we can write
        \begin{equation}
            \tilde H
            = {\underbrace{\hbar \sum_{j = 1}^N \nu_j a_j^\dagger a_j
            - \frac\hbar2 \sum_{j = 1}^N \omega(\bar z_j) \sigma_{\mathrm z}^{(j)}}_{\eqcolon\,\tilde H_0}}
            \:{\underbrace{\!\!{} - \frac\hbar2 \sum_{i < j} J_{i, j} \sigma_{\mathrm z}^{(i)} \sigma_{\mathrm z}^{(j)}}_{\eqcolon\,H_{\text{int}}}}\text,
            \label{eqn:tildehmode}
        \end{equation}
        again dropping irrelevant identity\hyp like terms.
        
        Next, following~\cite{wunderlich2002conditional}, we look at the interaction Hamiltonian of a linearly polarized monochromatic mw field of frequency~$\omega$ and phase~$\phi$ interacting with the ion chain,
        \begin{equation}
            H_{\mathrm M}
            = \hbar \Omega \sum_{j = 1}^N \sigma_{\mathrm x}^{(j)} \cos(k z_j - \omega t + \phi)
            = \frac{\hbar \Omega}{2} \sum_{j = 1}^N \bigl( \sigma_+^{(j)} + \sigma_-^{(j)} \bigr)
                                                    \bigl( \ee^{\ii (k z_j - \omega t + \phi)}
                                                          + \ee^{-\ii (k z_j - \omega t + \phi)} \bigr)\text,
        \end{equation}
        where $\Omega = \vec\mu \cdot \vec B/\hbar$ is the Rabi frequency.
        Note that, given the form of the spin Hamiltonian, we have $\sigma_{\mathrm z} = \ketbra00 - \ketbra11$ and therefore $\sigma_+ = \ketbra10 = (\sigma_{\mathrm x} - \ii \sigma_{\mathrm y})/2$.
    
        Expressing the positions in terms of the mode creation and annihilation operators introduced before, we obtain
        \begin{equation}
            H_{\mathrm M}
            = \frac{\hbar \Omega}{2} \sum_{j = 1}^N \bigl( \sigma_+^{(j)} + \sigma_-^{(j)} \bigr)
                                                    \bigl( \ee^{\sum_n \ii S_{j, n} \eta_n (a_n^\dag + a_n)
                                                                - \ii \omega t + \ii\phi_j}
                                                           + \text{h.c.} \bigr)\text,
           \label{eqn:lmintstart}
        \end{equation}
        where now $\phi_j \coloneq \phi + k \bar z_j$.
        We then once again transform to the frame defined by $U$ and, successively, move to the interaction picture with respect to $\tilde H_0$ defined in \cref{eqn:tildehmode} via $\tilde H_{\mathrm M}^{\mathrm I} = \ee^{\ii \tilde H_0 t/\hbar} \tilde H_{\mathrm M} \ee^{-\ii \tilde H_0 t/\hbar}$.
        Defining $\Delta_j \coloneq \omega - \omega_j$ and $\eta'_{j, n} \ee^{\ii \varphi_{j, n}} \coloneq S_{j, n} \eta_n - \ii \epsilon_{j, n}$, we arrive at (cf.~\cref{app:Hderivation})
        \begin{multline}
            \tilde H_{\mathrm M}^{\mathrm I, \text{RWA}}
            = \frac{\hbar \Omega}{2} \sum_{j = 1}^N \Bigl(
                 \sigma_+^{(j)}
                    \ee^{-\ii \Delta_j t + \ii \phi_j}
                    \ee^{\ii \sum_n \eta'_{j, n} [ a_n(t) \ee^{-\ii \varphi_{j, n}} + a_n^\dag(t) \ee^{\ii\varphi_{j, n}} ]}
                    \ee^{\ii \sum_n \sum_{k \neq j} S_{j, n} \eta_n \epsilon_{k, n} \sigma_{\mathrm z}^{(k)}} \\*[-3mm]
                + \sigma_-^{(j)}
                    \ee^{\ii \Delta_j t - \ii \phi_j}
                    \ee^{-\ii \sum_n \eta'_{j, n} [ a_n(t) \ee^{-\ii \varphi_{j, n}} + a_n^\dag(t) \ee^{\ii\varphi_{j, n}} ]}
                    \ee^{-\ii \sum_n \sum_{k \neq j} S_{j, n} \eta_n \epsilon_{k, n} \sigma_{\mathrm z}^{(k)}} 
            \Bigr)\text,
            \label{eq:HtildeIRWA}
        \end{multline}
        where we have also adopted the rotating wave approximation neglecting fast rotating terms and defined $a_n(t) \coloneq a_n \ee^{-\ii t \nu_n}$.
        As we saw before, with mw or even rf radiation, the standard LDPs are negligible so that the terms containing $\sigma_{\mathrm z}$ can be safely neglected; therefore,
        \begin{equation}
            \tilde H_{\mathrm M}^{\mathrm I, \text{RWA}}
            \approx \frac{\hbar \Omega}{2} \sum_{j = 1}^N \Bigl(
                 \sigma_+^{(j)}
                    \ee^{-\ii \Delta_j t + \ii \phi_j}
                    \ee^{\ii \sum_n \eta'_{j, n} [ a_n(t) \ee^{-\ii \varphi_{j, n}} + a_n^\dag(t) \ee^{\ii\varphi_{j, n}} ]}
                + \sigma_-^{(j)}
                    \ee^{\ii \Delta_j t - \ii \phi_j}
                    \ee^{-\ii \sum_n \eta'_{j, n} [ a_n(t) \ee^{-\ii \varphi_{j, n}} + a_n^\dag(t) \ee^{\ii\varphi_{j, n}} ]}
            \Bigr)\text.
            \label{eq:hrwanoexp}
        \end{equation}
        Note that the effective LDP is, for all practical purposes, $\eta'_{j, n} \approx \epsilon_{j, n}$ and $\varphi_{j, n} = -\frac\pi2$.
        We thus find that, for a radiation field on resonance with the transition frequency of qubit~$k$, expanding to zeroth order in the effective LDPs leads to
        \begin{equation}
            \tilde H_{\mathrm M}^{\mathrm I, \text{RWA}}
            \approx \frac{\hbar \Omega}{2} \sum_{j = 1}^N \Bigl(
                \sigma_{\mathrm x}^{(j)} \cos(-\Delta_j t + \phi_j) + \sigma_{\mathrm y}^{(j)} \sin(-\Delta_j t + \phi_j)
            \Bigr)\text.
            \label{eq:hrwa}
        \end{equation}
        This is called the \emph{carrier Hamiltonian}, as it is resonant for the case $\Delta = 0$.
        Despite the lowest\hyp order expansion, it already contains off\hyp resonant effects that go beyond the standard Rabi Hamiltonian from \cref{eq:rabi}.
        Higher\hyp order expansions will be considered systematically in \cref{app:osd:sidebands}.
    
    \subsection{Summary}
        To conclude, for the purpose of our optimizations, we are left with a ZZ~coupling reminiscent of the Hamiltonian in liquid NMR and \emph{resonant} ($\Delta = 0$, $\omega = \omega_k$ for one particular ion~$k$) microwave excitations of the hyperfine transitions described by the simple Hamiltonian
        \begin{equation}
            \tilde H_{\text{Rabi}}^{(k)}
            = \frac{\hbar\Omega}{2} \Bigl( \sigma_{\mathrm x}^{(k)} \cos\phi + \sigma_{\mathrm y}^{(k)} \sin\phi \Bigr)\text,
            \tag{\ref{eq:rabi}}
        \end{equation}
        with the Rabi frequency $\Omega$ and the phase\footnote{%
            Here we have dropped the negligible dependence of the phase on the equilibrium position~$\bar z_k$.%
        } of the mw radiation~$\phi$.
        This gives rise to a control landscape, with single\hyp qubit rotations around axes contained in the $xy$-plane of the Bloch sphere, analogous to the one present in NMR systems~\cite{PhysRevA.72.042331} for which optimal control protocols have been extensively investigated.

        Considering Rabi frequencies of the order of tens of kilohertz, single\hyp qubit operations can be performed within microseconds. For realistic values of the magnetic gradient, $B_1 \sim \mathcal O(\qty{10}{\tesla\per\meter})$, the couplings $J_{i, j} \sim \qty{e2}{\hertz} \ll \Omega$.
        Thus, single\hyp qubit operations can be treated, in a first approximation, as instantaneous compared to the timescale of the multi\hyp qubit dynamics governed by $J_{i,j}$.
        Moreover, the slow multi\hyp qubit dynamics, with characteristic timescale in the milliseconds, implies that among the various sources of errors that need to be considered when looking at the system as an open quantum system (cf.~\cref{app:noise}), dephasing plays a central role.
        Indeed, realistically reachable values for the dephasing time, upon using dynamical decoupling strategies during free evolution times~\cite{PhysRevLett.110.200501}, are around hundreds of milliseconds.
        As a comparison, the theoretically fastest gate execution time for a single CNOT gate under the control landscape we are considering is $\pi/4J \sim \unit{\milli\second}$~\cite{PhysRevLett.88.237902}.
    
        While dephasing has a central role, it should be clear from our previous derivation that it is not the only error affecting our system (cf. \cref{app:noise}).
        Other error sources that can be taken into account include the effect of higher\hyp order corrections such as the off\hyp resonant interaction described above or the AC~Stark lightshift that would arise when perturbatively solving the time\hyp dependent Hamiltonian in \cref{eq:hrwa} or sideband interactions.
        The effect of the phonon bath and heating may also affect the quality of optimized pulse sequences for multi\hyp qubit gates.

\section{Detailed derivation of the \texorpdfstring{interaction picture Hamiltonian $\tilde{H}_{\mathrm M}^{\mathrm I}$}{light-matter Hamiltonian in the interaction picture}}\label{app:Hderivation}
    Consider the interaction of the ion string with mw radiation driving the magnetic dipole transitions between the qubit levels of interest.
    In this \namecref{app:Hderivation}, we fill in the gaps that lead from \cref{eqn:lmintstart} to \cref{eq:HtildeIRWA}.
    Our starting point is
    \begin{equation}
        H_{\mathrm M}
        = \frac{\hbar \Omega}{2} \sum_{j = 1}^N \bigl( \sigma_+^{(j)} + \sigma_-^{(j)} \bigr)
                                                \bigl( \ee^{\sum_n \ii S_{j, n} \eta_n (a_n^\dag + a_n)
                                                            - \ii \omega t + \ii\phi_j}
                                                       + \text{h.c.} \bigr)\text.
       \tag{\ref{eqn:lmintstart}}
    \end{equation}
    We transform to the frame defined by the $U$ introduced in \cref{eqn:utransform}. Note that
    \begin{equation}
        U
        = \exp\biggl( \frac{\ii}{2\hbar} \vec p^\transpose H_V^{-1}(\bar{\vec z}) \tilde{\vec\sigma}_{\mathrm z} \biggr)
        = \exp\biggl( \frac12 \sum_{j, \ell = 1}^N \epsilon_{j, \ell} (a_\ell - a_\ell^\dag) \sigma_{\mathrm z}^{(j)} \biggr)\text.
    \end{equation}
    Using this form of the frame transformation, it is immediate to see that
    \begin{subequations}
        \begin{align}
            U \sigma_\pm^{(j)} U^\dagger
            & = \sigma_\pm^{(j)} \exp\biggl( \mp\sum_{n = 1}^N \epsilon_{j, n} (a_n - a_n^\dag) \biggr) \\
            U a_n^{(\dagger)} U^\dagger
            & = a_n^{(\dagger)} + \frac12 \sum_{k = 1}^N \epsilon_{k, n} \sigma_{\mathrm z}^{(k)}\text,
        \end{align}
    \end{subequations}
    where we have used the fact that $\comm{\sigma_{\mathrm z}^{(i)}}{\sigma_+^{(j)}} = -2\delta_{i, j} \sigma_+^{(j)}$ given our definition for the raising operator.
    With these transformations we obtain
    \begin{align}
        \tilde H_{\mathrm M}
        & = U H_{\mathrm M} U^\dagger \notag \\
        & = \frac{\hbar \Omega}{2} \sum_{j = 1}^N \Bigl(
            \sigma_+^{(j)} \ee^{-\sum_n \epsilon_{j, n}(a_n - a_n^\dag)}
            + \text{h.c.}
          \Bigr) \Bigl(
            \ee^{\sum_n \ii S_{j, n} \eta_n (a_n^\dag + a_n + \sum_k \epsilon_{k, n} \sigma_{\mathrm z}^{(k)})
                 - \ii \omega t + \ii \phi_j} + \text{h.c.}
          \Bigr)\text.
    \end{align}
    
    We finally move to the interaction picture with respect to
    \begin{equation}
        \tilde H_0
        = \hbar \sum_{j = 1}^N \nu_j a_j^\dagger a_j
          - \frac\hbar2 \sum_{j = 1}^N \omega(\bar z_j) \sigma_{\mathrm z}^{(j)}
    \end{equation}
    via $\tilde{H}^{\mathrm I} = \ee^{\ii H_0 t/\hbar} \tilde H \ee^{-\ii H_0 t/\hbar}$.
    For this, we use
    \begin{subequations}
        \begin{align}
            \ee^{-\frac\ii2 \sum_j \omega(\bar z_j) \sigma_{\mathrm z}^{(j)} t} \sigma_\pm^{(k)}
            \ee^{\frac\ii2 \sum_j \omega(\bar z_j) \sigma_{\mathrm z}^{(j)} t}
            & = \sigma_\pm^{(k)} \ee^{\pm\ii \omega(\bar z_k) t} \\
            \ee^{\ii \sum_j \nu_j a_j^\dagger a_j t} a_n
            \ee^{-\ii \sum_j \nu_j a_j^\dagger a_j t}
            & = a_n \ee^{-\ii t \nu_n}
              \eqcolon a_n(t)
        \end{align}
    \end{subequations}
    to get
    \begin{equation}
        \tilde H_{\mathrm M}^{\mathrm I}
        = \frac{\hbar \Omega}{2} \sum_{j = 1}^N \Bigl(
               \sigma_+^{(j)} \ee^{\ii \omega_j t} \ee^{-\sum_n \epsilon_{j, n} (a_n(t) - a_n^\dag(t))}
                + \text{h.c.}
           \Bigr) \times {} \\* \Bigl(
               \ee^{\sum_n \ii S_{j, n} \eta_n (a_n^\dag(t) + a_n(t) + \sum_k \epsilon_{k,n} \sigma_{\mathrm z}^{(k)})
                    - \ii \omega t + \ii \phi_j)}
               + \text{h.c.}
           \Bigr)\text,
    \end{equation}
    where we defined $\omega_j \coloneq \omega(\bar z_j)$ for brevity.
    We can then write down explicitly all the four terms comprising the new Hamiltonian using the facts that 
    \begin{itemize}
        \item for $X$, $Y$ such that $\Comm\big{X}{\comm XY} = \Comm\big{Y}{\comm XY} = 0$, we have $\ee^X \ee^Y = \ee^{X + Y+ \frac12 \comm XY}$
        \item with our definitions, $\sigma_\pm \ee^{\ii \alpha \sigma_{\mathrm z}} = \ee^{\pm\ii\alpha} \sigma_\pm$
    \end{itemize}
    to obtain
    \begin{multline}
        \tilde{H}_{\mathrm M}^{\mathrm I}
        = \frac{\hbar \Omega}{2} \sum_{j = 1}^N \Bigl(
            \sigma_+^{(j)}
                \ee^{-\ii (\omega - \omega_j) t + \ii \phi_j}
                \ee^{\ii \sum_n [(S_{j, n} \eta_n + \ii \epsilon_{j, n}) a_n(t)
                                 + (S_{j, n} \eta_n - \ii \epsilon_{j, n}) a_n^\dag(t)
                                 + \sum_{k \neq j} S_{j, n} \eta_n \epsilon_{k, n} \sigma_{\mathrm z}^{(k)}
                                ]} \\*[-3mm]
            + \sigma_-^{(j)}
                \ee^{\ii (\omega - \omega_j) t - \ii \phi_j}
                \ee^{-\ii \sum_n [(S_{j, n} \eta_n + \ii \epsilon_{j, n}) a_n(t)
                                 + (S_{j, n} \eta_n - \ii \epsilon_{j, n}) a_n^\dag(t)
                                 + \sum_{k \neq j} S_{j, n} \eta_n \epsilon_{k, n} \sigma_{\mathrm z}^{(k)}
                                ]} \\*
            + \sigma_+^{(j)}
                \ee^{\ii (\omega + \omega_j) t - \ii \phi_j}
                \ee^{-\ii \sum_n [(S_{j, n} \eta_n - \ii \epsilon_{j, n}) a_n(t)
                                 + (S_{j, n} \eta_n + \ii \epsilon_{j, n}) a_n^\dag(t)
                                 + \sum_{k \neq j} S_{j, n} \eta_n \epsilon_{k, n} \sigma_{\mathrm z}^{(k)}
                                ]} \\*
            + \sigma_-^{(j)}
                \ee^{-\ii (\omega + \omega_j) t + \ii \phi_j}
                \ee^{\ii \sum_n [(S_{j, n} \eta_n - \ii \epsilon_{j, n}) a_n(t)
                                 + (S_{j, n} \eta_n + \ii \epsilon_{j, n}) a_n^\dag(t)
                                 + \sum_{k \neq j} S_{j, n} \eta_n \epsilon_{k, n} \sigma_{\mathrm z}^{(k)}
                                ]}
        \Bigr)\text.
    \end{multline}
    
    In the rotating wave approximation, the terms oscillating with frequency $\omega + \omega_j$ can be dropped, leading to
    \begin{multline}
        \tilde H_{\mathrm M}^{\mathrm I, \text{RWA}}
        = \frac{\hbar \Omega}{2} \sum_{j = 1}^N \Bigl(
             \sigma_+^{(j)}
                \ee^{-\ii \Delta_j t + \ii \phi_j}
                \ee^{\ii \sum_n \eta'_{j, n} [ a_n(t) \ee^{-\ii \varphi_{j, n}} + a_n^\dag(t) \ee^{\ii\varphi_{j, n}} ]}
                \ee^{\ii \sum_n \sum_{k \neq j} S_{j, n} \eta_n \epsilon_{k, n} \sigma_{\mathrm z}^{(k)}} \\*[-3mm]
            + \sigma_-^{(j)}
                \ee^{\ii \Delta_j t - \ii \phi_j}
                \ee^{-\ii \sum_n \eta'_{j, n} [ a_n(t) \ee^{-\ii \varphi_{n, j}} + a_n^\dag(t) \ee^{i\varphi_{j, n}} ]}
                \ee^{-\ii \sum_n \sum_{k \neq j} S_{j, n} \eta_n \epsilon_{k, n} \sigma_{\mathrm z}^{(k)}} 
        \Bigr)\text,
        \tag{\ref{eq:HtildeIRWA}}
    \end{multline}
    defining $\Delta_j \coloneq \omega - \omega_j$ and $\eta'_{j, n} \ee^{\ii \varphi_{j, n}} \coloneq S_{j, n} \eta_n - \ii \epsilon_{j, n}$.

\section{Noise model}\label{app:noise}
    As discussed in the main text, various sources of noise need to be accounted for in order to model an actual experiment.
    {In \cref{sec:composite}, we already introduced corrections to the standard interaction Hamiltonian that arise by considering more terms in the RWA Hamiltonian in \cref{eq:hrwa} or higher orders in the method used to simulate the time\hyp dependent dynamics.
    Many of the ``errors'' arising from approximations can be reversed or avoided altogether by better calibration or pulse shaping according to a control model that explicitly accounts for these terms.
    However, there are effects whose dynamics cannot be traced back to ``approximations of convenience,'' most prominently the ones due to the phonon modes.
    Keeping track of the infinite\hyp dimensional harmonic oscillators is not feasible even if a pure state of these modes could be prepared.
    Still, the modes mediate some important effects which can be derived explicitly.}
    
    Further noises that affect the system also in the absence of a driving field are the common dephasing, depolarization, and damping~\cite{cappellaro2011quantum}.
    These are described via the action of {experimentally\hyp calibrated} CPTP quantum channels or, equivalently, as dissipative terms in a Linblad master equation.
    These noises are assumed to act locally on each ion and to be uncorrelated between different ions.
        
    \subsection{Motional sidebands}\label{app:osd:sidebands}
        In a simplified picture, a microwave pulse should drive only the carrier transition, changing the internal state of the ion without affecting the phonon occupation.
        However, the same microwave pulse can also weakly couple internal transition to the creation and annihilation of phonons in the collective motional modes.
        This results in unwanted correlations between the qubit state and the motional state of the ions.
        The effect of the phonon--ion coupling during a pulse is already accounted for by the last line in \cref{eq:hrwa} that describes the motional sideband excitations to first order in the effective Lamb--Dicke parameter.
        To get a more systematic impression of the sideband effects, we go back to \cref{eq:hrwanoexp} and notice that
        \begin{align}
            \tilde H_{\mathrm M}^{\mathrm I, \text{RWA}}
            & \approx \frac{\hbar \Omega}{2}
                 \sum_{j = 1}^N \sigma_+^{(j)} \ee^{-\ii \Delta_j t + \ii \phi_j}
                 \prod_{k = 1}^N \mathcal D_k(\ii \eta'_{j, k} \ee^{\ii(\nu_k t + \varphi_{j, k})}) + \text{h.c.} \\
            & = \frac{\hbar \Omega}{2}
                 \sum_{j = 1}^N \sigma_+^{(j)} \ee^{-\ii \Delta_j t + \ii \phi_j}
                 \prod_{k = 1}^N \sum_{n, m=0}^\infty \braket{m | \mathcal D_k(\ii \eta'_{j, k} \ee^{\ii(\nu_k t + \varphi_{j, k})}) | n} \; {\ket m}_k \prescript{}k{\bra n} + \text{h.c.,}
        \end{align}
        where, following~\cite{RevModPhys.75.281}, we introduced the displacement operator of mode~$k$, $\mathcal D_k(\alpha) = \ee^{\alpha a_k^\dag - \alpha^* a_k}$ and its Fock basis representation for each mode.
        The displacement operator has Fock basis elements are given by~\cite{Cahill1969}
        \begin{equation}
            \braket{m | \mathcal D(\alpha) | n}
            = \sqrt{\frac{n!}{m!}} \alpha^{m-n} \ee^{-\abs\alpha^2 / 2} L_n^{(m-n)}(\abs\alpha^2)
        \end{equation}
        where $L_n^{(j)}$ are generalized Laguerre polynomials of degree~$n$ and order~$j$.
        Notice that, in order to keep the order non\hyp negative, we can use the fact that $\braket{m | \mathcal D(\alpha) | n} = \braket{n | \mathcal D_k(-\alpha) | m}^*$, to obtain
        \begin{equation}
            \braket{m | \mathcal D(\alpha) | n}
            = \sqrt{\frac{\min(m, n)!}{\max(m, n)!}}
              \sgn^{m - n}(m - n)
              \abs\alpha^{|m - n|}
              \ee^{\ii (m - n) \arg\alpha}
              \ee^{-\abs\alpha^2/2}
              L_{\min(m, n)}^{(\abs{m - n})}(\abs\alpha^2)\text. 
        \end{equation}
        This finally yields
        \begin{align}
            \tilde H_{\mathrm M}^{\mathrm I, \text{RWA}}
            & \approx \frac{\hbar \Omega}{2}
                 \sum_{j = 1}^N \sigma_+^{(j)} \ee^{-\ii \Delta_j t + \ii \phi_j}
                 \prod_{k = 1}^N \ee^{-\eta_{j, k}^{\prime2} / 2}
                 \sum_{s = -\infty\vphantom(}^\infty \sum_{n = \max(0,-s)}^\infty
                    \sqrt{\frac{n_<!}{n_>!}}
                    \sgn^s(s)
                    \eta_{j, k}^{\prime\abs s}
                    \ii^s
                    \ee^{\ii s (\nu_k t + \varphi_{j, k})}
                    L_{n_<}^{\abs s}(\eta_{j, k}^{\prime2})
                    {\ket{n + s}}_k \prescript{}k{\bra n} + \text{h.c.} \notag \\ 
            & = \frac{\hbar}{2}
                \sum_{j = 1}^N \sigma_+^{(j)} \ee^{-\ii \Delta_j t + \ii \phi_j}
                \prod_{k = 1}^N
                \sum_{s = -\infty\vphantom(}^\infty \sum_{n = \max(0,-s)}^\infty
                    \Omega_{n, n+s}^{j, k}
                    \ii^{\abs s}
                    \ee^{\ii s (\nu_k t + \varphi_{j, k})} {\ket{n + a}}_k \prescript{}k{\bra n} + \text{h.c.},
        \end{align}
        where $n_<$ ($n_>$) is the lesser (greater) between $n$ and $n + s$, the identity $\ii^s \sgn^s(s) = \ii^{\abs s}$ has been used, and
        \begin{equation}
            \Omega_{n, n + s}^{j, k}
            \coloneq \Omega \sqrt{\frac{n_<!}{n_>!}} \ee^{-\eta_{j, k}^{\prime2} / 2}
                     \eta_{j, k}^{\prime\abs s} L_{n_<}^{\abs s}(\eta_{j, k}^{\prime2})\text.
        \end{equation}
        This general expression may now be used to obtain the interaction with the motional sideband to any order in the Lamb--Dicke parameter.
        In particular, we find $\Omega_{n, n + s}^{j, k} = \mathcal O(\eta_{j, k}^{\prime s})$ and
        \begin{subequations}
        \begin{gather}
            \Omega_{n, n}^{j, k}
            = \Omega \bigl( 1 - \eta_{j, k}^{\prime2} (n + 1/2) + \mathcal O(\eta_{j, k}^{\prime4}) \bigr) \\[1mm]
            \begin{alignat}{3}
                \Omega_{n, n -1}^{j, k}
                & = \Omega \bigl( \eta_{j, k}' \sqrt n + \mathcal O(\eta_{j, k}^{\prime3}) \bigr)
                &\quad&\quad&
                \Omega_{n, n + 1}^{j, k}
                & = \Omega \bigl( \eta_{j, k}' \sqrt{n +1} + \mathcal O(\eta_{j, k}^{\prime3}) \bigr) \\
                \Omega_{n, n -2}^{j, k}
                & = \frac\Omega2 \bigl( \eta_{j, k}^{\prime2} \sqrt{n (n -1)} + \mathcal O(\eta_{j, k}^{\prime4}) \bigr)
                &\qquad&&
                \Omega_{n, n +2}^{j, k}
                & = \frac\Omega2 \bigl( \eta_{j, k}^{\prime2} \sqrt{(n +1)(n +2)} + \mathcal O(\eta_{j, k}^{\prime4}) \bigr)\text,
            \end{alignat}
        \end{gather}
        \end{subequations}
        so that using the Fock basis representations of the creation and annihilation operators, we obtain the second\hyp order expansion
        \begin{multline}
            \tilde H_{\mathrm M}^{\mathrm I, \text{RWA}}
            \approx \frac{\hbar \Omega}{2}
                \sum_{j = 1}^N \sigma_+^{(j)} \ee^{-\ii \Delta_j t + \ii \phi_j} \Biggl(
                    1
                    - \sum_{k = 1}^N \eta_{j, k}^{\prime2} (a_k^\dag a_k^{\vphantom\dag} + 1/2) \\
                    + \ii \sum_{k = 1}^N \eta_{j, k}' (
                         a_k \ee^{-\ii (\nu_k t + \varphi_{j, k})}
                         + a_k^\dag \ee^{\ii (\nu_k t + \varphi_{j, k})}) \\
                         - \frac12 \smash{\sum_{\substack{k, k' = 1 \\ k \neq k'}}^N}
                              \eta_{j, k}' \eta_{j, k'}' (
                                 \ee^{-\ii (\nu_k + \nu_{k'}) t - \ii (\varphi_{j, k} + \varphi_{j, k'})} a_k a_{k'}
                                 + \ee^{\ii (\nu_k + \nu_{k'}) t + \ii (\varphi_{j, k} + \varphi_{j, k'})} a_k^\dag a_{k'}^\dag
                                 + 2 \ee^{\ii (\nu_k - \nu_{k'}) t + \ii (\varphi_{j, k} - \varphi_{j, k'})} a_k^\dag a_{k'}
                             ) \\
                        - \frac12 \sum_{k = 1}^N \eta_{j, k}^{\prime2} \bigl(
                            \ee^{-2 \ii (\nu_k t + \varphi_{j, k})} a_k^2
                            + \ee^{2 \ii (\nu_k t + \varphi_{j, k})} (a_k^\dag)^2
                        \bigr)
                        + \mathcal O(\eta^{\prime3})
                \Biggr) + \text{h.c.}
        \end{multline}
        Compared with \cref{eq:hrwa}, we again have the carrier Hamiltonian in the first line; however, it now contains a second\hyp order correction due to the mode population, i.e., the temperature of the ion chain.
        The second line contains effects of the first sideband\footnote{%
            Terms that are resonant (no fast oscillations) for $\Delta = \nu$ are called the \emph{blue} sideband, where as those resonant for $\Delta = -\nu$ comprise the \emph{red} sideband.%
        }, a result of a first\hyp order expansion in the Lamb--Dicke parameter.
        Finally, terms of second order manifest in the correction to the carrier resonance already mentioned, in the mixing between two first sidebands as well as in second sidebands.
        
        These terms are used as the basis for the derivation of a dissipative term in a Linblad master equation---equivalently for the derivation of the corresponding Kraus operators of a CPTP dynamical map---or, alternatively, can be used for a full unitary evolution with truncated normal mode Hilbert spaces followed by tracing out the phononic degrees of freedom.
    
    \subsection{Depolarizing noise}\label{app:osd:depolarizing}
        Depolarization can be interpreted as a stochastic error channel where the qubit undergoes a $\sigma_{\mathrm x}$, $\sigma_{\mathrm y}$, or $\sigma_{\mathrm z}$ error with some probability.
        As a result, depolarization affects both coherences and populations.
        This error acts isotropically on the qubit state. 
        
        The Kraus operators for the depolarizing channel are 
        \begin{equation}
            M_0 = \sqrt{1 - p} \, \mathbb{I}\text, \quad
            M_i = p/3 \sigma_i\text,
        \end{equation}
        with the error probability $p = 1 - \ee^{-\Gamma_{\text{depol}} t}$, where $\Gamma_{\text{depol}}$ is the depolarizing rate.
    
    \subsection{Amplitude damping}\label{app:osd:damping}
        Amplitude damping models the irreversible decay from the excited state to the ground state for a single qubit.
        Relaxation changes the populations of the computational basis states and corresponds, physically, to a loss of energy from the qubit to the environment. 
        
        The Kraus operators for the amplitude damping channel are 
        \begin{equation}
            M_0 = \ketbra00 + \sqrt{1 - p} \ketbra11\text, \quad
            M_1 = \sqrt p \, \ketbra01\text,
        \end{equation}
        with the error probability $p = 1 - \ee^{-\Gamma_{\text{damp}} t}$, where $\Gamma_{\text{damp}}$ is the damping rate.
    
    \subsection{Dephasing}\label{app:osd:dephasing}
        Dephasing is associated to the loss of phase coherence between the qubit states without directly changing their population and is related to fluctuations of the qubit transition frequencies due to, e.g., magnetic field noise or phase noise in the control fields. 
        The Kraus operators for the dephasing channel are 
        \begin{equation}
            M_0 = \sqrt{1 - p/2} \, \mathbb{I}\text, \quad
            M_1 = \sqrt{p/2} \, \sigma_{\mathrm z}\text,
        \end{equation}
        with the error probability $p = 1 - \ee^{-\Gamma_{\text{deph}} t}$, where $\Gamma_{\text{deph}} = 1/T_2$ is the dephasing rate.
        
        Note that this form of the error probabilities reflects the assumption of having a Markovian environment~\cite{cappellaro2011quantum}.
        This is an effective description that is applied in the absence of spectral information.
        When applying dynamical decoupling, the non\hyp Markovianity is key, physically, for the success in extending the dephasing time $T_2$ by orders of magnitude, like, e.g., in~\cite{PhysRevLett.110.200501}, where coherence times increasing from \qty{100}{\micro\second} to \qty{10}{\milli\second} are reported.
    
    \subsection{State Preparation and Measurement (SPAM)}
        SPAM errors can be included in the error model as bit-flip quantum channels after ideal state preparation and, again, before ideal measurements. In this work we have not considered SPAM errors, nor finite sample noise, when evaluating our solutions.

\clearpage
\section{Benchmarking against the literature}\label{app:comparisons}
    In this appendix, we offer more details on the comparison between literature results and the multi\hyp controlled gates that we can synthesize with our optimization as summarized in \cref{tab:CCCCX_parameters_robust}.

    \subsection{Comparison with GRAPE}
        We start by comparing with the results obtained using the Gradient Ascent Pulse Engineering (GRAPE) algorithm in~\cite{PhysRevA.72.042331}.
        GRAPE is a gradient\hyp based first\hyp order method for optimal pulse sequence design.  
        In \cite{PhysRevA.72.042331}, the authors consider an NMR system with drift Hamiltonian and control Hamiltonian given by 
        \begin{align}
        	H_0
        	& = \frac{\hbar \pi \tilde J}{2} \sum_{i < j} \sigma_{\mathrm z}^{(i)} \sigma_{\mathrm z}^{(j)}
        	\label{eq:H0A} \\
        	H_{\mathrm c}(t)
        	& = \hbar \sum_i \bigl( u^{(i)}_{\mathrm x}(t) \sigma_{\mathrm x}^{(i)} + u^{(i)}_{\mathrm y}(t) \sigma_{\mathrm y}^{(i)})\text.
        \end{align} 
        Assuming the control fields to be piecewise constant, it is easy to see that the control Hamiltonian corresponds to the Rabi Hamiltonian in \cref{eq:rabi} with $\Omega = 2\sqrt{u_{\mathrm x}^2 + u_{\mathrm y}^2}$ and $\tan\phi = u_{\mathrm y}/u_{\mathrm x}$.
        The propagator for a series of $L$~pulses is then given by
        \begin{equation}
        	V_L(T, 0)
        	= \prod_{i = 1}^L \exp\biggl\{
        	      -\ii \Delta t \biggl[
        	          H_0
        	          + \sum_{j = 1}^N \bigl( u^{(j)}_{\mathrm x, i} \sigma_{\mathrm x}^{(j)}
        	                                  + u^{(j)}_{\mathrm y, i} \sigma_{\mathrm y}^{(j)} \bigr)
                  \biggr]
              \biggr\}\text,
        \end{equation}
        where $N$ is the number of qubits, $T= L \Delta t$, and we have a total of $2N L$ control parameters $\{ u^{(j)}_{\mathrm x, i}, u^{(j)}_{\mathrm y, i}\}$ over which the optimization is performed.
        In \cite{PhysRevA.72.042331}, the author maximize the trace fidelity
        \begin{equation}
        	F_{\mathrm g}\bigl(U_{\text{target}}, V_L\bigr)
            \coloneq \frac{1}{2^N} \Abs\mbig{\Tr\bigl[U_{\text{target}}^\dag V_L\bigr]}\text,
            \tag{\ref{eq:gatefid}}
        \end{equation} 
        and search for the minimum time $T^\star$ such that for $T \geq T^\star$ the trace fidelity is greater than a fixed threshold.
        
        Here, for a fair comparison, we also set all the coupling constants to the same value in our optimization and use the fact that the coupling constants appearing in our drift Hamiltonian are equal to $\pi$ times the $\tilde J$ coupling in \cref{eq:H0A}.
        From \cref{tab:allcomparison}, we see that our solutions have durations comparable to the ones from~\cite{PhysRevA.72.042331}.
        While GRAPE solutions for CCX and CCCX have slightly shorter times, our solution give higher fidelity.
        The opposite is the case for more complex gates, i.e., the CCCCX, where we obtain a sizable advantage in the duration, but with a lower fidelity.

    \subsection{Comparison with similar variational ansatz}
        Moving to the case in which a variational ansatz equivalent to the one use here is employed, we consider the results in~\cite{PhysRevA.91.032311}, where the authors optimized a layered ansatz equivalent to ours for \toffoli3 and \toffoli4 gates using Newton’s gradient-based method.
        
        We start by comparing the duration in the case of equal couplings in the first two rows of the second section of \cref{tab:allcomparison}.
        There, the duration for pulse sequences for \toffoli3 and \toffoli4 are taken from eq.~(4) and eq.~(9) in~\cite{PhysRevA.91.032311}.
        In the third row of \cref{tab:allcomparison}, we compare our solution reported in the main text with the solution in eq.~(23) of~\cite{PhysRevA.91.032311} in which the authors consider the unequal coupling case in the context of mw-driven magnetic gradient traps.
        
        From these comparisons we see that our solutions are always giving smaller durations.
        The advantage also seems to grow in the case of unequal couplings and for controlled operations on larger number of qubits.
        
    \subsection{Quantum Fourier Transform benchmark}
        We conclude with the comparison of our optimization routine with literature results for another relevant target: the quantum Fourier transform~(QFT).
        As stated in \cite{PhysRevA.91.032311}, for the compilation of the QFT on an all-to-all connected system, numerical optimization does not gain much advantage with respect to the duration of the decomposition into standard gates (controlled phase gate, Hadamard, and SWAP gates) derived in the NMR literature~\cite{dorai2005efficient,price2000multiqubit,PhysRevA.91.032311} and given by $\tau = \pi (n +3)/4J$---where the factor~$\pi$ is added here to allow the comparison with our form of the Ising-like Hamiltonian. 
        
        In the third section of \cref{tab:allcomparison}, we compare this standard decomposition time with the results in~\cite{PhysRevA.91.032311} obtained using GRAPE, and to our solutions.
        We see that our variational ansatz in this case can find solutions that are suboptimal with respect to the literature ones but still comparable. 
        
        The fourth section of \cref{tab:allcomparison} instead compares between our solution and the optimized QFT circuit in~\cite{2016SciA....2E0093P} that is tailored to a MAGIC trapped\hyp ion platform.
        Note that, using the $J$\hyp couplings reported in~\cite{2016SciA....2E0093P}, the trace fidelity between the target QFT and the circuit in eq.~(8) of~\cite{2016SciA....2E0093P} would be $0.998$ for a duration of \qty{8.6}{\milli\second}.
        We are able to find solutions with fidelity $\geq 0.9999$, duration of \qty{7.7}{\milli\second}, and a comparable number of multi\hyp qubit Ising gates.
        
        Finally, in the last section of \cref{tab:allcomparison}, we compare our results also to what can be obtained using the tools in~\cite{bassler2023synthesis}\footnote{%
            In particular, we employ the software developed for solving the LP problem of eq.~(2.5) of \cite{bassler2023synthesis} using GLPK.%
        }.
        In order to have a fair comparison, we use as targets for our optimization the $\mathsf{GCR}_{\mathsf Z}(A_1)$ gates defined in eq.~(3.5) of \cite{bassler2023synthesis} and used in their section~3.3 as the main component of their QFT decomposition.
        For our optimization, we use the following parameters: axial trap frequency of $2\pi\times \qty{120}{\kilo\hertz}$, magnetic gradient of $\qty{100}{\tesla\per\meter}$, and the $J$\hyp coupling given by the software in~\cite{bassler_zipper_2022_source}.
        With high fidelity ($\geq 0.99999$) we obtain equal durations of the $\mathsf{GCR}_{\mathsf Z}(A_1)$ gates with $n=3$ and $n=4$ qubits when compared to the time optimal results in~\cite{bassler2023synthesis}.
        We would like to stress that, while we find realization with the same optimal time duration for the $\mathsf{GCR}_{\mathsf Z}$ gates, our variational ansatz is not equivalent to the LP problem solved in \cite{bassler2023synthesis}.
        Indeed, the latter assumes $\sigma_{\mathrm x}$~pulses and the possibility of changing the qubit encodings\footnote{%
            It would be interesting to compare the duration and quality of our solutions versus the heuristic method for diagonal matrix synthesis in~\cite{bassler2023synthesis}.
            However, this lies beyond the scope of the present paper since in the heuristic of~\cite{bassler2023synthesis}, ancillary qubits as well as ``recode'' operations are considered.%
        }.
        
        All in all, what our results show is that for the compilation of general unitaries, our approach can yield short time circuits with better (or optimal) performance with respect to previous results in the literature employing a similar variational ansatz (for the cases considered here of \toffoli N and QFT), and comparable performance to the GRAPE method while presenting the advantages discussed in the main text.
        
\section{\toffoli4 and \toffoli5 robust optimization}\label{app:robust}
    In this appendix, we report the robustness analysis for the \toffoli4 and \toffoli5 gates.
    Compare to the case of the \toffoli3, we see that the robust optimization offers greater advantages.
    
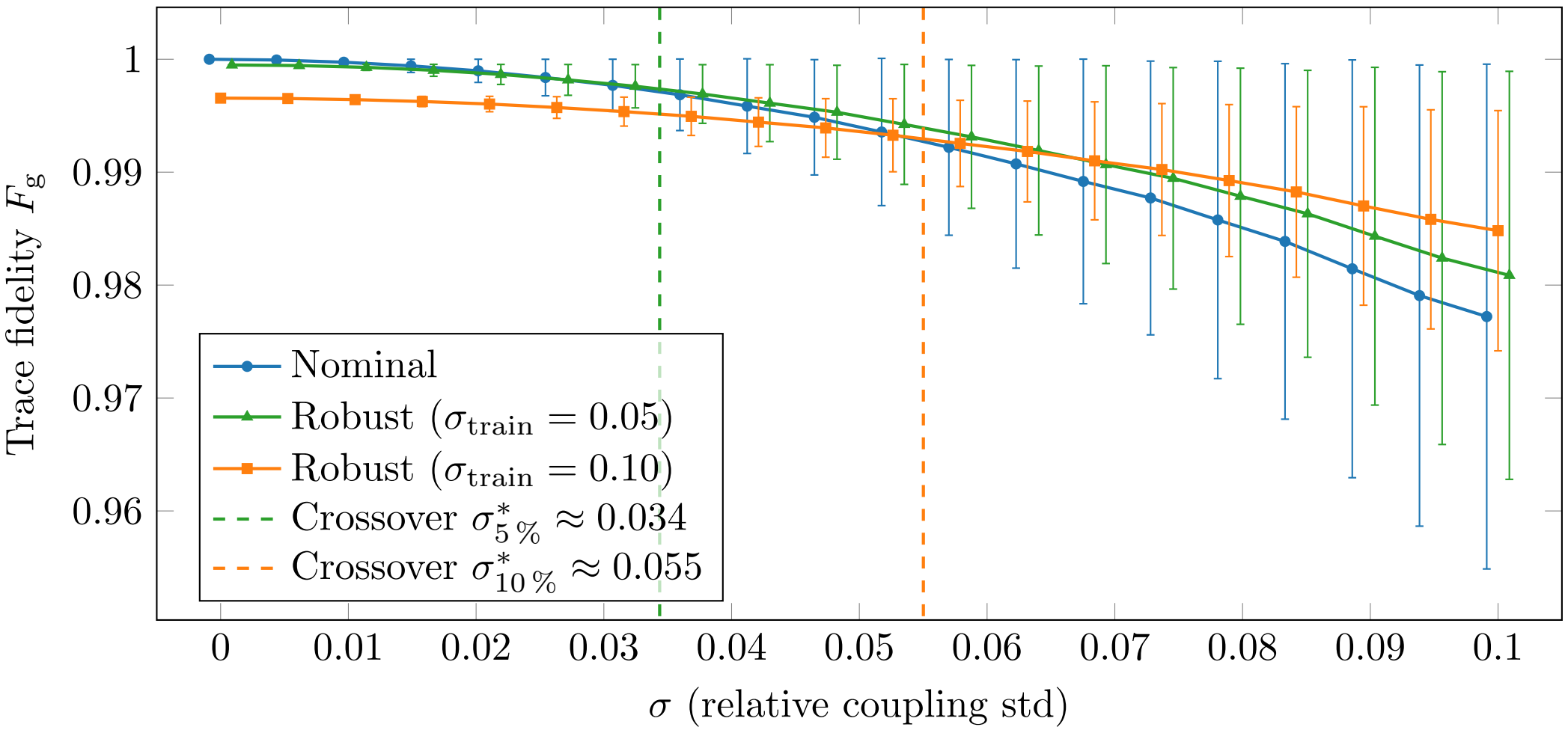
\begin{figure*}[htbp]
        \centering
            \begin{tikzpicture}
        \pgfplotstableread[col sep=comma]{\currentimportpath CCCX_fidelity_vs_sigma_comparison.csv}\data
        \begin{axis}[xlabel={$\sigma$ (relative coupling std)},
                     ylabel={Trace fidelity $F_{\mathrm g}$},
                     legend pos=south west,
                     xmin=-.005, xmax=.105,
                     error bars/y dir=both, error bars/y explicit,
                     width=14cm, height=7cm]
            \addplot[mark=*, mplblue,
                     xshift=-1mm, legend image post style={xshift=1mm},
                     x column filter=\data{solution}{nominal}]
                table[x=sigma, y=mean, y error=std] {\data};
            \addlegendentry{Nominal}

            \addplot[mark=triangle, mplgreen,
                     xshift=1mm, legend image post style={xshift=-1mm},
                     x column filter=\data{solution}{robust_5}]
                table[x=sigma, y=mean, y error=std] {\data};
            \addlegendentry{Robust ($\sigma_{\text{train}} = 0.05$)}

            \addplot[mark=square*, mplorange,
                     x column filter=\data{solution}{robust_10}]
                table[x=sigma, y=mean, y error=std] {\data};
            \addlegendentry{Robust ($\sigma_{\text{train}} = 0.10$)}

            \draw[mplgreen, thick, dashed] (.03436939125019287, .9) -- (.03436939125019287, 1.1);
            \addlegendimage{mplgreen, thick, dashed}
            \addlegendentry{Crossover $\sigma_{\qty{5}{\percent}}^* \approx 0.034$}
            \draw[mplorange, thick, dashed] (.05501279644127683, .9) -- (.05501279644127683, 1.1);
            \addlegendimage{mplorange, thick, dashed}
            \addlegendentry{Crossover $\sigma_{\qty{10}{\percent}}^* \approx 0.055$}
        \end{axis}
    \end{tikzpicture}
        \caption{%
            Trace fidelity $F_{\mathrm g}$ as a function of the relative Gaussian noise~$\sigma$ for the solutions obtained with and without robust optimization.
            The robust sequence was obtained by performing the optimization with a relative coupling fluctuation amplitude of $\sigma_{\text{train}} = 0.10$~($0.05$). 
            The three series of data are horizontally shifted for visualization purposes.
            Each point is estimated from $M = \num{2e4}$ independent coupling realizations; error bars denote the standard error.
            The dashed vertical lines indicates the crossover points below which the nominal solution achieves higher mean fidelity than robust optimizations for different noise parameters.%
        }
        \label{fig:crossover_mean_fidelity_4Toffoli}
    \end{figure*}

    For the \toffoli4 gate, \cref{fig:crossover_mean_fidelity_4Toffoli} shows the dependence of the mean fidelity on the relative coupling Gaussian noise~$\sigma$ for both the solution obtained with and without robust optimization.
    Crossovers are observed at $\sigma^* \approx 0.034$ and $\sigma^* \approx 0.055$ for the solution optimized under a relative Gaussian noise of $\qty{5}{\percent}$ and $\qty{10}{\percent}$, respectively.
    These crossovers indicate that considering only the nominal values for the couplings offers a solution that becomes suboptimal already for moderate levels of coupling uncertainty.
    Indeed, as $\sigma$~increases beyond the corresponding $\sigma^*$, the robustly optimized sequence achieves higher mean fidelity.
    This is confirmed by the analysis in \cref{fig:hist_sigma_transition_4Toffoli}, which provides further insight into this transition.
    For $\sigma = 0.07$ and $\sigma = 0.10$, the distribution for the non\hyp robust solution develops a pronounced left tail, reflecting increased sensitivity to coupling fluctuations.
    The robust sequences instead suppresses these low\hyp fidelity realizations, resulting in a clear rightward shift of the distribution.
     
    The results of the robust optimization for the \toffoli5 gate are shown in \cref{fig:crossover_mean_fidelity_5Toffoli}. As before, the crossover in mean fidelity indicates that the robustly optimized sequence consistently outperforms the nominal solution for values of the fluctuations above $\qty{5}{\percent}$.  

    \begin{figure*}[htbp]
        \centering
            \begin{tikzpicture}
        \begin{groupplot}[group style={
                              group size={3 by 1},
                              ylabels at=edge left,
                              horizontal sep=3pt
                          },
                          xlabel=Fidelity, enlarge x limits=false,
                          ylabel=Density, ytick=\empty, ymin=0,
                          legend pos=outer north east,
                          x tick label style={/pgf/number format/fixed zerofill},
                          ybar, /pgf/bar shift=0, area legend, every axis plot/.append style={draw=none}, tick align=inside,
                          every axis plot/.append style={fill opacity=.7},
                          width=5.5cm, height=5.2cm]

            \nextgroupplot[x tick label style={/pgf/number format/precision=3}, title={$\sigma = 0.03$}, xmin=0.983]
            \pgfplotstableread[col sep=comma]{\currentimportpath CCCX_hist_sigma_0p03_10perc.csv}\data
            \addplot+[mplblue]
                table[x=bin_center, y=nominal_density] {\data};
            \addplot+[mplorange]
                table[x=bin_center, y=robust_density] {\data};
            \draw[dashed, thick, mplblue] (.9937706476738051, 0) -- (.9937706476738051, 520);
            \draw[dashed, thick, mplorange] (.9932705598952146, 0) -- (.9932705598952146, 520);

            \nextgroupplot[title={$\sigma = 0.07$}, xmin=0.91]
            \pgfplotstableread[col sep=comma]{\currentimportpath CCCX_hist_sigma_0p07_10perc.csv}\data
            \addplot+[mplblue]
                table[x=bin_center, y=nominal_density] {\data};
            \addplot+[mplorange]
                table[x=bin_center, y=robust_density] {\data};
            \draw[dashed, thick, mplblue] (.966429357575341, 0) -- (.966429357575341, 140);
            \draw[dashed, thick, mplorange] (.9801481482679172, 0) -- (.9801481482679172, 140);

            \nextgroupplot[title={$\sigma = 0.10$}, xmin=0.81]
            \pgfplotstableread[col sep=comma]{\currentimportpath CCCX_hist_sigma_0p10_10perc.csv}\data
            \addplot+[mplblue]
                table[x=bin_center, y=nominal_density] {\data};
            \addplot+[mplorange]
                table[x=bin_center, y=robust_density] {\data};
            \draw[dashed, thick, mplblue] (.9325007703797447, 0) -- (.9325007703797447, 75);
            \addlegendimage{line legend, mplblue, thick, dashed}
            \draw[dashed, thick, mplorange] (.9638526929748515, 0) -- (.9638526929748515, 75);
            \addlegendimage{line legend, mplorange, thick, dashed}

            \legend{Nominal,Robust,Nominal $q_{\qty{5}{\percent}}$,Robust $q_{\qty{5}{\percent}}$}
        \end{groupplot}
    \end{tikzpicture}
        \caption{%
            Fidelity distributions of nominal and robust pulse sequences for the \toffoli4 gate under relative Gaussian noise at $\sigma=0.03$, $\sigma=0.07$, and $\sigma=0.10$ (left to right).
            The robust solution is obtained by considering a relative Gaussian noise of $\qty{10}{\percent}$.
            Each histogram is constructed from $M = \num{2e4}$ independent realizations.
            Dashed vertical lines indicate the fifth percentiles of each distribution.
            Below the crossover region~($\sigma=0.03$), the nominal solution exhibits slightly higher fidelities.
            Above the crossover~($\sigma \ge 0.07$), the robust distribution shifts to the right and significantly suppresses the low\hyp fidelity tail.%
        }
        \label{fig:hist_sigma_transition_4Toffoli}
    \end{figure*}
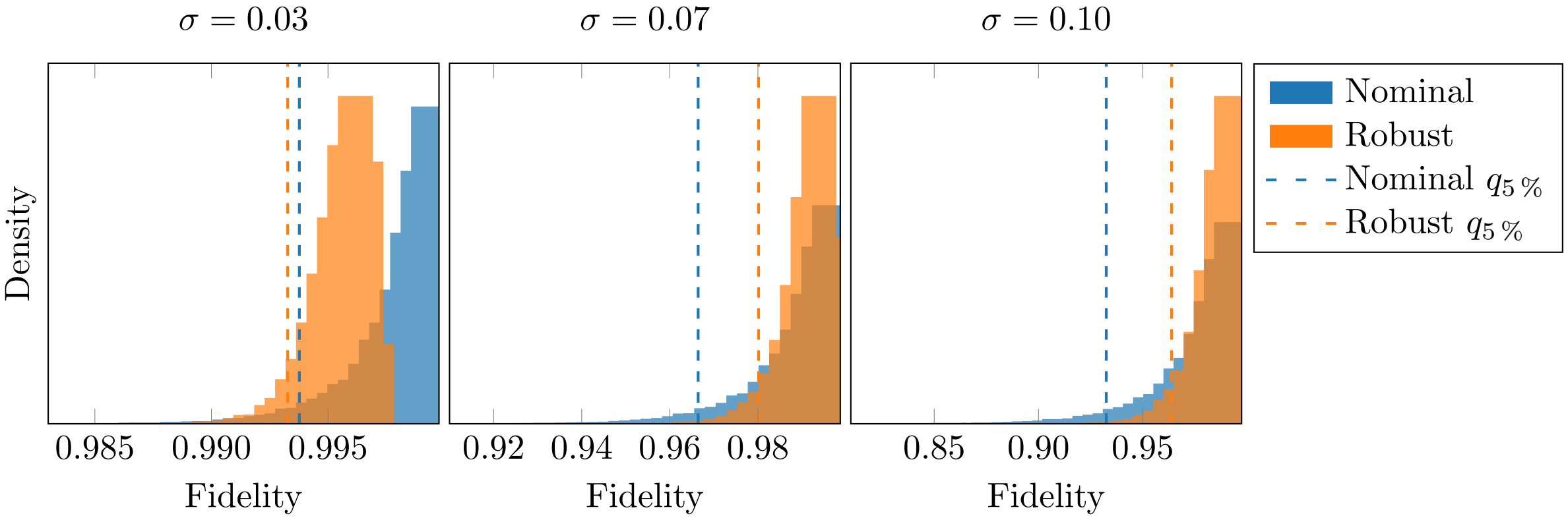
        
    \begin{figure*}[htbp]
        \centering
        \subfloat[{%
            Trace fidelity~$F_{\mathrm g}$ as a function of the relative coupling uncertainty~$\sigma$ for the solutions obtained with and without robust optimization.
            The robust sequence was obtained by performing the optimization with a relative coupling fluctuation amplitude of $\sigma_{\text{train}}=0.10$~($0.05$).
            The three series of data are horizontally shifted for visualization purposes.
            Each point is estimated from $M = \num{2e4}$ independent realizations of the coupling constants; error bars denote the standard error.
            The dashed vertical lines mark the crossover uncertainty at which the robust solution begins to outperform the nominal one in average fidelity.%
        }]{\label{fig:crossover_mean_fidelity_5ToffoliA}%
                \begin{tikzpicture}
        \pgfplotstableread[col sep=comma]{\currentimportpath CCCCX_fidelity_vs_sigma_comparison.csv}\data
        \begin{axis}[xlabel={$\sigma$ (relative coupling std)},
                     ylabel={Trace fidelity $F_{\mathrm g}$},
                     legend pos=south west,
                     xmin=-.005, xmax=.105,
                     error bars/y dir=both, error bars/y explicit,
                     width=14cm, height=7cm]
            \addplot[mark=*, mplblue,
                     xshift=-1mm, legend image post style={xshift=1mm},
                     x column filter=\data{solution}{nominal}]
                table[x=sigma, y=mean, y error=std] {\data};
            \addlegendentry{Nominal}

            \addplot[mark=triangle, mplgreen,
                      xshift=1mm, legend image post style={xshift=-1mm},
                     x column filter=\data{solution}{robust_5}]
                table[x=sigma, y=mean, y error=std] {\data};
            \addlegendentry{Robust ($\sigma_{\text{train}} = 0.05$)}

            \addplot[mark=square*, mplorange,
                     x column filter=\data{solution}{robust_10}]
                table[x=sigma, y=mean, y error=std] {\data};
            \addlegendentry{Robust ($\sigma_{\text{train}} = 0.10$)}

            \draw[mplgreen, thick, dashed] (.04896839042261776, .9) -- (.04896839042261776, 1.1);
            \addlegendimage{mplgreen, thick, dashed}
            \addlegendentry{Crossover $\sigma_{\qty{5}{\percent}}^* \approx 0.049$}
            \draw[mplorange, thick, dashed] (.07521754027842413, .9) -- (.07521754027842413, 1.1);
            \addlegendimage{mplorange, thick, dashed}
            \addlegendentry{Crossover $\sigma_{\qty{10}{\percent}}^* \approx 0.075$}
        \end{axis}
    \end{tikzpicture}%
        }\\%
        \subfloat[{%
            Fidelity distributions of nominal and robust pulse sequences for the \toffoli5 gate under relative Gaussian noise at $\sigma=0.03$, and $\sigma=0.15$ (left to right).
            The robust solution is obtained by considering a relative Gaussian noise of $\qty{10}{\percent}$.
            Each histogram is constructed from $M = \num{2e4}$ independent realizations.
            Dashed vertical lines indicate the fifth percentiles of each distribution.
            Below the crossover region~($\sigma=0.03$), the nominal solution exhibits slightly higher fidelities.
            Above the crossover~($\sigma \leq 0.05$), the robust distribution shifts to the right and significantly suppresses the low\hyp fidelity tail.
        }]{\label{fig:crossover_mean_fidelity_5ToffoliB}%
                \begin{tikzpicture}
        \begin{groupplot}[group style={
                              group size={2 by 1},
                              ylabels at=edge left,
                              horizontal sep=3pt
                          },
                          xlabel=Fidelity, enlarge x limits=false,
                          ylabel=Density, ytick=\empty, ymin=0,
                          legend pos=outer north east,
                          x tick label style={/pgf/number format/fixed zerofill},
                          ybar, /pgf/bar shift=0, area legend, every axis plot/.append style={draw=none}, tick align=inside,
                          every axis plot/.append style={fill opacity=.7},
                          width=5.5cm, height=5.2cm]

            \nextgroupplot[x tick label style={/pgf/number format/precision=3}, title={$\sigma = 0.03$}, xmin=0.983]
            \pgfplotstableread[col sep=comma]{\currentimportpath CCCCX_hist_sigma_0p03_10perc.csv}\data
            \addplot+[mplblue]
                table[x=bin_center, y=nominal_density] {\data};
            \addplot+[mplorange]
                table[x=bin_center, y=robust_density] {\data};
            \draw[dashed, thick, mplblue] (.9949829977688729, 0) -- (.9949829977688729, 550);
            \draw[dashed, thick, mplorange] (.9930015149528696, 0) -- (.9930015149528696, 550);

            \nextgroupplot[title={$\sigma = 0.15$}, xmin=0.75]
            \pgfplotstableread[col sep=comma]{\currentimportpath CCCCX_hist_sigma_0p15_10perc.csv}\data
            \addplot+[mplblue]
                table[x=bin_center, y=nominal_density] {\data};
            \addplot+[mplorange]
                table[x=bin_center, y=robust_density] {\data};
            \draw[dashed, thick, mplblue] (.8844900403149443, 0) -- (.8844900403149443, 30);
            \addlegendimage{line legend, mplblue, thick, dashed}
            \draw[dashed, thick, mplorange] (.8925031332984629, 0) -- (.8925031332984629, 30);
            \addlegendimage{line legend, mplorange, thick, dashed}

            \legend{Nominal,Robust,Nominal $q_{\qty{5}{\percent}}$,Robust $q_{\qty{5}{\percent}}$}
        \end{groupplot}
    \end{tikzpicture}%
        }%
        \caption{Robustness analysis for the Toffoli-5 gate.
            }
        \label{fig:crossover_mean_fidelity_5Toffoli}
    \end{figure*}

\section{Additional results}\label{app:details}
    In this appendix, we report additional details on the optimization of the \toffoli n gates with the coupling matrix $J_n$ defined in~\cref{sec:results}.
    In particular, we report the optimization hyperparameters used as well as the full list of parameters of the optimal solutions.
    
    \subsection{\toffoli3}
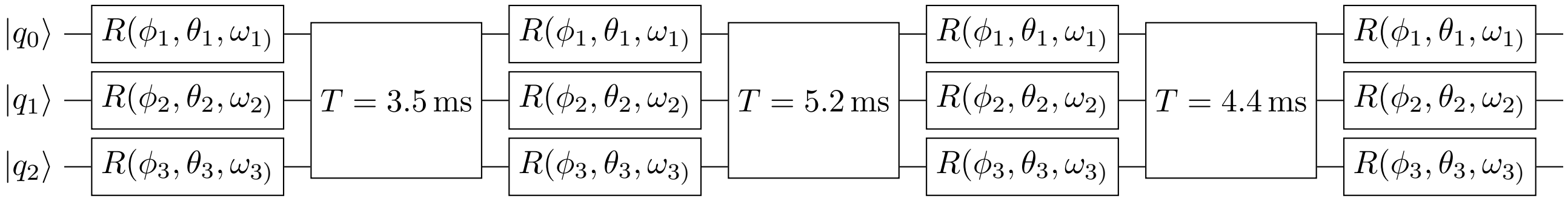
\begin{figure}[p]
            \begin{tikzpicture}
                \begin{yquant}[operator/separation=3mm]
                    qubit q[3];
                    box {$R(\phi_{\The\numexpr\idx+1\relax},
                            \theta_{\The\numexpr\idx+1\relax},
                            \omega_{\The\numexpr\idx+1\relax)}$} q;
                    box {$T = \qty{3.5}{\milli\second}$} (q);
                    
                    box {$R(\phi_{\The\numexpr\idx+1\relax},
                            \theta_{\The\numexpr\idx+1\relax},
                            \omega_{\The\numexpr\idx+1\relax)}$} q;
                    box {$T = \qty{5.2}{\milli\second}$} (q);
                    
                    box {$R(\phi_{\The\numexpr\idx+1\relax},
                            \theta_{\The\numexpr\idx+1\relax},
                            \omega_{\The\numexpr\idx+1\relax)}$} q;
                    box {$T = \qty{4.4}{\milli\second}$} (q);
                    
                    box {$R(\phi_{\The\numexpr\idx+1\relax},
                            \theta_{\The\numexpr\idx+1\relax},
                            \omega_{\The\numexpr\idx+1\relax)}$} q;
                \end{yquant}
            \end{tikzpicture}
            \caption{Optimized \toffoli3 quantum circuit, cf.~\cref{tab:CCX_parameters}.
                This circuit is composed of four layers.
                The free evolution operator associated to first layer is omitted since it has duration of $\qty{0}{\second}$ (i.e., it is an identity).
                The total duration of the circuit is $T = \qty{0.01328}{\second}$ and the infidelity of the circuit is $1 - F_{\mathrm g} \approx \num{1e-9}$.}
            \label{Toffoli 3 quantum circuit}
        \end{figure}

        \Cref{3Q_toffoli_hyperparameters} summarizes the hyperparameter values used for the optimization of the \toffoli3 gate.
        The parameters for the best solution found are reported in \cref{tab:CCX_parameters} and give rise to the circuit depicted in \cref{Toffoli 3 quantum circuit}.
        Finally, \cref{tab:CCX_parameters_robust} summarizes the parameters obtained from the robust optimization of the \toffoli3 gate with \qty{10}{\percent} relative fluctuations in the coupling constants.
        The robust solution was obtained using the optimized parameters in \cref{tab:CCX_parameters} as warm start and the number of layers was kept fixed to that of the nominal solution.
        After 1500 iterations, the optimization reached a best average trace fidelity of \qty{99.62}{\percent}.
        
        \begin{table}[p]
            \caption{Hyperparameters used for various Toffoli optimizations}
            \addtocounter{table}{-1}%
            \subfloat[\toffoli3]{\label{3Q_toffoli_hyperparameters}%
            \begin{tabular}{rl}
                \toprule
                Hyperparameter          & Value \\\midrule
                $N_L$                   & $[2, 25] \cap \mathbb N$ \\
                $N_{\text{steps}}$      & $5000$ \\
                $\epsilon_{\text{max}}$ & $\num{1e-10}$ \\
                $\Delta_{\text{cost}}$  & $\num{1e-20}$ \\
                $\Delta_{\text{grad}}$  & $\num{1e-20}$ \\
                $r$                     & $-0.01$ \\
                $b_1$                   & $0.97$ \\
                $N_{\text{loops}}$      & $100$ \\\bottomrule
            \end{tabular}}\hfill
            \subfloat[\toffoli4]{\label{4Q_toffoli_hyperparameters}%
            \begin{tabular}{rl}
                \toprule
                Hyperparameter          & Value \\\midrule
                $N_L$                   & $[11, 40] \cap \mathbb N$ \\
                $N_{\text{steps}}$      & $5000$ \\
                $\epsilon_{\text{max}}$ & $\num{1e-6}$ \\
                $\Delta_{\text{cost}}$  & $\num{1e-20}$ \\
                $\Delta_{\text{grad}}$  & $\num{1e-20}$ \\
                $r$                     & $-0.01$ \\
                $b_1$                   & $0.97$ \\
                $N_{\text{loops}}$      & $100$ \\\bottomrule
            \end{tabular}}\hfill
            \subfloat[\toffoli5]{\label{5Q_toffoli_hyperparameters}%
            \begin{tabular}{rl}
                \toprule
                Hyperparameter          & Value \\\midrule
                $N_L$                   & $[11, 80] \cap \mathbb N$ \\
                $N_{\text{steps}}$      & $5000$ \\
                $\epsilon_{\text{max}}$ & $\num{1e-6}$ \\
                $\Delta_{\text{cost}}$  & $\num{1e-20}$ \\
                $\Delta_{\text{grad}}$  & $\num{1e-20}$ \\
                $r$                     & $-0.0001$ \\
                $b_1$                   & $0.97$ \\
                $N_{\text{loops}}$      & $100$ \\\bottomrule
            \end{tabular}}%
            \stepcounter{table}%
        \end{table}
        
        \begin{table}[p]
            \centering
            \caption{%
                Optimized parameters of the CCX pulse sequence.
                Free evolution times are in seconds, rotation angles in radians.%
            }
            \label{tab:CCX_parameters}
        
            \renewcommand{\arraystretch}{1.15}
            \setlength{\tabcolsep}{9pt}
        
            \begin{tabular}{clcccc}
                \toprule
        
                \multicolumn{2}{l}{\textbf{Parameter}}
                & \textbf{Layer 1}
                & \textbf{Layer 2}
                & \textbf{Layer 3}
                & \textbf{Layer 4}
                \\
        
                \midrule
        
                \multicolumn{3}{l}{Free evolution}
                & & & \\
                
                & $t$ (\unit{\second})
                & \tableval{\CCXdata}{0}{1}
                & \tableval{\CCXdata}{0}{2}
                & \tableval{\CCXdata}{0}{3}
                & \tableval{\CCXdata}{0}{4}
                \\
        
                \midrule
        
                \multirow{3}{*}{$q_1$}
                & $\phi_1$
                & \tableval{\CCXdata}{1}{1}
                & \tableval{\CCXdata}{1}{2}
                & \tableval{\CCXdata}{1}{3}
                & \tableval{\CCXdata}{1}{4}
                \\
        
                &
                $\theta_1$
                & \tableval{\CCXdata}{2}{1}
                & \tableval{\CCXdata}{2}{2}
                & \tableval{\CCXdata}{2}{3}
                & \tableval{\CCXdata}{2}{4}
                \\
        
                &
                $\omega_1$
                & \tableval{\CCXdata}{3}{1}
                & \tableval{\CCXdata}{3}{2}
                & \tableval{\CCXdata}{3}{3}
                & \tableval{\CCXdata}{3}{4}
                \\
        
                \addlinespace[3pt]
        
                \multirow{3}{*}{$q_2$}
                & $\phi_2$
                & \tableval{\CCXdata}{4}{1}
                & \tableval{\CCXdata}{4}{2}
                & \tableval{\CCXdata}{4}{3}
                & \tableval{\CCXdata}{4}{4}
                \\
        
                &
                $\theta_2$
                & \tableval{\CCXdata}{5}{1}
                & \tableval{\CCXdata}{5}{2}
                & \tableval{\CCXdata}{5}{3}
                & \tableval{\CCXdata}{5}{4}
                \\
        
                &
                $\omega_2$
                & \tableval{\CCXdata}{6}{1}
                & \tableval{\CCXdata}{6}{2}
                & \tableval{\CCXdata}{6}{3}
                & \tableval{\CCXdata}{6}{4}
                \\
        
                \addlinespace[3pt]
        
                \multirow{3}{*}{$q_3$}
                & $\phi_3$
                & \tableval{\CCXdata}{7}{1}
                & \tableval{\CCXdata}{7}{2}
                & \tableval{\CCXdata}{7}{3}
                & \tableval{\CCXdata}{7}{4}
                \\
        
                &
                $\theta_3$
                & \tableval{\CCXdata}{8}{1}
                & \tableval{\CCXdata}{8}{2}
                & \tableval{\CCXdata}{8}{3}
                & \tableval{\CCXdata}{8}{4}
                \\
        
                &
                $\omega_3$
                & \tableval{\CCXdata}{9}{1}
                & \tableval{\CCXdata}{9}{2}
                & \tableval{\CCXdata}{9}{3}
                & \tableval{\CCXdata}{9}{4}
                \\
        
                \bottomrule
            \end{tabular}
        \end{table}       

        \begin{table}[p]
            \centering
            \caption{%
                Robustly optimized parameters of the CCX pulse sequence.
                Free evolution times are in seconds, rotation angles in radians.
            }
            \label{tab:CCX_parameters_robust}
        
            \renewcommand{\arraystretch}{1.15}
            \setlength{\tabcolsep}{9pt}
        
            \begin{tabular}{clcccc}
                \toprule
        
                \multicolumn{2}{l}{\textbf{Parameter}}
                & \textbf{Layer 1}
                & \textbf{Layer 2}
                & \textbf{Layer 3}
                & \textbf{Layer 4}
                \\
        
                \midrule
        
                \multicolumn{3}{l}{Free evolution}
                & & & \\
        
                & $t$ (\unit{\second})
                & \tableval{\CCXrobustdata}{0}{1}
                & \tableval{\CCXrobustdata}{0}{2}
                & \tableval{\CCXrobustdata}{0}{3}
                & \tableval{\CCXrobustdata}{0}{4}
                \\
        
                \midrule
        
                \multirow{3}{*}{$q_1$}
                & $\phi_1$
                & \tableval{\CCXrobustdata}{1}{1}
                & \tableval{\CCXrobustdata}{1}{2}
                & \tableval{\CCXrobustdata}{1}{3}
                & \tableval{\CCXrobustdata}{1}{4}
                \\
        
                &
                $\theta_1$
                & \tableval{\CCXrobustdata}{2}{1}
                & \tableval{\CCXrobustdata}{2}{2}
                & \tableval{\CCXrobustdata}{2}{3}
                & \tableval{\CCXrobustdata}{2}{4}
                \\
        
                &
                $\omega_1$
                & \tableval{\CCXrobustdata}{3}{1}
                & \tableval{\CCXrobustdata}{3}{2}
                & \tableval{\CCXrobustdata}{3}{3}
                & \tableval{\CCXrobustdata}{3}{4}
                \\
        
                \addlinespace[3pt]
        
                \multirow{3}{*}{$q_2$}
                & $\phi_2$
                & \tableval{\CCXrobustdata}{4}{1}
                & \tableval{\CCXrobustdata}{4}{2}
                & \tableval{\CCXrobustdata}{4}{3}
                & \tableval{\CCXrobustdata}{4}{4}
                \\
        
                &
                $\theta_2$
                & \tableval{\CCXrobustdata}{5}{1}
                & \tableval{\CCXrobustdata}{5}{2}
                & \tableval{\CCXrobustdata}{5}{3}
                & \tableval{\CCXrobustdata}{5}{4}
                \\
        
                &
                $\omega_2$
                & \tableval{\CCXrobustdata}{6}{1}
                & \tableval{\CCXrobustdata}{6}{2}
                & \tableval{\CCXrobustdata}{6}{3}
                & \tableval{\CCXrobustdata}{6}{4}
                \\
        
                \addlinespace[3pt]
        
                \multirow{3}{*}{$q_3$}
                & $\phi_3$
                & \tableval{\CCXrobustdata}{7}{1}
                & \tableval{\CCXrobustdata}{7}{2}
                & \tableval{\CCXrobustdata}{7}{3}
                & \tableval{\CCXrobustdata}{7}{4}
                \\
        
                &
                $\theta_3$
                & \tableval{\CCXrobustdata}{8}{1}
                & \tableval{\CCXrobustdata}{8}{2}
                & \tableval{\CCXrobustdata}{8}{3}
                & \tableval{\CCXrobustdata}{8}{4}
                \\
        
                &
                $\omega_3$
                & \tableval{\CCXrobustdata}{9}{1}
                & \tableval{\CCXrobustdata}{9}{2}
                & \tableval{\CCXrobustdata}{9}{3}
                & \tableval{\CCXrobustdata}{9}{4}
                \\
        
                \bottomrule
            \end{tabular}
        \end{table}        
    
    \subsection{\toffoli4}
        \Cref{4Q_toffoli_hyperparameters} summarizes the hyperparameters values used for the optimization of the \toffoli4 gate.
        The parameters for the best solution found are reported in \cref{tab:CCCX_parameters}. 
        Finally, \cref{tab:CCCX_parameters_robust} summarizes the parameters obtained from the robust optimization of the \toffoli4 gate with \qty{10}{\percent} relative fluctuations in the coupling constants.
        The robust solution was obtained using the optimized parameters in \cref{tab:CCCX_parameters} as warm start, and the number of layers was kept fixed to that of the nominal solution.
        After $1500$ iterations, the optimization reached a best average trace fidelity of \qty{99.23}{\percent}.
        
        \begin{table}[htbp]
            \centering
            \caption{
                Optimized parameters of the CCCX pulse sequence.
                The free-evolution times are given in seconds and the
                rotation angles in radians.
            }
            \label{tab:CCCX_parameters}
        
            \renewcommand{\arraystretch}{1.15}
            \setlength{\tabcolsep}{4pt}
        
            \resizebox{\textwidth}{!}{%
            \begin{tabular}{cl*{14}{c}}
                \toprule
        
                \multicolumn{2}{l}{\textbf{Parameter}}
                & \textbf{L1}
                & \textbf{L2}
                & \textbf{L3}
                & \textbf{L4}
                & \textbf{L5}
                & \textbf{L6}
                & \textbf{L7}
                & \textbf{L8}
                & \textbf{L9}
                & \textbf{L10}
                & \textbf{L11}
                & \textbf{L12}
                & \textbf{L13}
                & \textbf{L14}
                \\
        
                \midrule
        
                \multicolumn{4}{l}{Free evolution}
                & & & & & & & & & & & \\
                
                & $t$ (\unit{\second})
                & \tableval{\CCCXdata}{0}{1}
                & \tableval{\CCCXdata}{0}{2}
                & \tableval{\CCCXdata}{0}{3}
                & \tableval{\CCCXdata}{0}{4}
                & \tableval{\CCCXdata}{0}{5}
                & \tableval{\CCCXdata}{0}{6}
                & \tableval{\CCCXdata}{0}{7}
                & \tableval{\CCCXdata}{0}{8}
                & \tableval{\CCCXdata}{0}{9}
                & \tableval{\CCCXdata}{0}{10}
                & \tableval{\CCCXdata}{0}{11}
                & \tableval{\CCCXdata}{0}{12}
                & \tableval{\CCCXdata}{0}{13}
                & \tableval{\CCCXdata}{0}{14}
                \\
        
                \midrule
        
                \multirow{3}{*}{$q_1$}
                & $\phi_1$
                & \tableval{\CCCXdata}{1}{1}
                & \tableval{\CCCXdata}{1}{2}
                & \tableval{\CCCXdata}{1}{3}
                & \tableval{\CCCXdata}{1}{4}
                & \tableval{\CCCXdata}{1}{5}
                & \tableval{\CCCXdata}{1}{6}
                & \tableval{\CCCXdata}{1}{7}
                & \tableval{\CCCXdata}{1}{8}
                & \tableval{\CCCXdata}{1}{9}
                & \tableval{\CCCXdata}{1}{10}
                & \tableval{\CCCXdata}{1}{11}
                & \tableval{\CCCXdata}{1}{12}
                & \tableval{\CCCXdata}{1}{13}
                & \tableval{\CCCXdata}{1}{14}
                \\
        
                &
                $\theta_1$
                & \tableval{\CCCXdata}{2}{1}
                & \tableval{\CCCXdata}{2}{2}
                & \tableval{\CCCXdata}{2}{3}
                & \tableval{\CCCXdata}{2}{4}
                & \tableval{\CCCXdata}{2}{5}
                & \tableval{\CCCXdata}{2}{6}
                & \tableval{\CCCXdata}{2}{7}
                & \tableval{\CCCXdata}{2}{8}
                & \tableval{\CCCXdata}{2}{9}
                & \tableval{\CCCXdata}{2}{10}
                & \tableval{\CCCXdata}{2}{11}
                & \tableval{\CCCXdata}{2}{12}
                & \tableval{\CCCXdata}{2}{13}
                & \tableval{\CCCXdata}{2}{14}
                \\
        
                &
                $\omega_1$
                & \tableval{\CCCXdata}{3}{1}
                & \tableval{\CCCXdata}{3}{2}
                & \tableval{\CCCXdata}{3}{3}
                & \tableval{\CCCXdata}{3}{4}
                & \tableval{\CCCXdata}{3}{5}
                & \tableval{\CCCXdata}{3}{6}
                & \tableval{\CCCXdata}{3}{7}
                & \tableval{\CCCXdata}{3}{8}
                & \tableval{\CCCXdata}{3}{9}
                & \tableval{\CCCXdata}{3}{10}
                & \tableval{\CCCXdata}{3}{11}
                & \tableval{\CCCXdata}{3}{12}
                & \tableval{\CCCXdata}{3}{13}
                & \tableval{\CCCXdata}{3}{14}
                \\
        
                \addlinespace[3pt]
        
                \multirow{3}{*}{$q_2$}
                & $\phi_2$
                & \tableval{\CCCXdata}{4}{1}
                & \tableval{\CCCXdata}{4}{2}
                & \tableval{\CCCXdata}{4}{3}
                & \tableval{\CCCXdata}{4}{4}
                & \tableval{\CCCXdata}{4}{5}
                & \tableval{\CCCXdata}{4}{6}
                & \tableval{\CCCXdata}{4}{7}
                & \tableval{\CCCXdata}{4}{8}
                & \tableval{\CCCXdata}{4}{9}
                & \tableval{\CCCXdata}{4}{10}
                & \tableval{\CCCXdata}{4}{11}
                & \tableval{\CCCXdata}{4}{12}
                & \tableval{\CCCXdata}{4}{13}
                & \tableval{\CCCXdata}{4}{14}
                \\
        
                &
                $\theta_2$
                & \tableval{\CCCXdata}{5}{1}
                & \tableval{\CCCXdata}{5}{2}
                & \tableval{\CCCXdata}{5}{3}
                & \tableval{\CCCXdata}{5}{4}
                & \tableval{\CCCXdata}{5}{5}
                & \tableval{\CCCXdata}{5}{6}
                & \tableval{\CCCXdata}{5}{7}
                & \tableval{\CCCXdata}{5}{8}
                & \tableval{\CCCXdata}{5}{9}
                & \tableval{\CCCXdata}{5}{10}
                & \tableval{\CCCXdata}{5}{11}
                & \tableval{\CCCXdata}{5}{12}
                & \tableval{\CCCXdata}{5}{13}
                & \tableval{\CCCXdata}{5}{14}
                \\
        
                &
                $\omega_2$
                & \tableval{\CCCXdata}{6}{1}
                & \tableval{\CCCXdata}{6}{2}
                & \tableval{\CCCXdata}{6}{3}
                & \tableval{\CCCXdata}{6}{4}
                & \tableval{\CCCXdata}{6}{5}
                & \tableval{\CCCXdata}{6}{6}
                & \tableval{\CCCXdata}{6}{7}
                & \tableval{\CCCXdata}{6}{8}
                & \tableval{\CCCXdata}{6}{9}
                & \tableval{\CCCXdata}{6}{10}
                & \tableval{\CCCXdata}{6}{11}
                & \tableval{\CCCXdata}{6}{12}
                & \tableval{\CCCXdata}{6}{13}
                & \tableval{\CCCXdata}{6}{14}
                \\
        
                \addlinespace[3pt]
        
                \multirow{3}{*}{$q_3$}
                & $\phi_3$
                & \tableval{\CCCXdata}{7}{1}
                & \tableval{\CCCXdata}{7}{2}
                & \tableval{\CCCXdata}{7}{3}
                & \tableval{\CCCXdata}{7}{4}
                & \tableval{\CCCXdata}{7}{5}
                & \tableval{\CCCXdata}{7}{6}
                & \tableval{\CCCXdata}{7}{7}
                & \tableval{\CCCXdata}{7}{8}
                & \tableval{\CCCXdata}{7}{9}
                & \tableval{\CCCXdata}{7}{10}
                & \tableval{\CCCXdata}{7}{11}
                & \tableval{\CCCXdata}{7}{12}
                & \tableval{\CCCXdata}{7}{13}
                & \tableval{\CCCXdata}{7}{14}
                \\
        
                &
                $\theta_3$
                & \tableval{\CCCXdata}{8}{1}
                & \tableval{\CCCXdata}{8}{2}
                & \tableval{\CCCXdata}{8}{3}
                & \tableval{\CCCXdata}{8}{4}
                & \tableval{\CCCXdata}{8}{5}
                & \tableval{\CCCXdata}{8}{6}
                & \tableval{\CCCXdata}{8}{7}
                & \tableval{\CCCXdata}{8}{8}
                & \tableval{\CCCXdata}{8}{9}
                & \tableval{\CCCXdata}{8}{10}
                & \tableval{\CCCXdata}{8}{11}
                & \tableval{\CCCXdata}{8}{12}
                & \tableval{\CCCXdata}{8}{13}
                & \tableval{\CCCXdata}{8}{14}
                \\
        
                &
                $\omega_3$
                & \tableval{\CCCXdata}{9}{1}
                & \tableval{\CCCXdata}{9}{2}
                & \tableval{\CCCXdata}{9}{3}
                & \tableval{\CCCXdata}{9}{4}
                & \tableval{\CCCXdata}{9}{5}
                & \tableval{\CCCXdata}{9}{6}
                & \tableval{\CCCXdata}{9}{7}
                & \tableval{\CCCXdata}{9}{8}
                & \tableval{\CCCXdata}{9}{9}
                & \tableval{\CCCXdata}{9}{10}
                & \tableval{\CCCXdata}{9}{11}
                & \tableval{\CCCXdata}{9}{12}
                & \tableval{\CCCXdata}{9}{13}
                & \tableval{\CCCXdata}{9}{14}
                \\
        
                \addlinespace[3pt]
        
                \multirow{3}{*}{$q_4$}
                & $\phi_4$
                & \tableval{\CCCXdata}{10}{1}
                & \tableval{\CCCXdata}{10}{2}
                & \tableval{\CCCXdata}{10}{3}
                & \tableval{\CCCXdata}{10}{4}
                & \tableval{\CCCXdata}{10}{5}
                & \tableval{\CCCXdata}{10}{6}
                & \tableval{\CCCXdata}{10}{7}
                & \tableval{\CCCXdata}{10}{8}
                & \tableval{\CCCXdata}{10}{9}
                & \tableval{\CCCXdata}{10}{10}
                & \tableval{\CCCXdata}{10}{11}
                & \tableval{\CCCXdata}{10}{12}
                & \tableval{\CCCXdata}{10}{13}
                & \tableval{\CCCXdata}{10}{14}
                \\
        
                &
                $\theta_4$
                & \tableval{\CCCXdata}{11}{1}
                & \tableval{\CCCXdata}{11}{2}
                & \tableval{\CCCXdata}{11}{3}
                & \tableval{\CCCXdata}{11}{4}
                & \tableval{\CCCXdata}{11}{5}
                & \tableval{\CCCXdata}{11}{6}
                & \tableval{\CCCXdata}{11}{7}
                & \tableval{\CCCXdata}{11}{8}
                & \tableval{\CCCXdata}{11}{9}
                & \tableval{\CCCXdata}{11}{10}
                & \tableval{\CCCXdata}{11}{11}
                & \tableval{\CCCXdata}{11}{12}
                & \tableval{\CCCXdata}{11}{13}
                & \tableval{\CCCXdata}{11}{14}
                \\
        
                &
                $\omega_4$
                & \tableval{\CCCXdata}{12}{1}
                & \tableval{\CCCXdata}{12}{2}
                & \tableval{\CCCXdata}{12}{3}
                & \tableval{\CCCXdata}{12}{4}
                & \tableval{\CCCXdata}{12}{5}
                & \tableval{\CCCXdata}{12}{6}
                & \tableval{\CCCXdata}{12}{7}
                & \tableval{\CCCXdata}{12}{8}
                & \tableval{\CCCXdata}{12}{9}
                & \tableval{\CCCXdata}{12}{10}
                & \tableval{\CCCXdata}{12}{11}
                & \tableval{\CCCXdata}{12}{12}
                & \tableval{\CCCXdata}{12}{13}
                & \tableval{\CCCXdata}{12}{14}
                \\
        
                \bottomrule
            \end{tabular}
            }
        \end{table}        
        
        \begin{table}[htbp]
            \centering
            \caption{
                Robustly optimized parameters of the CCCX pulse sequence.
                The free-evolution times are given in seconds and the
                rotation angles in radians.
            }
            \label{tab:CCCX_parameters_robust}
        
            \renewcommand{\arraystretch}{1.15}
            \setlength{\tabcolsep}{4pt}
        
            \resizebox{\textwidth}{!}{%
            \begin{tabular}{cl*{14}{c}}
                \toprule
        
                \multicolumn{2}{l}{\textbf{Parameter}}
                & \textbf{L1}
                & \textbf{L2}
                & \textbf{L3}
                & \textbf{L4}
                & \textbf{L5}
                & \textbf{L6}
                & \textbf{L7}
                & \textbf{L8}
                & \textbf{L9}
                & \textbf{L10}
                & \textbf{L11}
                & \textbf{L12}
                & \textbf{L13}
                & \textbf{L14}
                \\
        
                \midrule
        
                \multicolumn{4}{l}{Free evolution}
                & & & & & & & & & & & \\
        
                & $t$ (\unit{\second})
                & \tableval{\CCCXrobustdata}{0}{1}
                & \tableval{\CCCXrobustdata}{0}{2}
                & \tableval{\CCCXrobustdata}{0}{3}
                & \tableval{\CCCXrobustdata}{0}{4}
                & \tableval{\CCCXrobustdata}{0}{5}
                & \tableval{\CCCXrobustdata}{0}{6}
                & \tableval{\CCCXrobustdata}{0}{7}
                & \tableval{\CCCXrobustdata}{0}{8}
                & \tableval{\CCCXrobustdata}{0}{9}
                & \tableval{\CCCXrobustdata}{0}{10}
                & \tableval{\CCCXrobustdata}{0}{11}
                & \tableval{\CCCXrobustdata}{0}{12}
                & \tableval{\CCCXrobustdata}{0}{13}
                & \tableval{\CCCXrobustdata}{0}{14}
                \\
        
                \midrule
        
                \multirow{3}{*}{$q_1$}
                & $\phi_1$
                & \tableval{\CCCXrobustdata}{1}{1}
                & \tableval{\CCCXrobustdata}{1}{2}
                & \tableval{\CCCXrobustdata}{1}{3}
                & \tableval{\CCCXrobustdata}{1}{4}
                & \tableval{\CCCXrobustdata}{1}{5}
                & \tableval{\CCCXrobustdata}{1}{6}
                & \tableval{\CCCXrobustdata}{1}{7}
                & \tableval{\CCCXrobustdata}{1}{8}
                & \tableval{\CCCXrobustdata}{1}{9}
                & \tableval{\CCCXrobustdata}{1}{10}
                & \tableval{\CCCXrobustdata}{1}{11}
                & \tableval{\CCCXrobustdata}{1}{12}
                & \tableval{\CCCXrobustdata}{1}{13}
                & \tableval{\CCCXrobustdata}{1}{14}
                \\
        
                &
                $\theta_1$
                & \tableval{\CCCXrobustdata}{2}{1}
                & \tableval{\CCCXrobustdata}{2}{2}
                & \tableval{\CCCXrobustdata}{2}{3}
                & \tableval{\CCCXrobustdata}{2}{4}
                & \tableval{\CCCXrobustdata}{2}{5}
                & \tableval{\CCCXrobustdata}{2}{6}
                & \tableval{\CCCXrobustdata}{2}{7}
                & \tableval{\CCCXrobustdata}{2}{8}
                & \tableval{\CCCXrobustdata}{2}{9}
                & \tableval{\CCCXrobustdata}{2}{10}
                & \tableval{\CCCXrobustdata}{2}{11}
                & \tableval{\CCCXrobustdata}{2}{12}
                & \tableval{\CCCXrobustdata}{2}{13}
                & \tableval{\CCCXrobustdata}{2}{14}
                \\
        
                &
                $\omega_1$
                & \tableval{\CCCXrobustdata}{3}{1}
                & \tableval{\CCCXrobustdata}{3}{2}
                & \tableval{\CCCXrobustdata}{3}{3}
                & \tableval{\CCCXrobustdata}{3}{4}
                & \tableval{\CCCXrobustdata}{3}{5}
                & \tableval{\CCCXrobustdata}{3}{6}
                & \tableval{\CCCXrobustdata}{3}{7}
                & \tableval{\CCCXrobustdata}{3}{8}
                & \tableval{\CCCXrobustdata}{3}{9}
                & \tableval{\CCCXrobustdata}{3}{10}
                & \tableval{\CCCXrobustdata}{3}{11}
                & \tableval{\CCCXrobustdata}{3}{12}
                & \tableval{\CCCXrobustdata}{3}{13}
                & \tableval{\CCCXrobustdata}{3}{14}
                \\
        
                \addlinespace[3pt]
        
                \multirow{3}{*}{$q_2$}
                & $\phi_2$
                & \tableval{\CCCXrobustdata}{4}{1}
                & \tableval{\CCCXrobustdata}{4}{2}
                & \tableval{\CCCXrobustdata}{4}{3}
                & \tableval{\CCCXrobustdata}{4}{4}
                & \tableval{\CCCXrobustdata}{4}{5}
                & \tableval{\CCCXrobustdata}{4}{6}
                & \tableval{\CCCXrobustdata}{4}{7}
                & \tableval{\CCCXrobustdata}{4}{8}
                & \tableval{\CCCXrobustdata}{4}{9}
                & \tableval{\CCCXrobustdata}{4}{10}
                & \tableval{\CCCXrobustdata}{4}{11}
                & \tableval{\CCCXrobustdata}{4}{12}
                & \tableval{\CCCXrobustdata}{4}{13}
                & \tableval{\CCCXrobustdata}{4}{14}
                \\
        
                &
                $\theta_2$
                & \tableval{\CCCXrobustdata}{5}{1}
                & \tableval{\CCCXrobustdata}{5}{2}
                & \tableval{\CCCXrobustdata}{5}{3}
                & \tableval{\CCCXrobustdata}{5}{4}
                & \tableval{\CCCXrobustdata}{5}{5}
                & \tableval{\CCCXrobustdata}{5}{6}
                & \tableval{\CCCXrobustdata}{5}{7}
                & \tableval{\CCCXrobustdata}{5}{8}
                & \tableval{\CCCXrobustdata}{5}{9}
                & \tableval{\CCCXrobustdata}{5}{10}
                & \tableval{\CCCXrobustdata}{5}{11}
                & \tableval{\CCCXrobustdata}{5}{12}
                & \tableval{\CCCXrobustdata}{5}{13}
                & \tableval{\CCCXrobustdata}{5}{14}
                \\
        
                &
                $\omega_2$
                & \tableval{\CCCXrobustdata}{6}{1}
                & \tableval{\CCCXrobustdata}{6}{2}
                & \tableval{\CCCXrobustdata}{6}{3}
                & \tableval{\CCCXrobustdata}{6}{4}
                & \tableval{\CCCXrobustdata}{6}{5}
                & \tableval{\CCCXrobustdata}{6}{6}
                & \tableval{\CCCXrobustdata}{6}{7}
                & \tableval{\CCCXrobustdata}{6}{8}
                & \tableval{\CCCXrobustdata}{6}{9}
                & \tableval{\CCCXrobustdata}{6}{10}
                & \tableval{\CCCXrobustdata}{6}{11}
                & \tableval{\CCCXrobustdata}{6}{12}
                & \tableval{\CCCXrobustdata}{6}{13}
                & \tableval{\CCCXrobustdata}{6}{14}
                \\
        
                \addlinespace[3pt]
        
                \multirow{3}{*}{$q_3$}
                & $\phi_3$
                & \tableval{\CCCXrobustdata}{7}{1}
                & \tableval{\CCCXrobustdata}{7}{2}
                & \tableval{\CCCXrobustdata}{7}{3}
                & \tableval{\CCCXrobustdata}{7}{4}
                & \tableval{\CCCXrobustdata}{7}{5}
                & \tableval{\CCCXrobustdata}{7}{6}
                & \tableval{\CCCXrobustdata}{7}{7}
                & \tableval{\CCCXrobustdata}{7}{8}
                & \tableval{\CCCXrobustdata}{7}{9}
                & \tableval{\CCCXrobustdata}{7}{10}
                & \tableval{\CCCXrobustdata}{7}{11}
                & \tableval{\CCCXrobustdata}{7}{12}
                & \tableval{\CCCXrobustdata}{7}{13}
                & \tableval{\CCCXrobustdata}{7}{14}
                \\
        
                &
                $\theta_3$
                & \tableval{\CCCXrobustdata}{8}{1}
                & \tableval{\CCCXrobustdata}{8}{2}
                & \tableval{\CCCXrobustdata}{8}{3}
                & \tableval{\CCCXrobustdata}{8}{4}
                & \tableval{\CCCXrobustdata}{8}{5}
                & \tableval{\CCCXrobustdata}{8}{6}
                & \tableval{\CCCXrobustdata}{8}{7}
                & \tableval{\CCCXrobustdata}{8}{8}
                & \tableval{\CCCXrobustdata}{8}{9}
                & \tableval{\CCCXrobustdata}{8}{10}
                & \tableval{\CCCXrobustdata}{8}{11}
                & \tableval{\CCCXrobustdata}{8}{12}
                & \tableval{\CCCXrobustdata}{8}{13}
                & \tableval{\CCCXrobustdata}{8}{14}
                \\
        
                &
                $\omega_3$
                & \tableval{\CCCXrobustdata}{9}{1}
                & \tableval{\CCCXrobustdata}{9}{2}
                & \tableval{\CCCXrobustdata}{9}{3}
                & \tableval{\CCCXrobustdata}{9}{4}
                & \tableval{\CCCXrobustdata}{9}{5}
                & \tableval{\CCCXrobustdata}{9}{6}
                & \tableval{\CCCXrobustdata}{9}{7}
                & \tableval{\CCCXrobustdata}{9}{8}
                & \tableval{\CCCXrobustdata}{9}{9}
                & \tableval{\CCCXrobustdata}{9}{10}
                & \tableval{\CCCXrobustdata}{9}{11}
                & \tableval{\CCCXrobustdata}{9}{12}
                & \tableval{\CCCXrobustdata}{9}{13}
                & \tableval{\CCCXrobustdata}{9}{14}
                \\
        
                \addlinespace[3pt]
        
                \multirow{3}{*}{$q_4$}
                & $\phi_4$
                & \tableval{\CCCXrobustdata}{10}{1}
                & \tableval{\CCCXrobustdata}{10}{2}
                & \tableval{\CCCXrobustdata}{10}{3}
                & \tableval{\CCCXrobustdata}{10}{4}
                & \tableval{\CCCXrobustdata}{10}{5}
                & \tableval{\CCCXrobustdata}{10}{6}
                & \tableval{\CCCXrobustdata}{10}{7}
                & \tableval{\CCCXrobustdata}{10}{8}
                & \tableval{\CCCXrobustdata}{10}{9}
                & \tableval{\CCCXrobustdata}{10}{10}
                & \tableval{\CCCXrobustdata}{10}{11}
                & \tableval{\CCCXrobustdata}{10}{12}
                & \tableval{\CCCXrobustdata}{10}{13}
                & \tableval{\CCCXrobustdata}{10}{14}
                \\
        
                &
                $\theta_4$
                & \tableval{\CCCXrobustdata}{11}{1}
                & \tableval{\CCCXrobustdata}{11}{2}
                & \tableval{\CCCXrobustdata}{11}{3}
                & \tableval{\CCCXrobustdata}{11}{4}
                & \tableval{\CCCXrobustdata}{11}{5}
                & \tableval{\CCCXrobustdata}{11}{6}
                & \tableval{\CCCXrobustdata}{11}{7}
                & \tableval{\CCCXrobustdata}{11}{8}
                & \tableval{\CCCXrobustdata}{11}{9}
                & \tableval{\CCCXrobustdata}{11}{10}
                & \tableval{\CCCXrobustdata}{11}{11}
                & \tableval{\CCCXrobustdata}{11}{12}
                & \tableval{\CCCXrobustdata}{11}{13}
                & \tableval{\CCCXrobustdata}{11}{14}
                \\
        
                &
                $\omega_4$
                & \tableval{\CCCXrobustdata}{12}{1}
                & \tableval{\CCCXrobustdata}{12}{2}
                & \tableval{\CCCXrobustdata}{12}{3}
                & \tableval{\CCCXrobustdata}{12}{4}
                & \tableval{\CCCXrobustdata}{12}{5}
                & \tableval{\CCCXrobustdata}{12}{6}
                & \tableval{\CCCXrobustdata}{12}{7}
                & \tableval{\CCCXrobustdata}{12}{8}
                & \tableval{\CCCXrobustdata}{12}{9}
                & \tableval{\CCCXrobustdata}{12}{10}
                & \tableval{\CCCXrobustdata}{12}{11}
                & \tableval{\CCCXrobustdata}{12}{12}
                & \tableval{\CCCXrobustdata}{12}{13}
                & \tableval{\CCCXrobustdata}{12}{14}
                \\
        
                \bottomrule
            \end{tabular}
            }
        \end{table}

    \subsection{\toffoli5}
        \Cref{5Q_toffoli_hyperparameters} summarizes the hyperparameters values used for the optimization of the \toffoli5 gate.
        The parameters for the best solution found are reported in \cref{tab:CCCCX_parameters}. 
        Finally, \cref{tab:CCCCX_parameters_robust} summarizes the parameters obtained from the robust optimization of the \toffoli5 gate with \qty{10}{\percent} relative fluctuations in the coupling constants. The robust solution was obtained using the optimized parameters in \cref{tab:CCCCX_parameters} as warm start, and the number of layers was kept fixed to that of the nominal solution.
        After $1500$ iterations, the optimization reached a best average trace fidelity of \qty{99.16}{\percent}.

        \begin{sidewaystable}[p]
            \centering
        
            \caption{
                Optimized parameters of the CCCCX pulse sequence.
                The free-evolution times are given in seconds and
                the rotation angles in radians.
            }
            \label{tab:CCCCX_parameters}
        
            \scriptsize
            \renewcommand{\arraystretch}{1.05}
            \setlength{\tabcolsep}{2.5pt}
        
            \begin{tabular}{@{}cc*{15}{c}@{}}
                \toprule
        
                \textbf{Layer}
                & $t$ (\unit{\second})
                & $\phi_1$ & $\theta_1$ & $\omega_1$
                & $\phi_2$ & $\theta_2$ & $\omega_2$
                & $\phi_3$ & $\theta_3$ & $\omega_3$
                & $\phi_4$ & $\theta_4$ & $\omega_4$
                & $\phi_5$ & $\theta_5$ & $\omega_5$
                \\
        
                \midrule
        
                \begin{filecontents*}{data_parameters/CCCCX_parameters_transposed.csv}
Layer,t,phi1,theta1,omega1,phi2,theta2,omega2,phi3,theta3,omega3,phi4,theta4,omega4,phi5,theta5,omega5
1,0.000000,0.216255,2.983690,2.106048,3.411550,0.567867,4.003906,2.336140,3.140486,4.625477,2.894739,3.137737,5.140305,1.030116,1.770315,1.960365
2,0.002614,5.543111,1.845614,1.577001,1.445376,0.647441,3.070356,4.947271,0.004617,4.091810,2.375305,6.273043,4.920011,3.710186,1.445108,1.265460
3,0.000389,1.681420,1.665181,2.286447,5.753926,1.833774,2.607436,2.360808,3.134808,5.672424,1.061024,0.010540,5.712382,4.854540,1.982517,4.051629
4,0.003305,5.731855,2.555081,2.646543,0.427253,2.172897,2.836472,4.915243,0.000000,1.465248,5.729912,0.004748,0.181619,4.282615,2.393187,0.582227
5,0.001157,1.223969,1.629963,5.082272,3.343442,3.888666,0.413720,4.690338,3.138906,4.250678,4.273773,3.167554,0.620096,2.588292,1.679005,5.159855
6,0.000766,6.230164,1.465720,3.312280,1.619725,0.658127,3.072484,2.500211,0.004521,4.372579,5.618759,3.117627,2.579048,3.189230,0.928485,1.386748
7,0.001446,3.253205,4.645470,5.513692,3.053520,0.920788,2.469741,2.206522,3.151466,4.798765,0.369466,3.175642,4.290556,1.839340,4.653274,5.971194
8,0.000395,2.596013,1.976704,2.537558,2.885804,1.703689,3.764260,1.129880,3.126281,3.786284,5.563018,0.029409,0.032349,0.293912,1.319157,3.146372
9,0.000915,5.578206,1.098309,0.211427,0.413859,1.476702,1.725447,0.175987,3.133526,5.856366,1.016761,3.119755,5.201252,0.524934,1.812752,2.406073
10,0.000922,2.183601,2.737069,4.535091,4.995695,4.661172,4.240636,5.758057,0.001882,3.554478,1.489999,3.157879,4.683110,5.679061,5.830953,1.095786
11,0.002620,1.543480,5.055218,2.639124,2.290091,6.106990,5.941890,5.789453,3.142247,3.864734,4.772859,3.146806,6.172726,4.418240,2.460543,4.959923
12,0.002247,2.000408,0.194292,2.229344,4.400834,0.688098,4.636461,0.185847,3.135200,5.983735,5.860857,0.001828,4.118509,1.454119,2.753102,5.382805
13,0.001571,2.459199,2.793002,3.505592,1.694586,1.977991,2.888461,5.882790,0.002182,5.144961,2.336222,3.131420,5.536979,1.920215,1.227180,5.394772
14,0.001231,2.001462,3.834057,5.250777,0.786959,5.012937,0.063478,1.452502,0.030344,2.403842,5.117390,0.214850,5.362369,0.724323,3.029436,3.362465
15,0.000104,1.377890,2.321157,5.880519,3.624846,2.535343,3.100195,3.635995,3.114962,6.033708,0.906800,2.924074,1.457652,5.965635,0.524966,4.205419
16,0.003439,3.597412,1.545191,0.763278,0.197269,1.310609,0.484962,0.684021,0.003742,5.133355,5.222367,3.130383,3.883486,0.068339,2.390821,0.330496
17,0.000882,2.839207,2.849131,4.888130,1.643772,1.459335,5.094002,3.036898,3.133516,3.570693,4.460160,0.000000,1.926007,2.911140,1.612687,4.287895
18,0.000478,3.001616,0.992076,6.074220,3.721361,1.603113,4.859341,5.322972,3.121314,5.392039,5.892596,3.130437,6.033691,4.947919,2.148823,2.020978
19,0.000700,2.275368,1.822345,3.854501,0.519118,0.155250,2.034884,4.267292,3.130116,2.179877,5.140802,0.005138,1.659638,0.052360,1.288301,5.814017
20,0.001185,3.572087,3.528782,4.978885,0.756085,2.985837,0.467278,6.038707,0.000000,0.878478,2.562017,0.001117,2.289903,5.100242,1.028342,2.260599
21,0.002029,3.690896,0.476070,0.713016,5.313939,1.207319,2.607946,6.201199,3.138587,1.217000,0.082805,3.136672,1.115864,1.515717,0.715008,4.101343
22,0.001580,5.436224,2.277523,1.774306,2.450028,2.326522,5.854932,1.683613,3.133459,2.475115,5.027735,0.000000,3.350459,3.921943,0.211415,2.850195
23,0.001456,0.382630,5.084974,2.547313,0.708579,2.402430,3.716784,4.050566,3.149281,5.639627,0.918766,3.143940,1.861767,4.856163,4.733522,2.609010
24,0.001382,0.377833,4.383504,1.416183,0.810512,5.489285,2.318831,0.889829,3.144755,1.921389,5.247483,6.265957,3.512997,0.853213,5.942611,4.793519
25,0.000593,4.618122,1.573683,5.402755,0.348151,2.828375,3.516081,4.335339,3.133022,6.123386,2.705531,0.013061,3.795188,0.147838,1.843084,4.104357
26,0.001641,5.534571,2.554960,4.356610,1.098034,2.247539,3.165724,2.807814,6.280984,6.121018,2.959457,0.002117,0.960137,0.958151,1.946494,2.740685
27,0.002496,1.008125,1.928001,2.502219,3.674777,2.246778,6.195110,0.748178,3.133784,5.005476,4.036915,0.021868,1.339236,4.716914,1.159408,2.595438
28,0.000500,3.290337,1.785822,0.023218,3.991203,0.735440,0.412437,4.272050,3.136430,5.561295,1.744316,0.024399,4.031838,0.947102,1.264903,0.627779
29,0.001887,4.314119,4.708813,2.648702,0.537463,0.567889,1.487320,3.412790,3.143220,2.611013,5.875021,3.146067,0.718892,3.639711,0.754348,5.564629
30,0.001580,0.743409,2.269123,0.802134,1.425059,1.605108,2.736512,6.179310,3.132168,2.374647,1.504083,0.013120,4.095618,3.647730,0.622542,3.490252
31,0.000469,2.686198,0.651819,4.602025,0.858140,1.852715,6.187920,0.919930,6.273407,3.128181,2.338222,3.134419,2.365570,4.815416,5.846463,2.295680
32,0.001568,0.695219,4.793102,4.355485,2.687163,6.210214,6.083090,5.878796,3.140485,0.721091,3.329866,3.144456,5.627422,1.746914,3.997710,4.036779
33,0.000919,5.875957,5.189443,4.294934,4.928424,5.255092,0.392213,5.803739,0.001300,0.849361,2.740079,0.006060,4.969797,0.300597,1.319881,1.283285
34,0.004477,1.910103,0.269301,5.855872,0.349230,2.653979,1.105375,0.733014,3.144464,2.008615,2.401691,6.275154,2.594835,4.079078,4.158076,4.221491
35,0.001055,3.090863,5.411546,5.948659,1.359605,1.473958,3.813331,3.306322,0.004299,3.485984,0.036552,6.068585,1.868918,4.909338,4.022575,3.381682
36,0.000130,4.055631,4.196232,3.066298,2.373596,6.106966,0.346431,3.071973,6.277396,4.031076,1.224377,6.054055,2.415794,0.948308,6.259679,2.238620
37,0.000733,0.654895,1.973841,1.896237,3.846880,2.089640,3.968407,3.577274,3.142014,0.705458,0.567540,6.260845,6.157072,5.100714,2.090286,3.530292
38,0.000923,0.384178,5.941517,2.403702,1.846928,5.102001,6.279356,4.903994,6.281917,4.176895,1.123187,0.003608,2.752948,3.117176,3.153946,2.390684
\end{filecontents*}
\csvreader[
                    head to column names,
                    late after line=\\
                ]
                {data_parameters/CCCCX_parameters_transposed.csv}
                {
                    Layer=\LayerNum,
                    t=\TimeVal,
                    phi1=\PhiOne,
                    theta1=\ThetaOne,
                    omega1=\OmegaOne,
                    phi2=\PhiTwo,
                    theta2=\ThetaTwo,
                    omega2=\OmegaTwo,
                    phi3=\PhiThree,
                    theta3=\ThetaThree,
                    omega3=\OmegaThree,
                    phi4=\PhiFour,
                    theta4=\ThetaFour,
                    omega4=\OmegaFour,
                    phi5=\PhiFive,
                    theta5=\ThetaFive,
                    omega5=\OmegaFive
                }
                {%
                    \LayerNum
                    & \TimeVal
                    & \PhiOne
                    & \ThetaOne
                    & \OmegaOne
                    & \PhiTwo
                    & \ThetaTwo
                    & \OmegaTwo
                    & \PhiThree
                    & \ThetaThree
                    & \OmegaThree
                    & \PhiFour
                    & \ThetaFour
                    & \OmegaFour
                    & \PhiFive
                    & \ThetaFive
                    & \OmegaFive
                }
        
                \bottomrule
            \end{tabular}
        \end{sidewaystable}        
        
        \begin{sidewaystable}[p]
            \centering
        
            \caption{
                Robustly optimized parameters of the CCCCX pulse sequence.
                The free-evolution times are given in seconds and
                the rotation angles in radians.
            }
            \label{tab:CCCCX_parameters_robust}
        
            \scriptsize
            \renewcommand{\arraystretch}{1.05}
            \setlength{\tabcolsep}{2.5pt}
        
            \begin{tabular}{@{}cc*{15}{c}@{}}
                \toprule
        
                \textbf{Layer}
                & $t$ (\unit{\second})
                & $\phi_1$ & $\theta_1$ & $\omega_1$
                & $\phi_2$ & $\theta_2$ & $\omega_2$
                & $\phi_3$ & $\theta_3$ & $\omega_3$
                & $\phi_4$ & $\theta_4$ & $\omega_4$
                & $\phi_5$ & $\theta_5$ & $\omega_5$
                \\
        
                \midrule
        
                \begin{filecontents*}{data_parameters/CCCCX_parameters_transposed_robust.csv}
Layer,t,phi1,theta1,omega1,phi2,theta2,omega2,phi3,theta3,omega3,phi4,theta4,omega4,phi5,theta5,omega5
1,0.000000,0.211750,2.948909,2.109255,3.414404,0.521163,3.967429,2.336241,3.141610,4.625375,2.894442,3.141165,5.140598,1.032095,1.728965,1.958451
2,0.002495,5.546318,1.865705,1.602891,1.408899,0.624011,3.062332,4.947169,0.000083,4.091719,2.375598,6.284118,4.920316,3.708272,1.455138,1.253006
3,0.000352,1.707311,1.673263,2.286239,5.745902,1.833188,2.586395,2.360716,3.141500,5.672530,1.061329,-0.001294,5.712659,4.842086,1.991078,4.036441
4,0.003109,5.731647,2.565008,2.655777,0.406212,2.194004,2.829888,4.915349,0.000004,1.465353,5.730189,-0.000320,0.181867,4.267427,2.388840,0.580504
5,0.001166,1.233203,1.654964,5.066972,3.336858,3.899464,0.418073,4.690443,3.141589,4.250572,4.274021,3.150394,0.619870,2.586569,1.727797,5.117074
6,0.000637,6.214865,1.449930,3.323353,1.624078,0.619513,3.074309,2.500105,-0.000005,4.372476,5.618533,3.135504,2.579294,3.146449,0.919044,1.402849
7,0.001303,3.264278,4.633515,5.526083,3.055345,0.923334,2.461472,2.206418,3.141790,4.798884,0.369712,3.141339,4.290208,1.855441,4.663759,5.960349
8,0.000300,2.608403,1.966943,2.526885,2.877536,1.695150,3.753048,1.129999,3.141358,3.786184,5.562670,-0.003950,0.032039,0.283067,1.340248,3.162023
9,0.000844,5.567533,1.131339,0.231134,0.402648,1.499085,1.700106,0.175887,3.141538,5.856468,1.016451,3.140122,5.201521,0.540585,1.803585,2.389142
10,0.000908,2.203309,2.704343,4.511735,4.970354,4.652457,4.246802,5.758159,-0.000008,3.554579,1.490268,3.142869,4.682858,5.662130,5.839654,1.079745
11,0.002614,1.520123,5.098996,2.642685,2.296257,6.118708,5.955770,5.789555,3.141607,3.864635,4.772607,3.142174,6.172962,4.402199,2.492888,4.941059
12,0.002399,2.003969,0.175045,2.233870,4.414714,0.708595,4.689835,0.185748,3.141598,5.983828,5.861093,0.002329,4.118724,1.435255,2.800331,5.375502
13,0.001501,2.463725,2.780094,3.503923,1.747959,1.958565,2.877928,5.882883,0.000039,5.145067,2.336437,3.135317,5.536772,1.912912,1.240995,5.382685
14,0.000915,1.999792,3.870526,5.257293,0.776426,5.051098,0.057768,1.452608,0.000088,2.404056,5.117183,0.212161,5.363437,0.712237,3.039081,3.376694
15,0.000000,1.384405,2.352947,5.883321,3.619136,2.504959,3.099420,3.636209,3.141465,6.033612,0.907868,2.929189,1.457842,5.979864,0.516734,4.227133
16,0.003318,3.600214,1.595658,0.759401,0.196494,1.275420,0.507989,0.683924,-0.000005,5.133261,5.222557,3.139760,3.883303,0.090052,2.438128,0.312387
17,0.000823,2.835330,2.844812,4.880251,1.666799,1.407127,5.086979,3.036804,3.141573,3.570788,4.459978,-0.001758,1.925827,2.893031,1.559916,4.241753
18,0.000536,2.993737,0.960062,6.080415,3.714339,1.663722,4.862830,5.323066,3.141576,5.391945,5.892416,3.140463,6.033872,4.901777,2.162319,2.057789
19,0.000793,2.281564,1.849530,3.841643,0.522608,0.162552,2.035255,4.267198,3.141585,2.179964,5.140983,-0.001122,1.659826,0.089171,1.284650,5.816165
20,0.000984,3.559228,3.568488,4.975442,0.756455,2.990204,0.468312,6.038795,0.000026,0.878566,2.562204,-0.000680,2.290089,5.102390,1.026593,2.230165
21,0.001826,3.687453,0.491575,0.709726,5.314973,1.188698,2.647268,6.201287,3.141595,1.216910,0.082991,3.142079,1.115676,1.485283,0.741177,4.091948
22,0.001528,5.432934,2.243285,1.765506,2.489350,2.307983,5.844964,1.683524,3.141606,2.475209,5.027547,-0.001358,3.350265,3.912548,0.193032,2.841197
23,0.001355,0.373831,5.061148,2.550097,0.698611,2.393475,3.715962,4.050660,3.141570,5.639530,0.918573,3.141283,1.861961,4.847165,4.726775,2.626502
24,0.001303,0.380618,4.388567,1.406004,0.809690,5.515359,2.314529,0.889732,3.141593,1.921492,5.247677,6.280062,3.513166,0.870705,5.932677,4.804411
25,0.000634,4.607943,1.567864,5.417861,0.343850,2.825728,3.507972,4.335442,3.141610,6.123294,2.705700,0.003257,3.795393,0.158730,1.881120,4.152985
26,0.001549,5.549677,2.590369,4.355884,1.089924,2.244352,3.159690,2.807721,6.283179,6.120921,2.959663,0.000480,0.960340,1.006779,1.966205,2.747322
27,0.002338,1.007399,1.877823,2.487540,3.668743,2.255943,6.217997,0.748081,3.141538,5.005579,4.037117,0.004826,1.339406,4.723551,1.142421,2.608394
28,0.000440,3.275657,1.769374,0.039040,4.014089,0.731678,0.431971,4.272153,3.141541,5.561193,1.744486,0.005171,4.032088,0.960058,1.306896,0.636502
29,0.001924,4.329941,4.731145,2.672139,0.556997,0.550171,1.467901,3.412688,3.141611,2.611114,5.875271,3.143982,0.718646,3.648434,0.787016,5.579604
30,0.001575,0.766846,2.286126,0.812764,1.405641,1.609939,2.757183,6.179411,3.141628,2.374545,1.503837,0.000701,4.095353,3.662706,0.640500,3.519920
31,0.000480,2.696828,0.609096,4.644324,0.878811,1.814937,6.173838,0.919828,6.283209,3.128080,2.337957,3.142068,2.365827,4.845084,5.835490,2.302903
32,0.001477,0.737518,4.795084,4.369682,2.673081,6.222897,6.069065,5.878695,3.141599,0.721192,3.330123,3.144389,5.627137,1.754138,3.994252,4.050836
33,0.000969,5.890154,5.201266,4.301590,4.914400,5.233727,0.360793,5.803840,-0.000011,0.849462,2.739794,0.001639,4.969535,0.314654,1.341592,1.316469
34,0.004159,1.916759,0.313511,5.859635,0.317810,2.652414,1.129874,0.733115,3.141602,2.008511,2.401430,6.279882,2.594570,4.112261,4.133179,4.241407
35,0.000892,3.094626,5.417430,5.945117,1.384104,1.490494,3.833206,3.306218,0.000095,3.485876,0.036287,6.075871,1.870084,4.929255,4.033897,3.384447
36,0.000074,4.052088,4.201156,3.073009,2.393471,6.118999,0.371280,3.071865,6.283076,4.030973,1.225544,6.064691,2.415454,0.951073,6.285326,2.242205
37,0.000679,0.661606,2.005463,1.884294,3.871730,2.099163,3.966564,3.577171,3.141609,0.705561,0.567200,6.264848,6.156786,5.104299,2.126312,3.526434
38,0.000827,0.372235,5.925400,2.399198,1.845085,5.123319,6.282210,4.904097,6.283182,4.176996,1.122901,0.005652,2.752651,3.113318,3.149275,2.392944
\end{filecontents*}
\csvreader[
                    head to column names,
                    late after line=\\
                ]
                {data_parameters/CCCCX_parameters_transposed_robust.csv}
                {
                    Layer=\LayerNum,
                    t=\TimeVal,
                    phi1=\PhiOne,
                    theta1=\ThetaOne,
                    omega1=\OmegaOne,
                    phi2=\PhiTwo,
                    theta2=\ThetaTwo,
                    omega2=\OmegaTwo,
                    phi3=\PhiThree,
                    theta3=\ThetaThree,
                    omega3=\OmegaThree,
                    phi4=\PhiFour,
                    theta4=\ThetaFour,
                    omega4=\OmegaFour,
                    phi5=\PhiFive,
                    theta5=\ThetaFive,
                    omega5=\OmegaFive
                }
                {%
                    \LayerNum
                    & \TimeVal
                    & \PhiOne
                    & \ThetaOne
                    & \OmegaOne
                    & \PhiTwo
                    & \ThetaTwo
                    & \OmegaTwo
                    & \PhiThree
                    & \ThetaThree
                    & \OmegaThree
                    & \PhiFour
                    & \ThetaFour
                    & \OmegaFour
                    & \PhiFive
                    & \ThetaFive
                    & \OmegaFive
                }
        
                \bottomrule
            \end{tabular}
        \end{sidewaystable}

    \subsection{Further results}
        Here we report the data for our optimized solutions in \cref{tab:allcomparison} in the main text.
        
        \subsubsection{Comparison with \texorpdfstring{\cite{PhysRevA.72.042331} and with \cite{PhysRevA.91.032311}}{literature results} with equal couplings: multicontrolled gates}
            We start with reporting the parameters for the CCX, CCCX, and CCCCX gates used to compare against the results in~\cite{PhysRevA.72.042331} obtained from the GRAPE method and in \cite{PhysRevA.91.032311} obtained from a variational ansatz.
            For our optimizations, we assume the coupling constants to be all equal to \qty{100}{\hertz}.
            The parameters for the CX, CCX, CCCX, and CCCCX optimizations are listed in \cref{tab:CX_parameters_benchmarking,tab:CCX_parameters_benchmarking,tab:CCCX_parameters_benchmarking,tab:CCCCX_parameters_equal_couplings}.

            \begin{table}[htbp]
                \centering
                \caption{
                    Optimized parameters of the CX pulse sequence used for
                    benchmarking.
                    The free evolution times are given in seconds and the rotation angles in radians.
                    The optimized solution is composed of two layers and reaches an infidelity of $\leq \num{1e-8}$.
                    The free evolution time of the first layer is very close to zero, thus the solution has effectively only one layer.
                }
                \label{tab:CX_parameters_benchmarking}
            
                \renewcommand{\arraystretch}{1.15}
                \setlength{\tabcolsep}{9pt}
            
                \begin{tabular}{clcc}
                    \toprule
            
                    \multicolumn{2}{l}{\textbf{Parameter}}
                    & \textbf{Layer 1}
                    & \textbf{Layer 2}
                    \\
            
                    \midrule
            
                    \multicolumn{4}{l}{\textit{Free evolution}} \\
                    & $t$ (\unit{\second})
                    & \tableval{\CXbenchmarkingdata}{0}{1}
                    & \tableval{\CXbenchmarkingdata}{0}{2}
                    \\
            
                    \midrule
            
                    \multirow{3}{*}{$q_1$}
                    & $\phi_1$
                    & \tableval{\CXbenchmarkingdata}{1}{1}
                    & \tableval{\CXbenchmarkingdata}{1}{2}
                    \\
            
                    & $\theta_1$
                    & \tableval{\CXbenchmarkingdata}{2}{1}
                    & \tableval{\CXbenchmarkingdata}{2}{2}
                    \\
            
                    & $\omega_1$
                    & \tableval{\CXbenchmarkingdata}{3}{1}
                    & \tableval{\CXbenchmarkingdata}{3}{2}
                    \\
            
                    \addlinespace[3pt]
            
                    \multirow{3}{*}{$q_2$}
                    & $\phi_2$
                    & \tableval{\CXbenchmarkingdata}{4}{1}
                    & \tableval{\CXbenchmarkingdata}{4}{2}
                    \\
            
                    & $\theta_2$
                    & \tableval{\CXbenchmarkingdata}{5}{1}
                    & \tableval{\CXbenchmarkingdata}{5}{2}
                    \\
            
                    & $\omega_2$
                    & \tableval{\CXbenchmarkingdata}{6}{1}
                    & \tableval{\CXbenchmarkingdata}{6}{2}
                    \\
            
                    \bottomrule
                \end{tabular}
            
            \end{table}

        \begin{table}[htbp]
            \centering
            \caption{
                Optimized parameters of the CCX pulse sequence used for
                benchmarking for equal coupling constants. The free-evolution times are given in
                seconds and the rotation angles in radians. The optimized solution is composed by 7 layers and reaches an infidelity of $\leq \num{8.85e-10}$.
            }
            \label{tab:CCX_parameters_benchmarking}
        
            \small
            \renewcommand{\arraystretch}{1.15}
            \setlength{\tabcolsep}{5pt}
        
            \begin{tabular}{@{}clccccccc@{}}
                \toprule
        
                & \textbf{Parameter}
                & \textbf{Layer 1}
                & \textbf{Layer 2}
                & \textbf{Layer 3}
                & \textbf{Layer 4}
                & \textbf{Layer 5}
                & \textbf{Layer 6}
                & \textbf{Layer 7}
                \\
        
                \midrule
        
                \multicolumn{2}{l}{Free evolution}
                & & & & & & & \\
        
                & $t$ (\unit{\second})
                & \tableval{\CCXbenchmarkingdata}{0}{1}
                & \tableval{\CCXbenchmarkingdata}{0}{2}
                & \tableval{\CCXbenchmarkingdata}{0}{3}
                & \tableval{\CCXbenchmarkingdata}{0}{4}
                & \tableval{\CCXbenchmarkingdata}{0}{5}
                & \tableval{\CCXbenchmarkingdata}{0}{6}
                & \tableval{\CCXbenchmarkingdata}{0}{7}
                \\
        
                \midrule
        
                \multirow{3}{*}{$q_1$}
                & $\phi_1$
                & \tableval{\CCXbenchmarkingdata}{1}{1}
                & \tableval{\CCXbenchmarkingdata}{1}{2}
                & \tableval{\CCXbenchmarkingdata}{1}{3}
                & \tableval{\CCXbenchmarkingdata}{1}{4}
                & \tableval{\CCXbenchmarkingdata}{1}{5}
                & \tableval{\CCXbenchmarkingdata}{1}{6}
                & \tableval{\CCXbenchmarkingdata}{1}{7}
                \\
        
                & $\theta_1$
                & \tableval{\CCXbenchmarkingdata}{2}{1}
                & \tableval{\CCXbenchmarkingdata}{2}{2}
                & \tableval{\CCXbenchmarkingdata}{2}{3}
                & \tableval{\CCXbenchmarkingdata}{2}{4}
                & \tableval{\CCXbenchmarkingdata}{2}{5}
                & \tableval{\CCXbenchmarkingdata}{2}{6}
                & \tableval{\CCXbenchmarkingdata}{2}{7}
                \\
        
                & $\omega_1$
                & \tableval{\CCXbenchmarkingdata}{3}{1}
                & \tableval{\CCXbenchmarkingdata}{3}{2}
                & \tableval{\CCXbenchmarkingdata}{3}{3}
                & \tableval{\CCXbenchmarkingdata}{3}{4}
                & \tableval{\CCXbenchmarkingdata}{3}{5}
                & \tableval{\CCXbenchmarkingdata}{3}{6}
                & \tableval{\CCXbenchmarkingdata}{3}{7}
                \\
        
                \addlinespace[3pt]
        
                \multirow{3}{*}{$q_2$}
                & $\phi_2$
                & \tableval{\CCXbenchmarkingdata}{4}{1}
                & \tableval{\CCXbenchmarkingdata}{4}{2}
                & \tableval{\CCXbenchmarkingdata}{4}{3}
                & \tableval{\CCXbenchmarkingdata}{4}{4}
                & \tableval{\CCXbenchmarkingdata}{4}{5}
                & \tableval{\CCXbenchmarkingdata}{4}{6}
                & \tableval{\CCXbenchmarkingdata}{4}{7}
                \\
        
                & $\theta_2$
                & \tableval{\CCXbenchmarkingdata}{5}{1}
                & \tableval{\CCXbenchmarkingdata}{5}{2}
                & \tableval{\CCXbenchmarkingdata}{5}{3}
                & \tableval{\CCXbenchmarkingdata}{5}{4}
                & \tableval{\CCXbenchmarkingdata}{5}{5}
                & \tableval{\CCXbenchmarkingdata}{5}{6}
                & \tableval{\CCXbenchmarkingdata}{5}{7}
                \\
        
                & $\omega_2$
                & \tableval{\CCXbenchmarkingdata}{6}{1}
                & \tableval{\CCXbenchmarkingdata}{6}{2}
                & \tableval{\CCXbenchmarkingdata}{6}{3}
                & \tableval{\CCXbenchmarkingdata}{6}{4}
                & \tableval{\CCXbenchmarkingdata}{6}{5}
                & \tableval{\CCXbenchmarkingdata}{6}{6}
                & \tableval{\CCXbenchmarkingdata}{6}{7}
                \\
        
                \addlinespace[3pt]
        
                \multirow{3}{*}{$q_3$}
                & $\phi_3$
                & \tableval{\CCXbenchmarkingdata}{7}{1}
                & \tableval{\CCXbenchmarkingdata}{7}{2}
                & \tableval{\CCXbenchmarkingdata}{7}{3}
                & \tableval{\CCXbenchmarkingdata}{7}{4}
                & \tableval{\CCXbenchmarkingdata}{7}{5}
                & \tableval{\CCXbenchmarkingdata}{7}{6}
                & \tableval{\CCXbenchmarkingdata}{7}{7}
                \\
        
                & $\theta_3$
                & \tableval{\CCXbenchmarkingdata}{8}{1}
                & \tableval{\CCXbenchmarkingdata}{8}{2}
                & \tableval{\CCXbenchmarkingdata}{8}{3}
                & \tableval{\CCXbenchmarkingdata}{8}{4}
                & \tableval{\CCXbenchmarkingdata}{8}{5}
                & \tableval{\CCXbenchmarkingdata}{8}{6}
                & \tableval{\CCXbenchmarkingdata}{8}{7}
                \\
        
                & $\omega_3$
                & \tableval{\CCXbenchmarkingdata}{9}{1}
                & \tableval{\CCXbenchmarkingdata}{9}{2}
                & \tableval{\CCXbenchmarkingdata}{9}{3}
                & \tableval{\CCXbenchmarkingdata}{9}{4}
                & \tableval{\CCXbenchmarkingdata}{9}{5}
                & \tableval{\CCXbenchmarkingdata}{9}{6}
                & \tableval{\CCXbenchmarkingdata}{9}{7}
                \\
        
                \bottomrule
            \end{tabular}
        \end{table}
 
        \begin{sidewaystable}[p]
            \centering
            \caption{
                Optimized parameters of the CCCX pulse sequence used for
                benchmarking for equal coupling constants. The free-evolution times are given in
                seconds and the rotation angles in radians.The optimized solution is composed by 16 layers and reaches an infidelity of $\leq \num{1.65e-7}$. 
            }
            \label{tab:CCCX_parameters_benchmarking}
        
            \footnotesize
            \renewcommand{\arraystretch}{1.15}
            \setlength{\tabcolsep}{3pt}
        
            \begin{tabular}{@{}cl*{16}{c}@{}}
                \toprule
        
                & \textbf{Parameter}
                & \textbf{Layer 1}
                & \textbf{Layer 2}
                & \textbf{Layer 3}
                & \textbf{Layer 4}
                & \textbf{Layer 5}
                & \textbf{Layer 6}
                & \textbf{Layer 7}
                & \textbf{Layer 8}
                & \textbf{Layer 9}
                & \textbf{Layer 10}
                & \textbf{Layer 11}
                & \textbf{Layer 12}
                & \textbf{Layer 13}
                & \textbf{Layer 14}
                & \textbf{Layer 15}
                & \textbf{Layer 16}
                \\
        
                \midrule
        
                \multicolumn{18}{l}{Free evolution} \\
        
                & $t$ (\unit{\second})
                \CCCXbenchmarkrow{0}
                \\
        
                \midrule
        
                \multirow{3}{*}{$q_1$}
                & $\phi_1$
                \CCCXbenchmarkrow{1}
                \\
        
                & $\theta_1$
                \CCCXbenchmarkrow{2}
                \\
        
                & $\omega_1$
                \CCCXbenchmarkrow{3}
                \\
        
                \addlinespace[3pt]
        
                \multirow{3}{*}{$q_2$}
                & $\phi_2$
                \CCCXbenchmarkrow{4}
                \\
        
                & $\theta_2$
                \CCCXbenchmarkrow{5}
                \\
        
                & $\omega_2$
                \CCCXbenchmarkrow{6}
                \\
        
                \addlinespace[3pt]
        
                \multirow{3}{*}{$q_3$}
                & $\phi_3$
                \CCCXbenchmarkrow{7}
                \\
        
                & $\theta_3$
                \CCCXbenchmarkrow{8}
                \\
        
                & $\omega_3$
                \CCCXbenchmarkrow{9}
                \\
        
                \addlinespace[3pt]
        
                \multirow{3}{*}{$q_4$}
                & $\phi_4$
                \CCCXbenchmarkrow{10}
                \\
        
                & $\theta_4$
                \CCCXbenchmarkrow{11}
                \\
        
                & $\omega_4$
                \CCCXbenchmarkrow{12}
                \\
        
                \bottomrule
            \end{tabular}
        \end{sidewaystable}

       \begin{sidewaystable}[p]
            \centering
            \caption{
                Optimized parameters of the CCCCX pulse sequence
                obtained for equal coupling constants.
                The free-evolution times are given in seconds and
                the rotation angles in radians. The optimized solution is composed by 34 layers and reaches an infidelity of $\leq \num{8.7e-4}$.
            }
            \label{tab:CCCCX_parameters_equal_couplings}
        
            \scriptsize
            \renewcommand{\arraystretch}{1.0}
            \setlength{\tabcolsep}{3pt}
        
            \begin{tabular}{@{}c*{16}{c}@{}}
                \toprule
        
                \textbf{Layer}
                & $t$ (\unit{\second})
                & $\phi_1$
                & $\theta_1$
                & $\omega_1$
                & $\phi_2$
                & $\theta_2$
                & $\omega_2$
                & $\phi_3$
                & $\theta_3$
                & $\omega_3$
                & $\phi_4$
                & $\theta_4$
                & $\omega_4$
                & $\phi_5$
                & $\theta_5$
                & $\omega_5$
                \\
        
                \midrule
        
                \CCCCXEqualCouplingRow{0}
                \CCCCXEqualCouplingRow{1}
                \CCCCXEqualCouplingRow{2}
                \CCCCXEqualCouplingRow{3}
                \CCCCXEqualCouplingRow{4}
                \CCCCXEqualCouplingRow{5}
                \CCCCXEqualCouplingRow{6}
                \CCCCXEqualCouplingRow{7}
                \CCCCXEqualCouplingRow{8}
                \CCCCXEqualCouplingRow{9}
                \CCCCXEqualCouplingRow{10}
                \CCCCXEqualCouplingRow{11}
                \CCCCXEqualCouplingRow{12}
                \CCCCXEqualCouplingRow{13}
                \CCCCXEqualCouplingRow{14}
                \CCCCXEqualCouplingRow{15}
                \CCCCXEqualCouplingRow{16}
                \CCCCXEqualCouplingRow{17}
                \CCCCXEqualCouplingRow{18}
                \CCCCXEqualCouplingRow{19}
                \CCCCXEqualCouplingRow{20}
                \CCCCXEqualCouplingRow{21}
                \CCCCXEqualCouplingRow{22}
                \CCCCXEqualCouplingRow{23}
                \CCCCXEqualCouplingRow{24}
                \CCCCXEqualCouplingRow{25}
                \CCCCXEqualCouplingRow{26}
                \CCCCXEqualCouplingRow{27}
                \CCCCXEqualCouplingRow{28}
                \CCCCXEqualCouplingRow{29}
                \CCCCXEqualCouplingRow{30}
                \CCCCXEqualCouplingRow{31}
                \CCCCXEqualCouplingRow{32}
                \CCCCXEqualCouplingRow{33}
        
                \bottomrule
            \end{tabular}
        
        \end{sidewaystable}

    \subsubsection{Comparison with \texorpdfstring{\cite{2016SciA....2E0093P} and with \cite{PhysRevA.72.042331}}{literature}: QFT}

        \Cref{tab:QFT_row10_parameters_benchmarking} reports the parameters for our optimized solution for the 4-qubit QFT employing the same coupling constants as in~\cite{2016SciA....2E0093P}.
        
        \Cref{tab:QFT_3q_parameters} and \cref{tab:QFT_4q_parameters} report the parameters for the 3 and 4-qubit QFT assuming equal coupling constants set to $\pi/2$ to compare with the results in~\cite{PhysRevA.72.042331}.

         \begin{table}[htbp]
            \centering
            \caption{
                Optimized parameters of the three-qubit QFT pulse sequence having 4 layers. The free-evolution times are given
                in seconds and the rotation angles in radians.The optimized solution is composed by 4 layers and reaches an infidelity of $\leq \num{2.5e-4}$. The free-evolution time of the first layer is zero, thus the solution has effectively only 3 layers.
            }
            \label{tab:QFT_row10_parameters_benchmarking}
        
            \renewcommand{\arraystretch}{1.15}
            \setlength{\tabcolsep}{9pt}
        
            \begin{tabular}{@{}clcccc@{}}
                \toprule
        
                & \textbf{Parameter}
                & \textbf{Layer 1}
                & \textbf{Layer 2}
                & \textbf{Layer 3}
                & \textbf{Layer 4}
                \\
        
                \midrule
        
                \multicolumn{2}{l}{Free evolution}
                & & & & \\
        
                & $t$ (\unit{\second})
                & \tableval{\QFTrowtenbenchmarkingdata}{0}{1}
                & \tableval{\QFTrowtenbenchmarkingdata}{0}{2}
                & \tableval{\QFTrowtenbenchmarkingdata}{0}{3}
                & \tableval{\QFTrowtenbenchmarkingdata}{0}{4}
                \\
        
                \midrule
        
                \multirow{3}{*}{$q_1$}
                & $\phi_1$
                & \tableval{\QFTrowtenbenchmarkingdata}{1}{1}
                & \tableval{\QFTrowtenbenchmarkingdata}{1}{2}
                & \tableval{\QFTrowtenbenchmarkingdata}{1}{3}
                & \tableval{\QFTrowtenbenchmarkingdata}{1}{4}
                \\
        
                & $\theta_1$
                & \tableval{\QFTrowtenbenchmarkingdata}{2}{1}
                & \tableval{\QFTrowtenbenchmarkingdata}{2}{2}
                & \tableval{\QFTrowtenbenchmarkingdata}{2}{3}
                & \tableval{\QFTrowtenbenchmarkingdata}{2}{4}
                \\
        
                & $\omega_1$
                & \tableval{\QFTrowtenbenchmarkingdata}{3}{1}
                & \tableval{\QFTrowtenbenchmarkingdata}{3}{2}
                & \tableval{\QFTrowtenbenchmarkingdata}{3}{3}
                & \tableval{\QFTrowtenbenchmarkingdata}{3}{4}
                \\
        
                \addlinespace[3pt]
        
                \multirow{3}{*}{$q_2$}
                & $\phi_2$
                & \tableval{\QFTrowtenbenchmarkingdata}{4}{1}
                & \tableval{\QFTrowtenbenchmarkingdata}{4}{2}
                & \tableval{\QFTrowtenbenchmarkingdata}{4}{3}
                & \tableval{\QFTrowtenbenchmarkingdata}{4}{4}
                \\
        
                & $\theta_2$
                & \tableval{\QFTrowtenbenchmarkingdata}{5}{1}
                & \tableval{\QFTrowtenbenchmarkingdata}{5}{2}
                & \tableval{\QFTrowtenbenchmarkingdata}{5}{3}
                & \tableval{\QFTrowtenbenchmarkingdata}{5}{4}
                \\
        
                & $\omega_2$
                & \tableval{\QFTrowtenbenchmarkingdata}{6}{1}
                & \tableval{\QFTrowtenbenchmarkingdata}{6}{2}
                & \tableval{\QFTrowtenbenchmarkingdata}{6}{3}
                & \tableval{\QFTrowtenbenchmarkingdata}{6}{4}
                \\
        
                \addlinespace[3pt]
        
                \multirow{3}{*}{$q_3$}
                & $\phi_3$
                & \tableval{\QFTrowtenbenchmarkingdata}{7}{1}
                & \tableval{\QFTrowtenbenchmarkingdata}{7}{2}
                & \tableval{\QFTrowtenbenchmarkingdata}{7}{3}
                & \tableval{\QFTrowtenbenchmarkingdata}{7}{4}
                \\
        
                & $\theta_3$
                & \tableval{\QFTrowtenbenchmarkingdata}{8}{1}
                & \tableval{\QFTrowtenbenchmarkingdata}{8}{2}
                & \tableval{\QFTrowtenbenchmarkingdata}{8}{3}
                & \tableval{\QFTrowtenbenchmarkingdata}{8}{4}
                \\
        
                & $\omega_3$
                & \tableval{\QFTrowtenbenchmarkingdata}{9}{1}
                & \tableval{\QFTrowtenbenchmarkingdata}{9}{2}
                & \tableval{\QFTrowtenbenchmarkingdata}{9}{3}
                & \tableval{\QFTrowtenbenchmarkingdata}{9}{4}
                \\
        
                \bottomrule
            \end{tabular}
        \end{table}

        \begin{table}[htbp]
            \centering
            \caption{
                Optimized parameters of the three-qubit QFT pulse sequence in a 3-qubits system.
                The free-evolution times are given in units of $\pi/2J$ and the
                rotation angles in radians.The optimized solution is composed by 8 layers and reaches an infidelity of $\leq \num{4.0e-9}$.
            }
            \label{tab:QFT_3q_parameters}
        
            \small
            \renewcommand{\arraystretch}{1.15}
            \setlength{\tabcolsep}{4pt}
        
            \begin{tabular}{@{}clcccccccc@{}}
                \toprule
        
                & \textbf{Parameter}
                & \textbf{Layer 1}
                & \textbf{Layer 2}
                & \textbf{Layer 3}
                & \textbf{Layer 4}
                & \textbf{Layer 5}
                & \textbf{Layer 6}
                & \textbf{Layer 7}
                & \textbf{Layer 8}
                \\
        
                \midrule
        
                \multicolumn{10}{l}{Free evolution} \\
        
                & $t$ (\unit{\second})
                \QFTThreeQubitRow{0}
                \\
        
                \midrule
        
                \multirow{3}{*}{$q_1$}
                & $\phi_1$
                \QFTThreeQubitRow{1}
                \\
        
                & $\theta_1$
                \QFTThreeQubitRow{2}
                \\
        
                & $\omega_1$
                \QFTThreeQubitRow{3}
                \\
        
                \addlinespace[3pt]
        
                \multirow{3}{*}{$q_2$}
                & $\phi_2$
                \QFTThreeQubitRow{4}
                \\
        
                & $\theta_2$
                \QFTThreeQubitRow{5}
                \\
        
                & $\omega_2$
                \QFTThreeQubitRow{6}
                \\
        
                \addlinespace[3pt]
        
                \multirow{3}{*}{$q_3$}
                & $\phi_3$
                \QFTThreeQubitRow{7}
                \\
        
                & $\theta_3$
                \QFTThreeQubitRow{8}
                \\
        
                & $\omega_3$
                \QFTThreeQubitRow{9}
                \\
        
                \bottomrule
            \end{tabular}
        \end{table}

        \begin{sidewaystable}[p]
            \centering
            \caption{
                Optimized parameters of the four-qubit QFT pulse sequence in a 4-qubits system.
                The free-evolution times are given in units of $\pi/2J$ and the
                rotation angles in radians.The optimized solution is composed by 15 layers and reaches an infidelity of $\leq \num{8.57e-4}$.
            }
            \label{tab:QFT_4q_parameters}
        
            \footnotesize
            \renewcommand{\arraystretch}{1.15}
            \setlength{\tabcolsep}{3pt}
        
            \begin{tabular}{@{}cl*{15}{c}@{}}
                \toprule
        
                & \textbf{Parameter}
                & \textbf{Layer 1}
                & \textbf{Layer 2}
                & \textbf{Layer 3}
                & \textbf{Layer 4}
                & \textbf{Layer 5}
                & \textbf{Layer 6}
                & \textbf{Layer 7}
                & \textbf{Layer 8}
                & \textbf{Layer 9}
                & \textbf{Layer 10}
                & \textbf{Layer 11}
                & \textbf{Layer 12}
                & \textbf{Layer 13}
                & \textbf{Layer 14}
                & \textbf{Layer 15}
                \\
        
                \midrule
        
                \multicolumn{17}{l}{Free evolution} \\
        
                & $t$ (\unit{\second})
                \QFTFourQubitRow{0}
                \\
        
                \midrule
        
                \multirow{3}{*}{$q_1$}
                & $\phi_1$
                \QFTFourQubitRow{1}
                \\
        
                & $\theta_1$
                \QFTFourQubitRow{2}
                \\
        
                & $\omega_1$
                \QFTFourQubitRow{3}
                \\
        
                \addlinespace[3pt]
        
                \multirow{3}{*}{$q_2$}
                & $\phi_2$
                \QFTFourQubitRow{4}
                \\
        
                & $\theta_2$
                \QFTFourQubitRow{5}
                \\
        
                & $\omega_2$
                \QFTFourQubitRow{6}
                \\
        
                \addlinespace[3pt]
        
                \multirow{3}{*}{$q_3$}
                & $\phi_3$
                \QFTFourQubitRow{7}
                \\
        
                & $\theta_3$
                \QFTFourQubitRow{8}
                \\
        
                & $\omega_3$
                \QFTFourQubitRow{9}
                \\
        
                \addlinespace[3pt]
        
                \multirow{3}{*}{$q_4$}
                & $\phi_4$
                \QFTFourQubitRow{10}
                \\
        
                & $\theta_4$
                \QFTFourQubitRow{11}
                \\
        
                & $\omega_4$
                \QFTFourQubitRow{12}
                \\
        
                \bottomrule
            \end{tabular}
        \end{sidewaystable}

        \subsubsection{Comparison with~\texorpdfstring{\cite{bassler2023synthesis}}{literature}: \texorpdfstring{$\mathsf{GCR}_{\mathsf Z}$}{GCRz} gates}
            Finally, \cref{tab:Bassler3_parameters_benchmarking} and \cref{tab:Bassler4_parameters_benchmarking} report the parameters for our optimized solutions to compare with \cite{bassler2023synthesis}. For our optimization, we use the following parameters: axial trap frequency of $2\pi\times \qty{120}{\kilo\hertz}$, magnetic gradient of $\qty{100}{\tesla\per\meter}$, and the $J$\hyp coupling given by the software in~\cite{bassler_zipper_2022_source}. These $J$ couplings are reported here for completeness:
             
            \begin{equation*}
                \text{3-qubit:}
                \quad\begin{bmatrix}
                    0 &  3485.11 & 2468.62 \\
                    3485.11 &    0      & 3485.11 \\
                    2468.62 & 3485.11 &    0
                \end{bmatrix}\!\text, \qquad
                \text{4-qubit:}
                \quad\begin{bmatrix}
                    0 & 3025.01 & 2204.52 & 1726.15 \\
                    3025.01 &    0   &  2893.65 & 2204.52 \\
                    2204.52 &  2893.65 &    0    & 3025.01\\
                    1726.15 &  2204.52 & 3025.01 &    0
                \end{bmatrix}\!\text.
            \end{equation*}
 
        \begin{table}[htbp]
            \centering
            \caption{
                Optimized parameters of the $\mathsf{GCR}_{\mathsf Z}(A_{1})$ pulse
                sequence used for benchmarking using 3 qubits. The free-evolution times
                are given in seconds and the rotation angles in radians.The optimized solution is composed by 4 layers and reaches an infidelity of $\leq \num{1e-10}$.
            }
            \label{tab:Bassler3_parameters_benchmarking}
        
            \renewcommand{\arraystretch}{1.15}
            \setlength{\tabcolsep}{9pt}
        
            \begin{tabular}{@{}clcccc@{}}
                \toprule
        
                & \textbf{Parameter}
                & \textbf{Layer 1}
                & \textbf{Layer 2}
                & \textbf{Layer 3}
                & \textbf{Layer 4}
                \\
        
                \midrule
        
                \multicolumn{2}{l}{Free evolution}
                & & & & \\
        
                & $t$ (\unit{\second})
                & \tableval{\BasslerThreeBenchmarkingData}{0}{1}
                & \tableval{\BasslerThreeBenchmarkingData}{0}{2}
                & \tableval{\BasslerThreeBenchmarkingData}{0}{3}
                & \tableval{\BasslerThreeBenchmarkingData}{0}{4}
                \\
        
                \midrule
        
                \multirow{3}{*}{$q_1$}
                & $\phi_1$
                & \tableval{\BasslerThreeBenchmarkingData}{1}{1}
                & \tableval{\BasslerThreeBenchmarkingData}{1}{2}
                & \tableval{\BasslerThreeBenchmarkingData}{1}{3}
                & \tableval{\BasslerThreeBenchmarkingData}{1}{4}
                \\
        
                & $\theta_1$
                & \tableval{\BasslerThreeBenchmarkingData}{2}{1}
                & \tableval{\BasslerThreeBenchmarkingData}{2}{2}
                & \tableval{\BasslerThreeBenchmarkingData}{2}{3}
                & \tableval{\BasslerThreeBenchmarkingData}{2}{4}
                \\
        
                & $\omega_1$
                & \tableval{\BasslerThreeBenchmarkingData}{3}{1}
                & \tableval{\BasslerThreeBenchmarkingData}{3}{2}
                & \tableval{\BasslerThreeBenchmarkingData}{3}{3}
                & \tableval{\BasslerThreeBenchmarkingData}{3}{4}
                \\
        
                \addlinespace[3pt]
        
                \multirow{3}{*}{$q_2$}
                & $\phi_2$
                & \tableval{\BasslerThreeBenchmarkingData}{4}{1}
                & \tableval{\BasslerThreeBenchmarkingData}{4}{2}
                & \tableval{\BasslerThreeBenchmarkingData}{4}{3}
                & \tableval{\BasslerThreeBenchmarkingData}{4}{4}
                \\
        
                & $\theta_2$
                & \tableval{\BasslerThreeBenchmarkingData}{5}{1}
                & \tableval{\BasslerThreeBenchmarkingData}{5}{2}
                & \tableval{\BasslerThreeBenchmarkingData}{5}{3}
                & \tableval{\BasslerThreeBenchmarkingData}{5}{4}
                \\
        
                & $\omega_2$
                & \tableval{\BasslerThreeBenchmarkingData}{6}{1}
                & \tableval{\BasslerThreeBenchmarkingData}{6}{2}
                & \tableval{\BasslerThreeBenchmarkingData}{6}{3}
                & \tableval{\BasslerThreeBenchmarkingData}{6}{4}
                \\
        
                \addlinespace[3pt]
        
                \multirow{3}{*}{$q_3$}
                & $\phi_3$
                & \tableval{\BasslerThreeBenchmarkingData}{7}{1}
                & \tableval{\BasslerThreeBenchmarkingData}{7}{2}
                & \tableval{\BasslerThreeBenchmarkingData}{7}{3}
                & \tableval{\BasslerThreeBenchmarkingData}{7}{4}
                \\
        
                & $\theta_3$
                & \tableval{\BasslerThreeBenchmarkingData}{8}{1}
                & \tableval{\BasslerThreeBenchmarkingData}{8}{2}
                & \tableval{\BasslerThreeBenchmarkingData}{8}{3}
                & \tableval{\BasslerThreeBenchmarkingData}{8}{4}
                \\
        
                & $\omega_3$
                & \tableval{\BasslerThreeBenchmarkingData}{9}{1}
                & \tableval{\BasslerThreeBenchmarkingData}{9}{2}
                & \tableval{\BasslerThreeBenchmarkingData}{9}{3}
                & \tableval{\BasslerThreeBenchmarkingData}{9}{4}
                \\
        
                \bottomrule
            \end{tabular}
        \end{table} 

        \begin{table}[htbp]
            \centering
            \caption{
                Optimized parameters of the $\mathsf{GCR}_{\mathsf Z}(A_{1})$ pulse
                sequence used for benchmarking using 4 qubits. The free-evolution times
                are given in seconds and the rotation angles in radians.The optimized solution is composed by 5 layers and reaches an infidelity of $\leq \num{1e-5}$.
            }
            \label{tab:Bassler4_parameters_benchmarking}
        
            \renewcommand{\arraystretch}{1.15}
            \setlength{\tabcolsep}{7pt}
        
            \begin{tabular}{@{}clccccc@{}}
                \toprule
        
                & \textbf{Parameter}
                & \textbf{Layer 1}
                & \textbf{Layer 2}
                & \textbf{Layer 3}
                & \textbf{Layer 4}
                & \textbf{Layer 5}
                \\
        
                \midrule
        
                \multicolumn{2}{l}{Free evolution}
                & & & & & \\
        
                & $t$ (\unit{\second})
                & \tableval{\BasslerFourBenchmarkingData}{0}{1}
                & \tableval{\BasslerFourBenchmarkingData}{0}{2}
                & \tableval{\BasslerFourBenchmarkingData}{0}{3}
                & \tableval{\BasslerFourBenchmarkingData}{0}{4}
                & \tableval{\BasslerFourBenchmarkingData}{0}{5}
                \\
        
                \midrule
        
                \multirow{3}{*}{$q_1$}
                & $\phi_1$
                & \tableval{\BasslerFourBenchmarkingData}{1}{1}
                & \tableval{\BasslerFourBenchmarkingData}{1}{2}
                & \tableval{\BasslerFourBenchmarkingData}{1}{3}
                & \tableval{\BasslerFourBenchmarkingData}{1}{4}
                & \tableval{\BasslerFourBenchmarkingData}{1}{5}
                \\
        
                & $\theta_1$
                & \tableval{\BasslerFourBenchmarkingData}{2}{1}
                & \tableval{\BasslerFourBenchmarkingData}{2}{2}
                & \tableval{\BasslerFourBenchmarkingData}{2}{3}
                & \tableval{\BasslerFourBenchmarkingData}{2}{4}
                & \tableval{\BasslerFourBenchmarkingData}{2}{5}
                \\
        
                & $\omega_1$
                & \tableval{\BasslerFourBenchmarkingData}{3}{1}
                & \tableval{\BasslerFourBenchmarkingData}{3}{2}
                & \tableval{\BasslerFourBenchmarkingData}{3}{3}
                & \tableval{\BasslerFourBenchmarkingData}{3}{4}
                & \tableval{\BasslerFourBenchmarkingData}{3}{5}
                \\
        
                \addlinespace[3pt]
        
                \multirow{3}{*}{$q_2$}
                & $\phi_2$
                & \tableval{\BasslerFourBenchmarkingData}{4}{1}
                & \tableval{\BasslerFourBenchmarkingData}{4}{2}
                & \tableval{\BasslerFourBenchmarkingData}{4}{3}
                & \tableval{\BasslerFourBenchmarkingData}{4}{4}
                & \tableval{\BasslerFourBenchmarkingData}{4}{5}
                \\
        
                & $\theta_2$
                & \tableval{\BasslerFourBenchmarkingData}{5}{1}
                & \tableval{\BasslerFourBenchmarkingData}{5}{2}
                & \tableval{\BasslerFourBenchmarkingData}{5}{3}
                & \tableval{\BasslerFourBenchmarkingData}{5}{4}
                & \tableval{\BasslerFourBenchmarkingData}{5}{5}
                \\
        
                & $\omega_2$
                & \tableval{\BasslerFourBenchmarkingData}{6}{1}
                & \tableval{\BasslerFourBenchmarkingData}{6}{2}
                & \tableval{\BasslerFourBenchmarkingData}{6}{3}
                & \tableval{\BasslerFourBenchmarkingData}{6}{4}
                & \tableval{\BasslerFourBenchmarkingData}{6}{5}
                \\
        
                \addlinespace[3pt]
        
                \multirow{3}{*}{$q_3$}
                & $\phi_3$
                & \tableval{\BasslerFourBenchmarkingData}{7}{1}
                & \tableval{\BasslerFourBenchmarkingData}{7}{2}
                & \tableval{\BasslerFourBenchmarkingData}{7}{3}
                & \tableval{\BasslerFourBenchmarkingData}{7}{4}
                & \tableval{\BasslerFourBenchmarkingData}{7}{5}
                \\
        
                & $\theta_3$
                & \tableval{\BasslerFourBenchmarkingData}{8}{1}
                & \tableval{\BasslerFourBenchmarkingData}{8}{2}
                & \tableval{\BasslerFourBenchmarkingData}{8}{3}
                & \tableval{\BasslerFourBenchmarkingData}{8}{4}
                & \tableval{\BasslerFourBenchmarkingData}{8}{5}
                \\
        
                & $\omega_3$
                & \tableval{\BasslerFourBenchmarkingData}{9}{1}
                & \tableval{\BasslerFourBenchmarkingData}{9}{2}
                & \tableval{\BasslerFourBenchmarkingData}{9}{3}
                & \tableval{\BasslerFourBenchmarkingData}{9}{4}
                & \tableval{\BasslerFourBenchmarkingData}{9}{5}
                \\
        
                \addlinespace[3pt]
        
                \multirow{3}{*}{$q_4$}
                & $\phi_4$
                & \tableval{\BasslerFourBenchmarkingData}{10}{1}
                & \tableval{\BasslerFourBenchmarkingData}{10}{2}
                & \tableval{\BasslerFourBenchmarkingData}{10}{3}
                & \tableval{\BasslerFourBenchmarkingData}{10}{4}
                & \tableval{\BasslerFourBenchmarkingData}{10}{5}
                \\
        
                & $\theta_4$
                & \tableval{\BasslerFourBenchmarkingData}{11}{1}
                & \tableval{\BasslerFourBenchmarkingData}{11}{2}
                & \tableval{\BasslerFourBenchmarkingData}{11}{3}
                & \tableval{\BasslerFourBenchmarkingData}{11}{4}
                & \tableval{\BasslerFourBenchmarkingData}{11}{5}
                \\
        
                & $\omega_4$
                & \tableval{\BasslerFourBenchmarkingData}{12}{1}
                & \tableval{\BasslerFourBenchmarkingData}{12}{2}
                & \tableval{\BasslerFourBenchmarkingData}{12}{3}
                & \tableval{\BasslerFourBenchmarkingData}{12}{4}
                & \tableval{\BasslerFourBenchmarkingData}{12}{5}
                \\
        
                \bottomrule
            \end{tabular}
        \end{table}

\clearpage

\bibliography{refs}

\end{document}